\documentclass[aps,prd,twocolumn,superscriptaddress,nofootinbib,floatfix]{revtex4-2}
\usepackage{amsmath,amssymb,graphicx,bm}
\usepackage[hidelinks]{hyperref}

\usepackage{tikz}
\usepackage{mathrsfs}

\definecolor{lime}{HTML}{A6CE39}
\DeclareRobustCommand{\orcidicon}{%
	\begin{tikzpicture}
		\draw[lime, fill=lime] (0,0)
		circle [radius=0.16]
		node[white] {{\fontfamily{qag}\selectfont \tiny ID}};
		\draw[white, fill=white] (-0.0625,0.095)
		circle [radius=0.007];
	\end{tikzpicture}
	\hspace{-2mm}
}

\newcommand{\lEYM}{\ell_{\rm EYM}}

\begin{document}

\title{Optical, orbital, spectral, and thermodynamic properties of colored black holes\\
in logarithmic nonlinear Yang--Mills theory}

\author{M. C. Ara\'{u}jo\href{https://orcid.org/0009-0009-8703-6092}{\orcidicon}\!\!}
\email{michelangelo.araujo@ufca.edu.br}
\affiliation{Universidade Federal do Cariri, Av. Tenente Raimundo Rocha, \\
Cidade Universit\'{a}ria, Juazeiro do Norte, Cear\'{a}, 63048-080, Brazil}

\author{Jonathan A. Rebou\c{c}as\href{https://orcid.org/0000-0001-9291-0893}{\orcidicon}\!\!}
\email{jalvesreboucas@ifce.edu.br}
\affiliation{Instituto Federal de Educa\c{c}\~ao, Ci\^encia e Tecnologia do Cear\'a (IFCE), Iguatu, CE, Brazil}

\author{Edson Otoniel\href{https://orcid.org/0000-0001-9929-5977}{\orcidicon}\!\!}
\email{edson.otoniel@ufca.edu.br}
\affiliation{Instituto de Forma\c{c}\~ao de Educadores, Universidade Federal do Cariri (UFCA),
Brejo Santo, Cear\'a 63260-000, Brazil}

\author{J. Furtado\href{https://orcid.org/0000-0002-1273-519X}{\orcidicon}\!\!}
\email{job.furtado@ufca.edu.br}
\affiliation{Universidade Federal do Cariri, Av. Tenente Raimundo Rocha, \\
Cidade Universit\'{a}ria, Juazeiro do Norte, Cear\'{a}, 63048-080, Brazil}

\author{Celio R. Muniz\href{https://orcid.org/0000-0002-1266-2218}{\orcidicon}\!\!}
\email{celio.muniz@uece.br}
\affiliation{Universidade Estadual do Cear\'a (UECE), Faculdade de Educa\c{c}\~ao,
Ci\^encias e Letras de Iguatu, Iguatu, Cear\'a 63500-000, Brazil}

\begin{abstract}
We study the optical, orbital, spectral, and thermodynamic properties of
asymptotically flat colored black holes in logarithmic nonlinear
Einstein--Yang--Mills theory. For the fundamental one-node branch, we
compare backgrounds that satisfy exterior hyperbolicity with Schwarzschild
and conventional colored EYM solutions to distinguish the effects of
non-Abelian hair and of the additional gauge field nonlinearity.
Redistribution of the gauge field energy and changes in gravitational
redshift account for stronger deviations from Schwarzschild, including
smaller values of the shadow radius and innermost stable circular orbit
(ISCO) radius in units of the ADM mass. In the sampled configurations,
shadow sizes still differ from Kerr after individual ISCO observables are
matched. Minimally coupled scalar and electromagnetic test fields can damp
more slowly or more rapidly than in Schwarzschild, with crossovers at
different horizon radii at finite multipoles. Orbital, optical, and thermal
observables become nonmonotonic in the horizon radius at $b_1\simeq0.6499$,
$b_2\simeq0.8367$, and $b_3\simeq0.8729$, respectively. Near each critical
coupling, the separation between the stationary points scales as
$(b-b_i)^{1/2}$, and the difference in the observable between them scales as
$(b-b_i)^{3/2}$. The ISCO and shadow minima enter the interval with positive
heat capacity at different couplings. These comparisons concern the exterior
geometry, test fields, and local thermal response. The dynamical stability
of the colored solutions remains open.
\end{abstract}

\maketitle

\section{Introduction}
\label{sec:intro}

Under the assumptions of the black hole uniqueness theorems, stationary,
asymptotically flat black holes in Einstein--Maxwell theory are characterized
by their mass, angular momentum, and electromagnetic charges~\cite{Chrusciel:2012jk}. This
characterization, however, does not necessarily extend to gravitational
systems coupled to more general matter fields. A notable example arises
in Einstein--Yang--Mills (EYM) theory, in which the non-Abelian nature of
the gauge field allows for configurations without counterparts in
Einstein--Maxwell theory. The discovery of globally regular,
self-gravitating SU(2) Yang--Mills solutions by Bartnik and
McKinnon~\cite{BM1988} paved the way for the construction of their black
hole counterparts by Volkov and Gal'tsov~\cite{VG1989} and
Bizo\'n~\cite{Bizon1990}, whose existence was subsequently established
rigorously in Ref.~\cite{SmollerWassermanYau1993}.

These solutions, commonly referred to as colored black holes, support a
nontrivial magnetic gauge field outside the event horizon despite having
vanishing asymptotic Yang--Mills charge. In the spherically symmetric
sector, the gauge configuration is described by a radial amplitude $w(r)$,
which approaches one of the vacuum values, $w=\pm1$, at spatial infinity.
For a given horizon radius, the solutions are classified by the number of
nodes of this amplitude outside the horizon. The energy-momentum
distribution of the gauge field contributes to the spacetime geometry,
giving rise to non-Abelian hair that cannot be characterized by a
conventional magnetic monopole charge. For a review of gravitating
non-Abelian gauge fields and their associated black hole solutions, see
Ref.~\cite{VolkovGaltsov1999}.

Colored black holes in conventional EYM theory provide a baseline for
testing changes to the gauge field action. Although Yang--Mills fields
possess intrinsic self-interactions due to their non-Abelian structure, the
conventional Yang--Mills Lagrangian is linear in the quadratic field
invariant. Allowing a nonlinear dependence on this invariant modifies both
the gauge field dynamics and its contribution to the spacetime curvature. A
historical precedent for this approach is provided by Born--Infeld
electrodynamics~\cite{BornInfeld1934}. Non-Abelian extensions, including
those with power-law Lagrangians, yield black hole solutions in which
nonlinear gauge effects can be studied in the strong-field
regime~\cite{Mazhari2008,Mazhari2009,Mazhari2011}.
Dyadichev and Gal'tsov constructed black holes with
non-Abelian hair in Einstein--Born--Infeld theory, providing a precedent
for studying colored solutions with a nonlinear gauge field
action~\cite{DyadichevGaltsov2000}.

Much of the phenomenological research on Yang--Mills black holes has
focused on magnetically charged configurations, often constructed using
the Wu--Yang ansatz~\cite{WuYang1969}. Within the spherically symmetric
magnetic sector, this ansatz corresponds to a constant gauge amplitude,
$w(r)\equiv0$, in contrast to the radial profile of colored solutions.
The optical and spectral properties of magnetically charged black holes
have been investigated in both conventional and nonlinear Yang--Mills
theories, with particular attention to photon spheres, shadows, and
quasinormal modes
(QNMs)~\cite{GuoMiao2020,GuoMiaoEikonal2020,GogoiBora2023,RinconGomez2024,Luo2026}.
Related studies have also examined the influence of nonminimal couplings
between the gauge field and spacetime curvature on these
observables~\cite{Jusufi2021,GogoiPong2024,Lutfuoglu2025,Dubinsky2025,Chen2026}.
The results obtained for magnetically charged configurations cannot,
however, be directly extended to the colored sector, where both the
radial variation and the self-interactions of the gauge field contribute
to the geometry.

Reference~\cite{Muniz2026} constructed asymptotically flat colored black
holes in a logarithmic extension of EYM theory. These solutions continuously
approach their conventional EYM counterparts as the logarithmic deformation
is weakened, while retaining their non-Abelian hair. This limiting behavior
provides a natural framework for distinguishing the deviations from
Schwarzschild already present in conventional colored EYM solutions from
those introduced by the additional nonlinearity of the gauge field action.

For sufficiently strong nonlinearities, the Yang--Mills equations may lose
hyperbolicity near the event horizon, compromising the well-posedness of the
gauge field evolution~\cite{Muniz2026}. Even when hyperbolicity is
preserved, dynamical stability remains an open question, particularly in
view of the known instabilities of conventional colored EYM black holes
under coupled perturbations of the gauge field and
metric~\cite{Straumann1990,Zhou1991,VolkovInst1995}. Within a certain
region of the parameter space, the Hawking temperature exhibits a
nonmonotonic dependence on the horizon radius at fixed nonlinearity
parameter, developing two turning points that delimit a branch with positive
heat capacity~\cite{Muniz2026}. This behavior raises the question of whether
the orbital and optical properties of these black holes undergo a similar
qualitative reorganization.
Here we locate the critical coupling at which this pair
of thermal extrema first appears and compare it with the onset of
nonmonotonic behavior in the ISCO and shadow radii.

We study the strong-field phenomenology of the fundamental branch, whose
gauge amplitude has a single node outside the event horizon. Photon
trajectories and black hole shadows probe the geometry through the
propagation and capture of light, whereas timelike circular orbits,
particularly the innermost stable circular orbit (ISCO), characterize the
motion and orbital stability of massive particles. The quasinormal spectra
of minimally coupled scalar and electromagnetic test fields complement this
analysis by characterizing the oscillation and damping of field
perturbations on the same background geometry.

We systematically compare the optical, orbital, and spectral properties
of the logarithmic solutions with those of Schwarzschild and
conventional colored EYM black holes. We further investigate whether
the shadow can distinguish static colored black holes from rotating
Kerr geometries with equivalent ISCO radii, and examine the predicted
shadow sizes in light of estimates derived from Event Horizon Telescope
(EHT) observations of Sagittarius~A$^*$ (Sgr~A$^*$) and the central black
hole in Messier~87 (M87$^*$)~\cite{EHTSgrA2022,EHTM87VI2019}.
Finally, we determine whether the onset of nonmonotonic behavior in
the optical and orbital observables coincides with the emergence of
thermodynamic turning points or occurs under distinct conditions.

Section~\ref{sec:bg} introduces the theoretical framework and describes the
colored black hole solutions, including their numerical construction and
hyperbolicity conditions. Section~\ref{sec:shadow} is devoted to null
geodesics and optical properties, including a comparison with EHT
observations. In Sec.~\ref{sec:isco}, we investigate timelike circular
orbits and compare the shadow and ISCO properties with those of Kerr black
holes. Section~\ref{sec:qnm} addresses the quasinormal spectra of
scalar and electromagnetic test fields and their connection with unstable
circular null orbits. Section~\ref{sec:thermo} compares the orbital,
optical, and thermodynamic properties. Finally, our conclusions are
presented in Sec.~\ref{sec:concl}. Throughout this work, we adopt natural
units, $c=\hbar=1$, while keeping Newton's constant $G$ explicit.

\section{Colored black holes in logarithmic nonlinear Yang--Mills theory}
\label{sec:bg}

\subsection{Theoretical framework and black hole solutions}
\label{subsec:theoretical_framework}

We adopt the logarithmic Einstein--Yang--Mills model investigated
in Ref.~\cite{Muniz2026}, which admits static, spherically symmetric,
and asymptotically flat colored black hole solutions. For completeness
and to establish the conventions used in our subsequent analysis,
we summarize the theoretical framework and the equations governing
these configurations.

In four dimensions, we minimally couple an $\mathrm{SU}(2)$ Yang--Mills
field with a logarithmic Lagrangian to general relativity. The action is
\begin{equation}
    \mathcal{S}=\int d^4x\sqrt{-g}
    \left[\frac{R}{16\pi G}+\mathcal{L}(X_{\mathrm{phys}})\right],
    \label{eq:action}
\end{equation}
where $R$ is the Ricci scalar, $G$ is Newton's constant, and
$g=\det(g_{\mu\nu})$ denotes the determinant of the spacetime metric. The
gauge field Lagrangian depends on the quadratic Yang--Mills invariant
\begin{equation}
    X_{\mathrm{phys}}=\frac{1}{4}
    F_{\mu\nu}^{a}F^{a\,\mu\nu},
    \label{eq:ym_invariant}
\end{equation}
where the field strength associated with the gauge potential $A_{\mu}^{a}$
is defined as
\begin{equation}
    F_{\mu\nu}^{a}=\partial_{\mu}A_{\nu}^{a}
    -\partial_{\nu}A_{\mu}^{a}
    -g_{\mathrm{YM}}\epsilon^{abc}A_{\mu}^{b}A_{\nu}^{c}.
    \label{eq:ym_field_strength}
\end{equation}
Here, $g_{\mathrm{YM}}>0$ is the Yang--Mills coupling constant,
$\epsilon^{abc}$ are the structure constants of $\mathrm{SU}(2)$, and the
internal indices $a,b,c$ run from $1$ to $3$.

The logarithmic extension of the conventional Yang--Mills Lagrangian takes
the form
\begin{equation}
    \mathcal{L}(X_{\mathrm{phys}})
    =-\beta^2\ln\left(1+\frac{X_{\mathrm{phys}}}{\beta^2}\right),
    \label{eq:lag}
\end{equation}
where $\beta>0$ sets the characteristic scale of the additional gauge field
nonlinearity. In the weakly nonlinear regime,
$|X_{\mathrm{phys}}|/\beta^2\ll1$, the Lagrangian admits the expansion
\begin{equation}
    \mathcal{L}(X_{\mathrm{phys}})
    =-X_{\mathrm{phys}}
    +\frac{X_{\mathrm{phys}}^2}{2\beta^2}
    +\mathcal{O}\left(\frac{X_{\mathrm{phys}}^3}{\beta^4}\right).
    \label{eq:lag_expansion}
\end{equation}
Thus, the conventional EYM theory is recovered in the limit
$\beta\to\infty$, with the leading correction being quadratic in the
Yang--Mills invariant.

We restrict our attention to static, spherically symmetric spacetimes,
for which the line element can be written in terms of the areal
radius $r$ as
\begin{equation}
    ds^2=-N(r)S^2(r)\,dt^2+\frac{dr^2}{N(r)}
    +r^2d\Omega^2,
    \label{eq:metric}
\end{equation}
where $d\Omega^2=d\theta^2+\sin^2\theta\,d\varphi^2$ denotes the
line element of the unit two-sphere. The radial metric function
$N(r)$ is parametrized in terms of the geometrized mass function
$m(r)$ as
\begin{equation}
    N(r)=1-\frac{2m(r)}{r},
    \label{eq:metric_function}
\end{equation}
while $S(r)$ accounts for the additional gravitational redshift
generated by the matter distribution. Unlike in Schwarzschild
and Reissner--Nordstr\"om spacetimes, the product of the temporal
and radial metric components is not generally equal to $-1$,
since $g_{tt}g_{rr}=-S^2(r)$. The distinction between these two
metric functions will be relevant to the subsequent analysis
of geodesic motion and field perturbations.

For the Yang--Mills sector, we adopt a static, purely magnetic
configuration compatible with spherical symmetry. In a gauge
where $A_t^a=A_r^a=0$, the nonvanishing components of the gauge
potential are given by
\begin{equation}
    A_\theta^a=\frac{1-w(r)}{g_{\mathrm{YM}}}\,
    \hat{\varphi}^{\,a},\qquad
    A_\varphi^a=-\frac{1-w(r)}{g_{\mathrm{YM}}}\,
    \sin\theta\,\hat{\theta}^{\,a},
    \label{eq:ansatz}
\end{equation}
where $\hat{\theta}^{\,a}$ and $\hat{\varphi}^{\,a}$ are the angular
unit vectors of a right-handed spherical basis in the internal
$\mathrm{SU}(2)$ space. This identification between spatial and
internal angular directions ensures spherical symmetry up to
gauge transformations. The gauge configuration is thus entirely
determined by the radial amplitude $w(r)$. The constant
configurations $w(r)\equiv\pm1$ correspond to pure-gauge vacua,
whereas $w(r)\equiv0$ describes the magnetically charged Wu--Yang
configuration. The colored solutions considered here are instead
characterized by a nonconstant radial profile.

Substituting the metric~\eqref{eq:metric} and the gauge field
ansatz~\eqref{eq:ansatz} into Eq.~\eqref{eq:ym_invariant}, we obtain
\begin{equation}
    X_{\mathrm{phys}}=\frac{1}{g_{\mathrm{YM}}^2}
    \left[
        \frac{N(r)w'^2(r)}{r^2}
        +\frac{\left(1-w^2(r)\right)^2}{2r^4}
    \right],
    \label{eq:ym_invariant_explicit}
\end{equation}
where a prime denotes differentiation with respect to $r$. The two
contributions arise, respectively, from the radial variation of the gauge
amplitude and the angular components of the non-Abelian field strength. Both
enter the logarithmic Lagrangian~\eqref{eq:lag}, thereby coupling the
nonlinear gauge field dynamics to the spacetime geometry.

Variation of the action~\eqref{eq:action} with respect to the metric
and the gauge potential yields the coupled Einstein--Yang--Mills
equations,
\begin{align}
    G_{\mu\nu}&=8\pi G\,T_{\mu\nu},
    \label{eq:einstein_equations}\\
    D_\mu\left(\mathcal{L}_{X_{\mathrm{phys}}}
    F^{a\,\mu\nu}\right)&=0,
    \label{eq:ym_equations}
\end{align}
where $\mathcal{L}_{X_{\mathrm{phys}}}
=\partial\mathcal{L}/\partial X_{\mathrm{phys}}$ and $D_\mu$
denotes the covariant derivative incorporating both the spacetime
connection and the non-Abelian gauge connection. The energy-momentum
tensor associated with the gauge field is given by
\begin{equation}
    T_{\mu\nu}
    =g_{\mu\nu}\mathcal{L}
    -\mathcal{L}_{X_{\mathrm{phys}}}
    F_{\mu\rho}^{a}F_{\nu}^{a\,\rho}.
    \label{eq:energy_momentum}
\end{equation}

To express the field equations in dimensionless form, we introduce the
characteristic Einstein--Yang--Mills length scale
\begin{equation}
    \lEYM=\frac{\sqrt{4\pi G}}{g_{\mathrm{YM}}},
    \label{eq:eym_scale}
\end{equation}
and define the dimensionless coordinates and mass function as
\begin{equation}
    \bar{r}=\frac{r}{\lEYM},\qquad
    \bar{t}=\frac{t}{\lEYM},\qquad
    \bar{m}=\frac{m}{\lEYM}.
    \label{eq:dimensionless_variables}
\end{equation}
The Yang--Mills invariant and the nonlinearity parameter are rescaled
according to
\begin{equation}
    X=g_{\mathrm{YM}}^2\lEYM^4 X_{\mathrm{phys}},
    \qquad
    b=g_{\mathrm{YM}}\beta\lEYM^2.
    \label{eq:dimensionless_parameters}
\end{equation}
With these definitions, the dimensionless gauge field Lagrangian takes the
form
\begin{equation}
    \mathcal{L}_{\mathrm{red}}(X)
    \equiv g_{\mathrm{YM}}^2\lEYM^4
    \mathcal{L}(X_{\mathrm{phys}})
    =-b^2\ln\left(1+\frac{X}{b^2}\right).
    \label{eq:dimensionless_lagrangian}
\end{equation}
Henceforth, we omit the bars on the dimensionless quantities for notational
simplicity, restoring the corresponding physical scales whenever necessary.

In terms of these variables, the Yang--Mills invariant
in Eq.~\eqref{eq:ym_invariant_explicit} becomes
\begin{equation}
    X=\frac{Nw'^2}{r^2}
    +\frac{(1-w^2)^2}{2r^4},
    \label{eq:dimensionless_invariant}
\end{equation}
where primes now denote derivatives with respect to the
dimensionless radial coordinate. It is also convenient to define
\begin{equation}
    P(X)\equiv-\frac{\partial\mathcal{L}_{\mathrm{red}}}{\partial X}
    =\left(1+\frac{X}{b^2}\right)^{-1},
    \label{eq:effective_coupling}
\end{equation}
which encodes the nonlinear modification of the Yang--Mills
equations.

Substituting the metric~\eqref{eq:metric} and the magnetic
ansatz~\eqref{eq:ansatz} into the covariant field equations,
we obtain the following system of coupled ordinary differential
equations:
\begin{align}
    m'&=r^2b^2\ln\left(1+\frac{X}{b^2}\right),
    \label{eq:mp}\\
    \frac{S'}{S}&=\frac{2Pw'^2}{r},
    \label{eq:Sp}\\
    \left(SNPw'\right)'&=\frac{SPw(w^2-1)}{r^2}.
    \label{eq:wp}
\end{align}
The first two equations determine the spacetime geometry,
whereas the third governs the radial evolution of the gauge
amplitude. In particular, Eq.~\eqref{eq:Sp} shows that the radial
variation of the gauge field prevents $S(r)$ from being constant
for nontrivial colored configurations. The geometry and the gauge
field must therefore be determined self-consistently by solving
the coupled system.

In the limit $b\to\infty$, one has $P\to1$ and
$b^2\ln(1+X/b^2)\to X$, so that
Eqs.~\eqref{eq:mp}--\eqref{eq:wp} recover the conventional
Einstein--Yang--Mills equations.

To construct asymptotically flat black hole solutions, we impose
appropriate boundary conditions at the event horizon and at spatial
infinity. We consider a regular, nonextremal event horizon located at
$r=r_h$, where
\begin{equation}
    N(r_h)=0,\qquad N'(r_h)>0.
    \label{eq:horizon_conditions}
\end{equation}
According to Eq.~\eqref{eq:metric_function}, the horizon condition
fixes the mass function as $m(r_h)=r_h/2$. Assuming that $S(r)$ and
$w(r)$ are regular at the horizon, with $S(r_h)>0$, the Yang--Mills
invariant reduces to
\begin{equation}
    X_h=\frac{(1-w_h^2)^2}{2r_h^4},
    \label{eq:horizon_invariant}
\end{equation}
where $w_h\equiv w(r_h)$ and the subscript $h$ denotes evaluation
at the horizon.

Evaluating Eqs.~\eqref{eq:mp} and \eqref{eq:metric_function}
at $r=r_h$, we obtain
\begin{align}
    m'_h&=r_h^2b^2\ln\left(1+\frac{X_h}{b^2}\right),
    \label{eq:horizon_mass_derivative}\\
    N'_h&=\frac{1-2m'_h}{r_h}.
    \label{eq:horizon_metric_derivative}
\end{align}
Regularity of the Yang--Mills equation~\eqref{eq:wp} then requires
\begin{equation}
    w'_h=\frac{w_h(w_h^2-1)}{r_h^2N'_h},
    \label{eq:horizon_gauge_derivative}
\end{equation}
while Eq.~\eqref{eq:Sp} determines the corresponding derivative
of the redshift function,
\begin{equation}
    S'_h=\frac{2S_hP_hw_h'^2}{r_h},
    \label{eq:horizon_redshift_derivative}
\end{equation}
with $P_h=P(X_h)$ and $S_h=S(r_h)$. These relations determine
the leading-order behavior of the fields near the horizon,
providing regular initial data for the numerical integration
of the field equations.

At spatial infinity, asymptotic flatness and the absence of
an asymptotic Yang--Mills charge require
\begin{equation}
    N(r)\to1,\qquad S(r)\to1,\qquad w(r)\to\pm1,
    \qquad r\to\infty.
    \label{eq:asymptotic_conditions}
\end{equation}
The condition $S(\infty)=1$ fixes the normalization of the
time coordinate, while the asymptotic value of the mass
function determines the geometrized Arnowitt--Deser--Misner
(ADM) mass. In the dimensionless variables introduced above,
this relation reads
\begin{equation}
    \lim_{r\to\infty}m(r)=M,
    \label{eq:adm_mass}
\end{equation}
where $M=GM_{\mathrm{ADM}}/\lEYM$ denotes the dimensionless
geometrized ADM mass, with $M_{\mathrm{ADM}}$ being the
physical ADM mass.

For given values of $b$ and $r_h$, the horizon value
$w_h$ is determined by requiring the gauge field
to approach a vacuum configuration at infinity,
while the normalization of $S(r)$ is fixed by
the asymptotic condition $S(\infty)=1$.
The resulting colored black hole solutions are
classified by the number of nodes of the gauge
amplitude outside the event horizon.
In what follows, we focus on the fundamental
one-node branch and, exploiting the symmetry
$w\to-w$ of the field equations, adopt the
convention $w_h>0$ and $w(\infty)=-1$.

\subsection{Numerical construction and exterior geometry}
\label{subsec:numerical_construction}

With the horizon and asymptotic conditions above,
Eqs.~\eqref{eq:mp}--\eqref{eq:wp} form a nonlinear two-point boundary value
problem. To avoid the coordinate singularity at $r=r_h$, the numerical
domain begins at $r=r_h+\varepsilon$, with $\varepsilon>0$ sufficiently
small. The regular near-horizon behavior of the fields is described by the
expansions
\begin{align}
    m(r_h+\varepsilon)
    &=\frac{r_h}{2}+m'_h\varepsilon
    +\mathcal{O}(\varepsilon^2),\\
    S(r_h+\varepsilon)
    &=S_h+S'_h\varepsilon
    +\mathcal{O}(\varepsilon^2),\\
    w(r_h+\varepsilon)
    &=w_h+w'_h\varepsilon
    +\mathcal{O}(\varepsilon^2),
    \label{eq:numerical_initial_conditions}
\end{align}
where the first-order coefficients follow from the horizon regularity
conditions. The numerical boundary conditions derived from these expansions
are specified in Appendix~\ref{app:background}.

To obtain the outer boundary condition for the gauge amplitude, we linearize
Eq.~\eqref{eq:wp} around the vacuum configuration $w=-1$, with
$w=-1+\eta(r)$ and $|\eta(r)|\ll1$, and retain the leading terms at large
radii,
\begin{equation}
    \eta''-\frac{2}{r^2}\eta\simeq0.
    \label{eq:asymptotic_gauge_equation}
\end{equation}
The corresponding solutions contain a growing mode proportional to $r^2$ and
a decaying mode proportional to $r^{-1}$. Eliminating the former yields the
asymptotic behavior
\begin{equation}
    w(r)=-1+\frac{a_w}{r}+\mathcal{O}(r^{-2}),
    \label{eq:asymptotic_gauge_profile}
\end{equation}
where $a_w$ characterizes the leading asymptotic amplitude of the
non-Abelian field. This behavior motivates the Robin boundary
condition~\cite{Muniz2026}
\begin{equation}
    \mathcal{R}(R)\equiv w'(R)+\frac{w(R)+1}{R}=0,
    \label{eq:robin_condition}
\end{equation}
imposed at a sufficiently large but finite outer boundary $R$.

For each pair $(b,r_h)$, the coupled field equations are solved using an
adaptive collocation method, with the horizon gauge amplitude $w_h$ treated
as an additional unknown of the boundary value problem. The regular horizon
conditions and the outer boundary condition~\eqref{eq:robin_condition} are
imposed simultaneously. Neighboring configurations are constructed by
numerical continuation in the model parameters, retaining solutions with
exactly one exterior node.

At the finite outer boundary $R$, we normalize the time coordinate and
estimate the dimensionless geometrized ADM mass by setting
\begin{equation}
    S(R)=1,
    \qquad
    M\simeq m(R).
    \label{eq:numerical_normalization}
\end{equation}
The numerical sensitivity of the reconstructed backgrounds is assessed by
varying the outer boundary, the near-horizon offset, and the collocation
tolerance. The numerical implementation and the corresponding consistency
checks are described in Appendix~\ref{app:background}.

To characterize the gravitational imprint of the non-Abelian field, we adopt
two reference geometries: the Schwarzschild black hole, which contains no
gauge field contribution, and the conventional colored EYM black hole,
recovered in the limit $b\to\infty$. In our numerical analysis, the solution
with $b=100$ provides a sufficiently accurate approximation to the latter,
as verified by comparison with the solutions of the conventional EYM
equations. Unless otherwise stated, we initially consider configurations
with a fixed dimensionless horizon radius $r_h=1$, allowing us to examine
the effects of the logarithmic deformation along the same nodal branch.

Integrating Eq.~\eqref{eq:mp} from the event horizon to infinity gives the
mass contribution of the Yang--Mills field. Using the definition of the ADM
mass in Eq.~\eqref{eq:adm_mass}, we obtain
\begin{equation}
    M=\frac{r_h}{2}
    +\int_{r_h}^{\infty}
    \tilde{r}^{\,2}b^2
    \ln\left(1+\frac{X(\tilde{r})}{b^2}\right)
    d\tilde{r}.
    \label{eq:adm_mass_integral}
\end{equation}
The first term represents the value of the mass function at the horizon,
whereas the second accounts for the contribution of the exterior gauge field
energy density to the total mass. To quantify its radial distribution, we
introduce the dimensionless exterior mass fraction
\begin{equation}
    \mathcal{F}_m(r)
    \equiv\frac{M-m(r)}{M},
    \label{eq:exterior_mass_fraction}
\end{equation}
which measures the fraction of the ADM mass contributed by the gauge field
beyond a given radius $r$. Since $X\geq0$ throughout the static exterior,
Eq.~\eqref{eq:mp} implies that $m(r)$ is nondecreasing. Consequently,
$\mathcal{F}_m(r)$ decreases from its horizon value,
$\mathcal{F}_m(r_h)=1-r_h/(2M)$, and vanishes at spatial infinity.

The gauge field also affects the geometry through the redshift function.
Integrating Eq.~\eqref{eq:Sp} subject to the asymptotic normalization
$S(\infty)=1$ yields
\begin{equation}
    S(r)=\exp\left[
    -2\int_r^{\infty}
    \frac{P(X(\tilde{r}))w'^2(\tilde{r})}{\tilde{r}}
    d\tilde{r}
    \right].
    \label{eq:redshift_integral}
\end{equation}
This expression relates the additional gravitational redshift to the radial
variation of the gauge amplitude, weighted by the nonlinear function $P(X)$.
Since $P(X)>0$ in the exterior, the redshift function satisfies
$0<S(r)\leq1$ and approaches unity monotonically. For constant gauge
configurations, $w'\equiv0$, this contribution is absent and $S(r)\equiv1$.

The temporal metric function,
\begin{equation}
    f(r)\equiv N(r)S^2(r)
    =\left(1-\frac{2m(r)}{r}\right)S^2(r),
    \label{eq:temporal_metric_function}
\end{equation}
therefore incorporates two distinct effects of the non-Abelian
field: the modification of the radial mass distribution and
the additional redshift associated with its spatial variation.
Their combined influence determines the departures from the
Schwarzschild geometry and provides the basis for interpreting
the optical, orbital, and spectral properties investigated
in the following sections.

To quantify the departure from the Schwarzschild geometry, we compare the
temporal metric function $f(r)$ with that of a Schwarzschild black hole of
the same ADM mass. In the dimensionless variables adopted here, the
corresponding deviation is defined as
\begin{equation}
    \Delta f(r)\equiv f(r)-\left(1-\frac{2M}{r}\right).
    \label{eq:metric_deviation}
\end{equation}
Using Eqs.~\eqref{eq:exterior_mass_fraction} and
\eqref{eq:temporal_metric_function}, this quantity can be decomposed exactly
as
\begin{equation}
    \Delta f(r)=
    \frac{2M}{r}\mathcal{F}_m(r)
    -N(r)\left[1-S^2(r)\right].
    \label{eq:metric_deviation_decomposition}
\end{equation}
Matter outside a given radius contributes positively to the deviation from
Schwarzschild. The additional gravitational redshift contributes negatively.

\begin{figure*}[t]
    \centering
    \includegraphics[width=\textwidth]{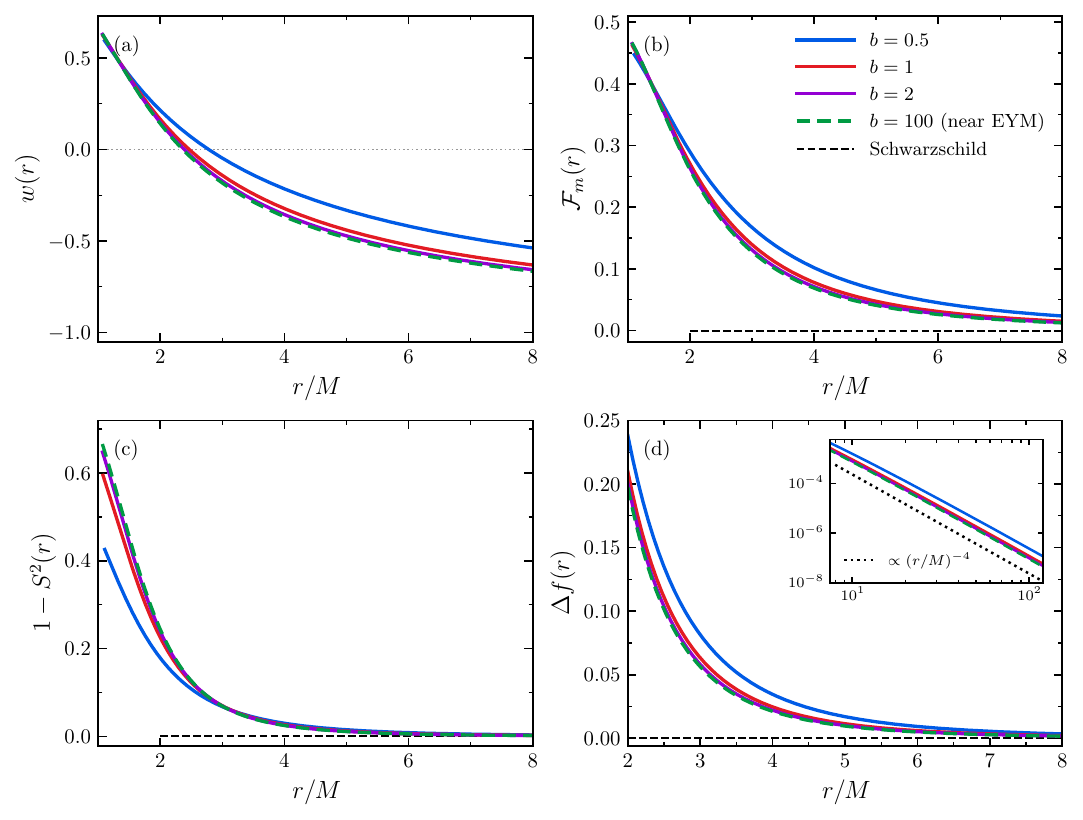}
    \caption{Exterior structure of the fundamental one-node colored
    black holes for a fixed dimensionless horizon radius $r_h=1$
    and different values of the nonlinearity parameter $b$.
    The panels display (a) the gauge amplitude $w(r)$,
    (b) the exterior mass fraction $\mathcal{F}_m(r)$,
    (c) the additional redshift contribution $1-S^2(r)$,
    and (d) the deviation of the temporal metric function from
    its Schwarzschild counterpart, $\Delta f(r)$.
    In all panels, the radial coordinate is normalized by the
    corresponding dimensionless geometrized ADM mass $M$.
    The green dashed curves approximate the conventional colored
    EYM limit, while the black dashed lines represent the
    Schwarzschild reference.
    The comparison in panel (d) is performed at equal ADM mass
    and restricted to the common exterior region, $r/M\geq2$.
    The inset shows the asymptotic decay of $\Delta f(r)$ on a
    log--log scale, with the black dotted line representing
    a reference power law proportional to $(r/M)^{-4}$.}
    \label{fig_colored_exterior_panel}
\end{figure*}

Figure~\ref{fig_colored_exterior_panel} illustrates how these effects
depend on the logarithmic nonlinearity. As shown in panel (a),
decreasing $b$ shifts the node of the gauge amplitude outward
and delays its approach to the asymptotic vacuum. This behavior,
previously identified in Ref.~\cite{Muniz2026}, is accompanied
by a redistribution of the exterior mass contribution, as
evidenced by panel (b). Although stronger nonlinearities reduce
the total fraction of the ADM mass associated with the field
outside the horizon, they increase the fraction remaining beyond
intermediate radii. For instance, the exterior mass fraction at
the horizon decreases from approximately $46.65\%$ for $b=100$
to $44.74\%$ for $b=0.5$, whereas at $r/M=3$ it increases from
$12.77\%$ to $16.73\%$. Thus, the reduction in the total exterior
mass contribution does not imply a uniform suppression of the
gravitational influence of the non-Abelian field.

A similar radial dependence emerges in the additional redshift contribution,
shown in panel (c). Near the horizon, stronger nonlinearities substantially
reduce $1-S^2(r)$. However, the ordering of the curves is reversed at
intermediate radii, with pairwise crossings occurring within $2.78\lesssim
r/M\lesssim3.18$. This behavior reflects the combined dependence of the
redshift function on the nonlinear factor $P(X)$ and the radial gradient of
the gauge amplitude, as expressed in Eq.~\eqref{eq:redshift_integral}. The
logarithmic deformation changes both the magnitude and radial distribution
of the additional gravitational redshift.

In the common exterior region shown in panel (d), the positive contribution
associated with the mass distribution dominates over the redshift term,
yielding $\Delta f(r)>0$. As $b$ decreases, the deviation from Schwarzschild
grows even as the total exterior mass contribution falls. The radial
distribution of the non-Abelian field therefore matters for the strong-field
geometry.

At large radii, the asymptotic expansion derived in Ref.~\cite{Muniz2026}
gives
\begin{equation}
    f(r)=1-\frac{2M}{r}
    +\frac{a_w^2}{r^4}+\mathcal{O}(r^{-5}),
    \label{eq:asymptotic_temporal_metric}
\end{equation}
where $a_w$ is the asymptotic gauge field coefficient introduced in
Eq.~\eqref{eq:asymptotic_gauge_profile}. Consequently,
\begin{equation}
    \Delta f(r)=\frac{a_w^2}{r^4}
    +\mathcal{O}(r^{-5}).
    \label{eq:asymptotic_metric_deviation}
\end{equation}
In the inset of panel (d), the fitted logarithmic slopes range from
approximately $-3.97$ to $-4.00$ over $80\leq r/M\leq120$, in agreement with
this asymptotic decay. The departures from Schwarzschild are therefore
rapidly suppressed in the far field, motivating the investigation of
optical, orbital, and spectral properties as probes of the strong-field
geometry.

\subsection{Hyperbolicity and physical admissibility}
\label{subsec:hyperbolicity}

Regularity and asymptotic flatness of a static solution do not guarantee
hyperbolicity of the dynamical equations. The nonlinear dependence of the
Lagrangian on the Yang--Mills invariant changes the characteristics of the
gauge equations and restricts the admissible backgrounds.

Following the characteristic analysis of Ref.~\cite{Muniz2026}, we decompose
the dimensionless Yang--Mills invariant as
\begin{equation}
    X=U+V,\qquad
    U=\frac{Nw'^2}{r^2},\qquad
    V=\frac{(1-w^2)^2}{2r^4},
    \label{eq:invariant_decomposition}
\end{equation}
where $U$ and $V$ encode the radial and angular contributions to the
magnetic field strength, respectively. For the purely magnetic
configurations considered here, the nontrivial radial and transverse
characteristic factors are given by
\begin{equation}
    \mathcal{H}_r=1-\frac{2PU}{b^2},\qquad
    \mathcal{H}_\perp=1-\frac{P(U+2V)}{b^2}.
    \label{eq:ym-characteristics}
\end{equation}
Hyperbolicity of the gauge field equations requires
\begin{equation}
    \mathcal{H}_r(r)>0,\qquad
    \mathcal{H}_\perp(r)>0
    \label{eq:hyperbolicity_conditions}
\end{equation}
throughout the exterior region. When these conditions are satisfied, the
extraordinary gauge field characteristics remain within or on the
gravitational null cone
\cite{Muniz2026}.

At the event horizon, the regularity conditions imply
$U_h=0$ and $V_h=X_h$. Consequently,
\begin{equation}
    \mathcal{H}_{r,h}=1,\qquad
    \mathcal{H}_{\perp,h}
    =\frac{1-X_h/b^2}{1+X_h/b^2},
    \label{eq:horizon_characteristics}
\end{equation}
and the hyperbolicity condition at the horizon reduces to
\begin{equation}
    \frac{X_h}{b^2}
    =\frac{(1-w_h^2)^2}{2b^2r_h^4}<1.
    \label{eq:hyp-horizon}
\end{equation}
Although this inequality provides a convenient local criterion for excluding nonhyperbolic configurations, its satisfaction at the horizon does not, in general, guarantee hyperbolicity throughout the exterior. We therefore evaluate both characteristic factors along each numerical solution.

For the configurations at fixed horizon radius displayed in
Fig.~\ref{fig_colored_exterior_panel}, both characteristic factors remain
positive throughout the sampled exterior. In contrast, the solution with
$b=0.25$ at $r_h=1$ exhibits a loss of hyperbolicity near the event horizon,
despite satisfying the static boundary conditions. Since the characteristic
factors depend on the entire background configuration, admissibility must be
assessed for each pair $(b,r_h)$ rather than inferred from the nonlinearity
parameter alone.

In the following sections, our physical comparisons are restricted to
backgrounds satisfying the exterior hyperbolicity conditions. Whenever
nonhyperbolic configurations are retained for comparison, they are
explicitly identified as formal continuations of the static branch.
Hyperbolicity alone leaves open the question of stability against coupled
gravitational and Yang--Mills perturbations. Minimally coupled test fields
propagate on the background spacetime metric. Our subsequent analysis
therefore characterizes the optical and orbital properties of the
hyperbolically admissible colored geometries and the spectra of test fields on
those backgrounds, without
assuming their dynamical stability.

\section{Null geodesics and optical properties}
\label{sec:shadow}

Having established the exterior geometry and the conditions
for its hyperbolic admissibility, we now investigate the
influence of the logarithmic Yang--Mills nonlinearity on
photon propagation and black hole shadows. Throughout this
section, we consider minimally coupled electromagnetic
radiation in the approximation of geometric optics, so that
photon trajectories follow null geodesics of the background
spacetime rather than the modified characteristics of the
nonlinear Yang--Mills sector.

\subsection{Null geodesics and photon spheres}
\label{subsec:null_geodesics}

Owing to spherical symmetry, photon motion can be restricted
without loss of generality to the equatorial plane,
$\theta=\pi/2$. The invariance of the metric~\eqref{eq:metric}
under time translations and azimuthal rotations gives rise
to the conserved quantities
\begin{equation}
    E=f(r)\dot{t},\qquad
    L=r^2\dot{\varphi},
    \label{eq:null_conserved_quantities}
\end{equation}
associated with the photon energy and angular momentum,
respectively. Here, a dot denotes differentiation with
respect to an affine parameter $\sigma$, and $f(r)$ is the
temporal metric function defined in
Eq.~\eqref{eq:temporal_metric_function}.

The null condition $g_{\mu\nu}\dot{x}^{\mu}\dot{x}^{\nu}=0$
then yields
\begin{equation}
    S^2(r)\dot{r}^{\,2}+L^2V_{\mathrm{ph}}(r)=E^2,
    \label{eq:null-radial-potential}
\end{equation}
where
\begin{equation}
    V_{\mathrm{ph}}(r)\equiv\frac{f(r)}{r^2}
    =\frac{N(r)S^2(r)}{r^2}
    \label{eq:photon_potential}
\end{equation}
defines the photon potential per unit squared angular
momentum. For nonradial trajectories, the radial equation
can be expressed in terms of the impact parameter
$\xi\equiv L/E$ as
\begin{equation}
    \frac{S^2(r)}{L^2}\dot{r}^{\,2}
    =\frac{1}{\xi^2}-V_{\mathrm{ph}}(r).
    \label{eq:null_radial_motion}
\end{equation}
The allowed radial regions are therefore determined by
$\xi^{-2}\geq V_{\mathrm{ph}}(r)$, with equality defining
the radial turning points. All quantities are expressed
in the dimensionless variables introduced in
Sec.~\ref{sec:bg}, so that the corresponding dimensional
impact parameter is $\xi_{\mathrm{phys}}=\lEYM\xi$.

As a consequence of horizon regularity and asymptotic
flatness, the photon potential satisfies
\begin{equation}
    V_{\mathrm{ph}}(r_h)=0,\qquad
    V_{\mathrm{ph}}(r)\sim\frac{1}{r^2}
    \quad\text{as}\quad r\to\infty.
    \label{eq:photon_potential_limits}
\end{equation}
Since $V_{\mathrm{ph}}(r)>0$ in the static exterior,
these properties imply the existence of at least one
exterior maximum. Circular null orbits correspond to
stationary points of the photon potential, and their
radii satisfy~\cite{Claudel2001}
\begin{equation}
    V_{\mathrm{ph}}'(r)=0
    \quad\Longleftrightarrow\quad
    rf'(r)-2f(r)=0.
    \label{eq:photonsphere}
\end{equation}
A nondegenerate maximum at $r=r_{\mathrm{ph}}$, with
$V_{\mathrm{ph}}''(r_{\mathrm{ph}})<0$, corresponds to
an unstable circular null orbit. When this maximum
controls photon capture from infinity, the associated
critical impact parameter is given by
\begin{equation}
    \xi_c=\frac{1}{\sqrt{V_{\mathrm{ph}}(r_{\mathrm{ph}})}}
    =\frac{r_{\mathrm{ph}}}{\sqrt{f(r_{\mathrm{ph}})}}.
    \label{eq:critical-impact}
\end{equation}
Thus, while $r_{\mathrm{ph}}$ characterizes the location
of the unstable circular orbit, $\xi_c$ determines the
asymptotic capture scale. Their relation depends explicitly
on the gravitational redshift at the photon sphere.

We characterize motion near the unstable circular orbit by its angular
frequency $\Omega_c$ and Lyapunov exponent $\lambda$, both measured with
respect to the asymptotically normalized coordinate time
\cite{CardosoEtAl2009}. These quantities are given by
\begin{align}
    \Omega_c
    &=\frac{\sqrt{f(r_{\mathrm{ph}})}}{r_{\mathrm{ph}}}
    =\frac{1}{\xi_c},
    \label{eq:photon_angular_frequency}\\
    \lambda^2
    &=-\frac{N(r_{\mathrm{ph}})r_{\mathrm{ph}}^2}{2}
    V_{\mathrm{ph}}''(r_{\mathrm{ph}})
    \nonumber\\
    &=\frac{N(r_{\mathrm{ph}})}{2r_{\mathrm{ph}}^2}
    \left[
        2f(r_{\mathrm{ph}})
        -r_{\mathrm{ph}}^2f''(r_{\mathrm{ph}})
    \right].
    \label{eq:photon_lyapunov}
\end{align}
The former determines the angular rate of photon motion along the circular
orbit, whereas the latter measures the exponential growth of small radial
displacements, $\delta r(t)\propto e^{\lambda t}$. Unlike the critical
impact parameter, the Lyapunov exponent depends explicitly on the radial
metric function $N(r)$ in addition to the temporal metric function and its
derivatives. These quantities will also provide the geometrical basis for
interpreting the quasinormal frequencies of the test fields in the eikonal regime in
Sec.~\ref{sec:qnm}.

For the Schwarzschild geometry, the corresponding
mass-normalized quantities reduce to
\begin{equation}
    \frac{r_{\mathrm{ph}}}{M}=3,\qquad
    \frac{\xi_c}{M}=3\sqrt{3},\qquad
    M\Omega_c=M\lambda=\frac{1}{3\sqrt{3}}.
    \label{eq:schwarzschild_optical_reference}
\end{equation}
These values provide the reference scales against which
the optical properties of the colored black holes will
be compared.

Using the decomposition of the exterior metric in
Sec.~\ref{subsec:numerical_construction},
Eq.~\eqref{eq:metric_deviation_decomposition}, we write the photon potential
as
\begin{equation}
    V_{\mathrm{ph}}(r)
    =V_{\mathrm{ph}}^{\mathrm{Schw}}(r)
    +\frac{2M}{r^3}\mathcal{F}_m(r)
    -\frac{N(r)}{r^2}\left[1-S^2(r)\right],
    \label{eq:photon_potential_decomposition}
\end{equation}
where $V_{\mathrm{ph}}^{\mathrm{Schw}}(r)=(1-2M/r)/r^2$ is the Schwarzschild
potential at equal ADM mass. The modifications of the photon barrier thus
reflect the competing effects of the exterior mass distribution and the
additional gravitational redshift. Although the former enhances the
potential relative to Schwarzschild, the latter partially compensates for
this contribution.

\begin{figure*}[t]
    \centering
    \includegraphics[width=\textwidth]{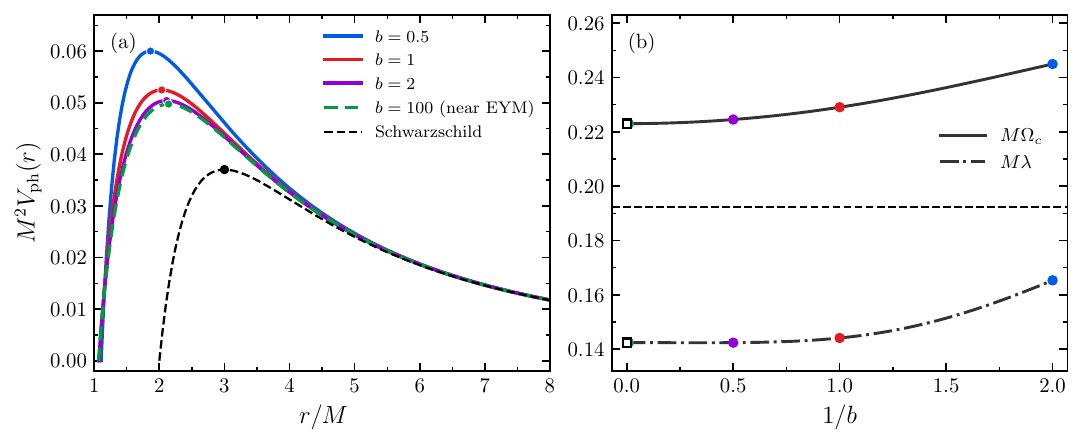}
    \caption{Photon potential and characteristic scales of
    unstable circular null orbits for the fundamental
    one-node colored black holes at $r_h=1$.
    Panel (a) displays the mass-normalized photon potential
    $M^2V_{\mathrm{ph}}(r)$ for different values of $b$,
    with circles marking the exterior maxima.
    Panel (b) shows the corresponding orbital frequency
    $M\Omega_c$ and Lyapunov exponent $M\lambda$ as functions
    of the inverse nonlinearity parameter $1/b$.
    The colored markers identify the configurations
    displayed in panel (a), while the open squares denote
    the conventional colored EYM limit.
    The black dashed lines represent the Schwarzschild
    reference.}
    \label{fig_photon_orbit_panel}
\end{figure*}

Figure~\ref{fig_photon_orbit_panel}(a) shows the photon potential in units set
by the ADM mass for the same configurations at fixed horizon radius considered
in
Fig.~\ref{fig_colored_exterior_panel}. Each profile exhibits a single
exterior maximum, corresponding to an unstable circular null orbit. Even in
the conventional colored EYM limit, the potential barrier is higher and its
peak occurs at a smaller radius in units of the ADM mass than in
Schwarzschild. The logarithmic deformation reinforces these differences: as
$b$ decreases from $100$ to $0.5$, the peak height increases from
$M^2V_{\mathrm{ph}}^{\max}\simeq0.04974$ to $0.06001$, while the
radius of the photon sphere decreases from $r_{\mathrm{ph}}/M\simeq2.143$ to
$1.864$. The corresponding critical impact parameter decreases from
$\xi_c/M\simeq4.484$ to $4.082$, indicating a reduction in the photon
capture scale.

Figure~\ref{fig_photon_orbit_panel}(b) shows the orbital frequency and
Lyapunov exponent as functions of $1/b$. This parametrization allows the
conventional colored EYM solution to be included explicitly at $1/b=0$.
Along the sampled hyperbolically admissible sequence, $M\Omega_c$ increases
monotonically with the strength of the logarithmic deformation, whereas
$M\lambda$ exhibits a weakly nonmonotonic behavior near the EYM limit before
increasing towards stronger nonlinearities.

All configurations in this sequence satisfy
\begin{equation}
    M\Omega_c>\frac{1}{3\sqrt{3}},
    \qquad
    M\lambda<\frac{1}{3\sqrt{3}}.
    \label{eq:photon_orbit_scale_comparison}
\end{equation}
Thus, relative to Schwarzschild, the unstable circular null orbits are
characterized by higher angular frequencies but lower radial instability
rates. This distinction reflects the different geometrical information
encoded in the height and curvature of the photon potential, together with
the independent contribution of the radial metric function $N(r)$. The
resulting separation between the orbital and instability timescales will be
relevant to the near-critical photon trajectories and the spectra of the test
fields considered below.

\subsection{Photon trajectories and orbital winding}
\label{subsec:photon_trajectories}

The critical impact parameter separates captured and
scattered photons, but does not fully characterize their
trajectories. Eliminating the affine parameter from
Eq.~\eqref{eq:null_radial_motion}, using the conserved
angular momentum in Eq.~\eqref{eq:null_conserved_quantities},
we obtain
\begin{equation}
    \left(\frac{dr}{d\varphi}\right)^2
    =\frac{r^4}{S^2(r)}
    \left[\frac{1}{\xi^2}-V_{\mathrm{ph}}(r)\right].
    \label{eq:photon-orbit}
\end{equation}
While the photon potential determines the accessible radial
regions, the additional factor $S(r)$ influences the
azimuthal evolution along the trajectory. Consequently,
the critical impact parameter alone does not determine the
complete null dynamics.

For photons incident from infinity, the single-barrier
structure identified in the preceding subsection separates
three qualitatively distinct trajectories. Photons with
$\xi<\xi_c$ overcome the potential barrier and reach the
event horizon, whereas those with $\xi>\xi_c$ are scattered
back to infinity after reaching an outer turning point
$r_t>r_{\mathrm{ph}}$, determined by
$V_{\mathrm{ph}}(r_t)=\xi^{-2}$.
At $\xi=\xi_c$, the incoming trajectory asymptotically
approaches the unstable circular null orbit, which acts as
the separatrix between capture and scattering.

To quantify the accumulated azimuthal motion, we introduce
the continuous orbit number
\begin{equation}
    n_{\mathrm{orb}}(\xi)
    =\frac{1}{2\pi}\int_{\gamma}|d\varphi|,
    \label{eq:orbit-number-definition}
\end{equation}
where $\gamma$ denotes the complete photon trajectory,
either from infinity to the event horizon or from infinity
back to infinity. The corresponding expressions for
captured and scattered photons are
\begin{align}
    n_{\mathrm{cap}}(\xi)
    &=\frac{1}{2\pi}
    \int_{r_h}^{\infty}
    \frac{S(r)\,dr}
    {r^2\sqrt{\xi^{-2}-V_{\mathrm{ph}}(r)}},
    \qquad 0<\xi<\xi_c,
    \label{eq:orbit-number-capture}\\
    n_{\mathrm{sca}}(\xi)
    &=\frac{1}{\pi}
    \int_{r_t}^{\infty}
    \frac{S(r)\,dr}
    {r^2\sqrt{\xi^{-2}-V_{\mathrm{ph}}(r)}},
    \qquad \xi>\xi_c.
    \label{eq:orbit-number-scattering}
\end{align}
The relative factor of two accounts for the incoming and
outgoing radial segments of the scattered trajectories.
In the radial limit, $\xi\to0$, one has
$n_{\mathrm{cap}}\to0$. Conversely, in the weak-deflection
regime, the scattering orbit number approaches
\begin{equation}
    n_{\mathrm{sca}}(\xi)
    =\frac{1}{2}+\frac{2M}{\pi\xi}
    +\mathcal{O}(\xi^{-2}),
    \qquad \xi\to\infty.
    \label{eq:orbit-number-weak-field}
\end{equation}
Here, the background parameters are held fixed in taking
the asymptotic limit. The corresponding deflection angle,
$\widehat{\alpha}=2\pi n_{\mathrm{sca}}-\pi$, therefore
recovers the leading Schwarzschild result.

Near the critical impact parameter, the relevant part of the photon
potential lies around its maximum. Expanding $V_{\mathrm{ph}}(r)$ about
$r=r_{\mathrm{ph}}$ gives
\begin{equation}
\begin{split}
    \xi^{-2}-V_{\mathrm{ph}}(r)
    ={}&\xi^{-2}-\xi_c^{-2}\\
    &-\frac{1}{2}V_{\mathrm{ph}}''(r_{\mathrm{ph}})
    (r-r_{\mathrm{ph}})^2\\
    &+\mathcal{O}\left((r-r_{\mathrm{ph}})^3\right).
    \label{eq:critical-potential-expansion}
\end{split}
\end{equation}
For a nondegenerate maximum, the angular integrals in
Eqs.~\eqref{eq:orbit-number-capture} and \eqref{eq:orbit-number-scattering}
exhibit a logarithmic divergence as $\xi\to\xi_c$, in agreement with the
strong-deflection formalism for scattered
photons~\cite{Bozza2002,Tsukamoto2017}. Evaluating the leading divergent
contribution for both branches and expressing its coefficient in terms of
the orbital frequency and Lyapunov exponent
\cite{Stefanov:2010xz}, we obtain
\begin{equation}
    n_{\mathrm{orb}}(\xi)
    =-\frac{\Omega_c}{2\pi\lambda}
    \ln\left|\frac{\xi}{\xi_c}-1\right|
    +\mathcal{O}(1),
    \qquad \xi\to\xi_c^\pm.
    \label{eq:orbit-number-critical}
\end{equation}
Although the finite contributions differ between the capture and scattering
branches, the leading logarithmic coefficient is identical for both.

Equation~\eqref{eq:orbit-number-critical} establishes a direct
connection between the local instability of the circular
null orbit and the accumulated azimuthal motion of
near-critical photons. In particular, a larger ratio
$\Omega_c/\lambda$ allows photons to complete more
revolutions for a given logarithmic reduction in their
relative distance from criticality. The critical impact
parameter determines the location of the divergence,
whereas the ratio between the orbital and instability
timescales determines its leading strength.

To organize the photon trajectories according to their
accumulated azimuthal motion, we adopt the winding
classification of Ref.~\cite{GrallaHolzWald2019}.
Direct, lensing, and photon-ring trajectories correspond
to $n_{\mathrm{orb}}<3/4$,
$3/4\leq n_{\mathrm{orb}}<5/4$, and
$n_{\mathrm{orb}}\geq5/4$, respectively.
These categories refer solely to the geometrical properties
of the trajectories and do not presuppose any particular
emission model.

\begin{figure*}[t]
    \centering
    \includegraphics[width=\textwidth]{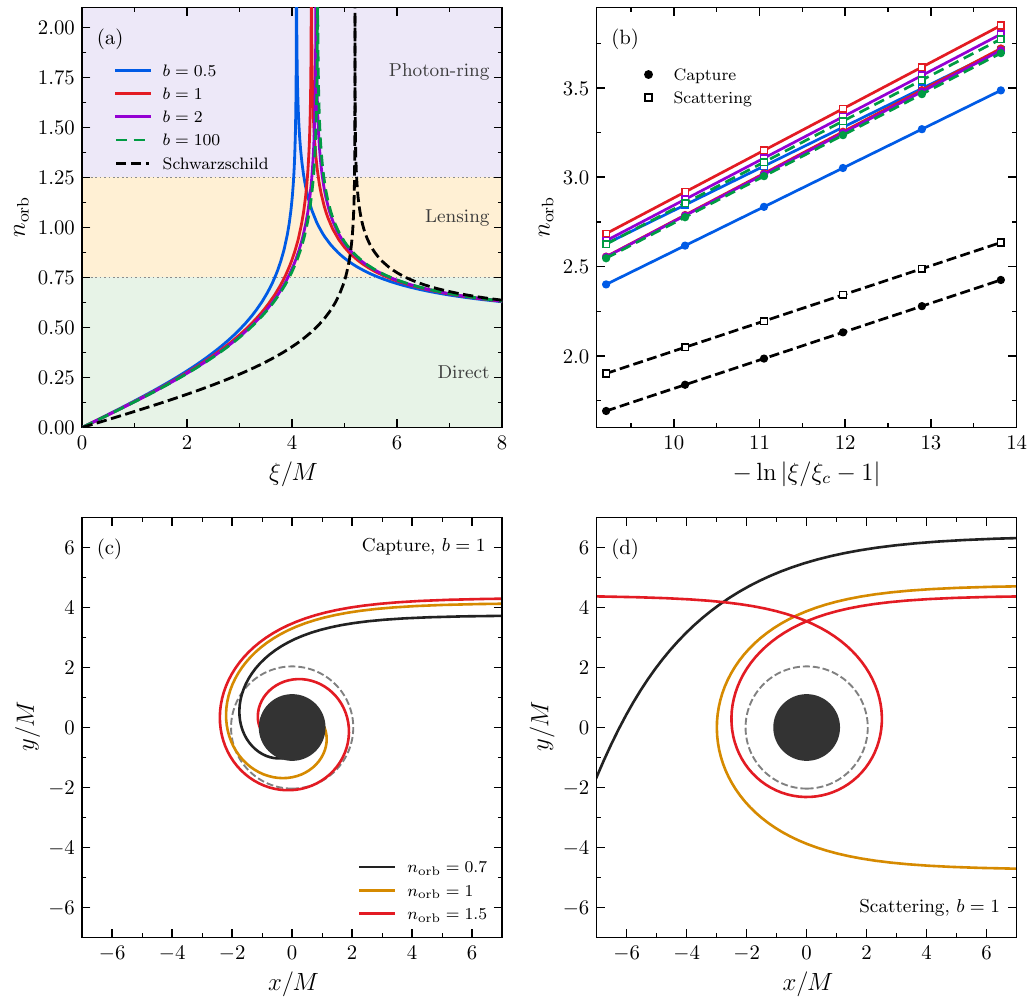}
    \caption{Photon trajectories and continuous orbit number
    for the fundamental one-node colored black holes
    at $r_h=1$.
    Panel (a) shows $n_{\mathrm{orb}}$ as a function of the
    mass-normalized impact parameter $\xi/M$, with the
    shaded regions identifying the direct, lensing, and
    photon-ring winding classes.
    Panel (b) displays the near-critical logarithmic
    behavior in the interval
    $10^{-6}\leq|\xi/\xi_c-1|\leq10^{-4}$,
    with filled circles and open squares identifying
    the capture and scattering branches, respectively.
    The black dashed curves in panels (a) and (b)
    represent the Schwarzschild reference.
    Panels (c) and (d) show representative captured
    and scattered trajectories for $b=1$, selected
    with identical orbit numbers in the three winding
    classes.
    The filled disk represents the event horizon,
    while the gray dashed circle indicates the
    unstable circular null orbit.
    The trajectories approach from the right along
    parallel incoming asymptotes.}
    \label{fig_photon_winding}
\end{figure*}

Figure~\ref{fig_photon_winding}(a) displays the continuous orbit number for
the configurations at fixed horizon radius investigated in the preceding
subsection. The displacement of the divergence towards smaller values of
$\xi/M$ reflects the increase in the height of the photon barrier induced by
the non-Abelian field. On either side of the critical impact parameter,
photons may accumulate arbitrarily large orbit numbers. Consequently, the
winding classification does not uniquely determine whether a photon is
captured or scattered.

Figure~\ref{fig_photon_winding}(b) resolves the behavior near the critical
impact parameter by plotting the orbit number against $-\ln|\xi/\xi_c-1|$.
The slopes extracted independently from the capture and scattering branches
agree with the coefficient $\Omega_c/(2\pi\lambda)$ predicted by
Eq.~\eqref{eq:orbit-number-critical}. For the representative colored
configurations, this coefficient ranges from approximately $0.2358$ to
$0.2529$, exceeding the Schwarzschild value $1/(2\pi)\simeq0.1592$. This
enhancement reflects the higher orbital frequencies and lower radial
instability rates of the colored geometries in units of the ADM mass. Unlike
the critical impact parameter, however, the logarithmic coefficient exhibits
a nonmonotonic dependence on $b$, reflecting the competition between the
relative variations of $\Omega_c$ and $\lambda$.

An immediate consequence of
Eq.~\eqref{eq:orbit-number-critical} is that,
within either dynamical branch, an additional revolution
asymptotically requires a reduction in the relative
distance from the separatrix by the factor
\begin{equation}
    \exp\left(-\frac{2\pi\lambda}{\Omega_c}\right).
    \label{eq:additional_photon_revolution}
\end{equation}
The larger values of $\Omega_c/\lambda$ found for the
colored geometries therefore imply that additional
revolutions require less fine-tuning of the impact
parameter than in Schwarzschild.

Figures~\ref{fig_photon_winding}(c) and (d) show how this behavior appears
in the trajectories for $b=1$. Representative captured and scattered
trajectories are selected with identical orbit numbers,
$n_{\mathrm{orb}}=0.7$, $1$, and $1.5$. Although their radial endpoints
differ, trajectories with larger orbit numbers spend a longer angular
interval in the vicinity of the unstable circular null orbit. The spatial
paths are represented using the areal coordinates $x=r\cos\varphi$ and
$y=r\sin\varphi$, rather than proper distances on a Euclidean plane.

\subsection{Shadow properties and parameter dependence}
\label{subsec:shadow_properties}

In the observer's sky, the boundary between captured and scattered rays
defines the geometrical shadow. For a static observer located at an areal
radius $r_o>r_{\mathrm{ph}}$, the locally measured photon energy and
transverse momentum are given by $E/\sqrt{f(r_o)}$ and $L/r_o$,
respectively. The angular radius of the shadow, measured from the inward
radial direction~\cite{Synge1966,PerlickTsupko2022}, therefore satisfies

\begin{equation}
    \sin^2\alpha_{\mathrm{sh}}
    =\frac{f(r_o)\xi_c^2}{r_o^2}.
    \label{eq:shadow-local-angle}
\end{equation}
Since the spacetime is asymptotically flat, the apparent
shadow radius for a distant observer is given by
\begin{equation}
    R_{\mathrm{sh}}
    \equiv\lim_{r_o\to\infty}r_o\alpha_{\mathrm{sh}}
    =\xi_c
    =\frac{r_{\mathrm{ph}}}{\sqrt{f(r_{\mathrm{ph}})}}.
    \label{eq:shadow_radius}
\end{equation}
The shadow radius should thus be distinguished from the
areal radius of the photon sphere, since their relation
depends on the temporal metric function evaluated at
the unstable circular null orbit.

Spherical symmetry ensures that the critical curve in
the asymptotic impact plane is circular, independently
of the nonlinearity parameter $b$. The logarithmic
deformation therefore modifies the shadow size without
altering its shape. The corresponding geometrical
capture cross section is
\begin{equation}
    \sigma_{\mathrm{cap}}
    =\pi R_{\mathrm{sh}}^2
    =\frac{\pi r_{\mathrm{ph}}^2}{f(r_{\mathrm{ph}})}.
    \label{eq:capture_cross_section}
\end{equation}
In units of the ADM mass, the Schwarzschild reference
values are
\begin{equation}
    \frac{R_{\mathrm{sh}}^{\mathrm{Schw}}}{M}
    =3\sqrt{3},
    \qquad
    \frac{\sigma_{\mathrm{cap}}^{\mathrm{Schw}}}{M^2}
    =27\pi.
    \label{eq:schwarzschild_shadow_reference}
\end{equation}
These quantities characterize the geometrical capture
region and should not be interpreted as predictions
for the brightness distribution of an emitting
environment.

To compute how the shadow size varies along a family of backgrounds, let $p$
denote a dimensionless parameter along a smooth family of solutions, with
the remaining independent parameters and the characteristic length scale
$\lEYM$ held fixed. Differentiating Eq.~\eqref{eq:shadow_radius} and using
the condition for a circular orbit~\eqref{eq:photonsphere}, we obtain
\begin{equation}
    \frac{d}{dp}\ln\left(\frac{R_{\mathrm{sh}}}{M}\right)
    =-\frac{1}{2}
    \left.
        \frac{\partial\ln f(r;p)}{\partial p}
    \right|_{r=r_{\mathrm{ph}}(p)}
    -\frac{d\ln M}{dp}.
    \label{eq:shadow-parameter-response}
\end{equation}
Here, the partial derivative is taken at fixed areal radius. The explicit
contribution associated with the displacement of the photon sphere cancels
as a consequence of the stationarity of the photon potential.

Using $f=NS^2$ together with Eq.~\eqref{eq:metric_function},
the shadow response can be expressed as
\begin{equation}
\begin{split}
    \frac{d}{dp}\ln\left(\frac{R_{\mathrm{sh}}}{M}\right)
    ={}&
    \left.
        \frac{1}{rN}\frac{\partial m}{\partial p}
        -\frac{\partial\ln S}{\partial p}
    \right|_{r=r_{\mathrm{ph}}(p)}
    \\&
    -\frac{d\ln M}{dp}.
    \label{eq:shadow_response_decomposition}
\end{split}
\end{equation}
The shadow radius in units of the ADM mass depends on the local mass
function, the gravitational redshift, and the total ADM mass. This
decomposition complements the
geometrical analysis developed in
Sec.~\ref{subsec:numerical_construction} and shows that
an inward displacement of the photon sphere does not,
by itself, establish a decrease in the shadow radius in units of the ADM mass.

For the configurations at fixed horizon radius investigated above, the
presence of non-Abelian hair reduces both the shadow radius and the
geometrical capture cross section relative to Schwarzschild, even in the
conventional EYM limit. The logarithmic deformation further enhances this
reduction. In particular, the capture cross section, divided by the square of
the ADM mass, decreases from approximately $63.16$ in the conventional colored
EYM limit
to $52.35$ for $b=0.5$, corresponding to reductions of $25.5\%$ and
$38.3\%$, respectively, relative to Schwarzschild. Since the capture cross
section depends quadratically on the shadow radius, its fractional variation
provides a more pronounced manifestation of the same underlying optical
scale.

\begin{figure*}[t]
    \centering
    \includegraphics[width=\textwidth]{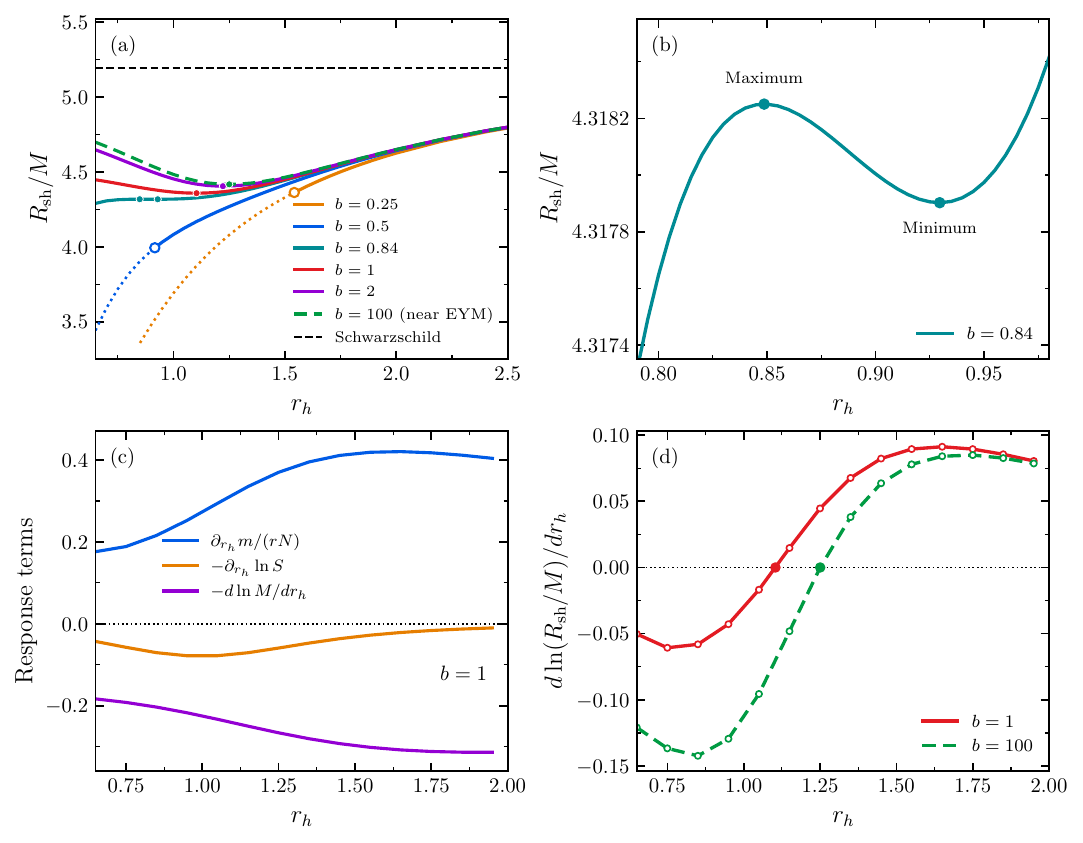}
    \caption{Dependence of the shadow radius in units of the ADM mass on the dimensionless horizon radius $r_h$ for the
    fundamental one-node colored black holes.
    Panel (a) displays $R_{\mathrm{sh}}/M$ for different
    values of $b$, with dotted segments representing
    nonhyperbolic static continuations and open circles
    marking the hyperbolicity boundaries.
    The black dashed line denotes the Schwarzschild
    reference.
    Panel (b) resolves the local maximum and minimum
    of the shadow radius for $b=0.84$.
    Panel (c) shows the individual contributions to
    Eq.~\eqref{eq:shadow_response_decomposition}
    for $b=1$, evaluated at the photon sphere.
    Panel (d) compares their sum with the direct
    numerical derivative of $\ln(R_{\mathrm{sh}}/M)$
    for $b=1$ and $100$.
    The open markers in panel (d) represent the direct
    differentiation results, while filled markers
    identify the stationary points.}
    \label{fig_shadow_response}
\end{figure*}

We now vary $r_h$ at fixed $b$. Figure~\ref{fig_shadow_response}(a) displays
the resulting shadow radius in units of the ADM mass, with the nonhyperbolic segments
retained solely as formal continuations of the static branch. Although all
hyperbolically admissible configurations sampled here exhibit smaller
shadows than Schwarzschild, their dependence on the horizon radius is not
generally monotonic.

For sufficiently strong nonlinearities, the shadow radius increases
monotonically along the sampled hyperbolic segments. As the logarithmic
deformation weakens, however, intervals emerge in which an increase in $r_h$
is accompanied by a reduction in $R_{\mathrm{sh}}/M$. The minima occur at
$r_h\simeq1.104$, $1.222$, and $1.251$ for $b=1$, $2$, and $100$,
respectively. For $b=0.84$, Fig.~\ref{fig_shadow_response}(b) resolves a
local maximum at $r_h\simeq0.849$ followed by a local minimum at
$r_h\simeq0.930$. Both lie within the hyperbolic domain. Although the
difference between their shadow radii is small, the appearance of this pair
of stationary points constitutes a qualitative change in the parameter
dependence of the optical observable.

To trace the origin of those extrema, we use
Eq.~\eqref{eq:shadow_response_decomposition} with $p=r_h$ and fixed $b$.
Figure~\ref{fig_shadow_response}(c) displays the individual contributions
for $b=1$. Within the interval considered, the response of the local mass
function contributes positively to the variation of the normalized shadow,
whereas the redshift and ADM-mass terms contribute negatively. At smaller
horizon radii, the latter contributions dominate, producing a negative
shadow response. As $r_h$ increases, the local mass contribution becomes
sufficiently large to compensate for the two negative terms, resulting in a
stationary shadow radius. Beyond this point, the balance is reversed and
$R_{\mathrm{sh}}/M$ increases.

This interpretation is supported by Fig.~\ref{fig_shadow_response}(d), where
the sum of the individual contributions is compared with a direct numerical
differentiation of the normalized shadow radius. The two calculations agree.
At the extrema, the response of the local metric balances the contribution
from the ADM mass. The explicit contribution from the displacement of the
photon sphere cancels in the derivative. The resulting nonmonotonic behavior
will be compared with the corresponding orbital and thermodynamic responses
in Sec.~\ref{sec:thermo}.

For larger horizon radii, the shadow radius approaches the Schwarzschild
reference, while its sensitivity to the logarithmic deformation
progressively decreases. For instance, at $b=1$, the normalized radius
increases from $R_{\mathrm{sh}}/M\simeq4.902$ at $r_h=3$ to $5.149$ at
$r_h=8$, reducing the fractional deficit relative to Schwarzschild from
approximately $5.66\%$ to $0.91\%$. At the latter horizon radius, the shadow
sizes obtained for different values of $b$ are nearly indistinguishable at
the numerical precision tested. These results support the recovery of the
Schwarzschild optical scale at large horizon radii and indicate that the
most pronounced signatures of the logarithmic deformation occur when the
horizon radius is comparable to the characteristic EYM length scale.

\subsection{Comparison with observational constraints}
\label{subsec:observational_constraints}

We compare these departures from Schwarzschild with estimates of the shadow
sizes of Sagittarius A$^*$ (Sgr~A$^*$) and the supermassive black hole in
Messier~87 (M87$^*$). To perform this comparison, we introduce the
fractional shadow deviation
\begin{equation}
    \delta_{\mathrm{sh}}
    \equiv\frac{R_{\mathrm{sh}}}{3\sqrt{3}M}-1,
    \label{eq:shadow-fractional-deviation}
\end{equation}
which vanishes for Schwarzschild and is negative for smaller shadow radii in
units of the ADM mass.

For Sgr~A$^*$, the Event Horizon Telescope (EHT) Collaboration reports the
estimates
\begin{equation}
    \delta_{\mathrm{sh}}=
    \begin{cases}
        -0.08^{+0.09}_{-0.09}, & \text{VLTI},\\[3pt]
        -0.04^{+0.09}_{-0.10}, & \text{Keck},
    \end{cases}
    \label{eq:sgra_shadow_constraints}
\end{equation}
depending on the independent stellar-dynamical prior adopted for the
mass-to-distance ratio
\cite{EHTSgrA2022}.
For M87$^*$, we adopt the geometric interval for the shadow size inferred in
Ref.~\cite{Kocherlakota2021},
\begin{equation}
    4.31\lesssim\frac{R_{\mathrm{sh}}}{M}\lesssim6.08,
    \label{eq:m87_shadow_constraints}
\end{equation}
corresponding approximately to
$-0.17\lesssim\delta_{\mathrm{sh}}\lesssim0.17$.

These intervals provide observational benchmarks against
which the geometrical predictions of the colored black
holes can be assessed. However, the inference of the
shadow size from the observed emission ring relies on
image calibrations and assumptions about the emitting
environment. Since no model-specific radiative transfer
calculation is performed here, the following comparison
should be interpreted as a geometric consistency test
rather than a direct observational constraint on the
parameters of the logarithmic Einstein--Yang--Mills theory.

Since the hyperbolically admissible configurations sampled
in the preceding subsection exhibit smaller shadows than
Schwarzschild, the lower edges of the adopted observational
intervals determine their geometric compatibility.
The corresponding horizon intervals are summarized in
Table~\ref{tab:observational_constraints}, where the
hyperbolicity conditions~\eqref{eq:hyperbolicity_conditions}
are imposed independently.
For Sgr~A$^*$, the lower edges of the reported
68\% credible intervals correspond to
$R_{\mathrm{sh}}/M \geq 0.83(3\sqrt{3})$ for VLTI and
$R_{\mathrm{sh}}/M \geq 0.86(3\sqrt{3})$ for
Keck~\cite{EHTSgrA2022}. For M87$^*$, we use the published rounded
lower edge $R_{\mathrm{sh}}/M \geq 4.31$ of the
68\% interval~\cite{Kocherlakota2021}.

\begin{table*}[t]
    \caption{Dimensionless horizon intervals compatible
    with both the exterior hyperbolicity conditions and
    the adopted observational bounds on shadow size for
    Sgr~A$^*$ and M87$^*$, within the range
    $0.65\leq r_h\leq2$.
    The observational comparison uses the lower edges of
    the reported 68\% intervals, with the published rounding for M87$^*$.
    The endpoints are rounded to three decimal places,
    with parentheses excluding the hyperbolicity boundary.
    The upper endpoint $r_h=2$ denotes the boundary of
    the displayed interval rather than an observational
    upper bound.}
    \label{tab:observational_constraints}
    \centering
    \begin{ruledtabular}
    \begin{tabular}{cccc}
        $b$ & Sgr~A$^*$ (VLTI)
            & Sgr~A$^*$ (Keck)
            & M87$^*$ \\ \hline
        $0.25$
            & $(1.542,2]$
            & $[1.696,2]$
            & $(1.542,2]$ \\
        $0.5$
            & $[1.321,2]$
            & $[1.606,2]$
            & $[1.317,2]$ \\
        $0.6$
            & $[1.263,2]$
            & $[1.586,2]$
            & $[1.257,2]$ \\
        $0.8$
            & $[1.080,2]$
            & $[1.562,2]$
            & $[1.060,2]$ \\
        $0.84$
            & $[0.732,2]$
            & $[1.558,2]$
            & $[0.714,2]$ \\
        $1$
            & $[0.650,2]$
            & $[1.547,2]$
            & $[0.650,2]$ \\
        $2$
            & $[0.650,2]$
            & $[0.650,0.967]\cup[1.523,2]$
            & $[0.650,2]$ \\
        $100$
            & $[0.650,2]$
            & $[0.650,1.031]\cup[1.513,2]$
            & $[0.650,2]$ \\
        $\infty$
            & $[0.650,2]$
            & $[0.650,1.031]\cup[1.513,2]$
            & $[0.650,2]$ \\
    \end{tabular}
    \end{ruledtabular}
\end{table*}

For sufficiently strong logarithmic nonlinearities, the
observational comparison primarily restricts the smaller
horizon configurations. The relative importance of the
observational and hyperbolicity conditions, however,
depends on the value of $b$. For instance, at $b=0.25$,
the lower bounds associated with the VLTI and M87$^*$
intervals are reached within the nonhyperbolic portion
of the static branch. Consequently, hyperbolicity
provides the more restrictive condition in these cases,
whereas compatibility with the Keck interval additionally
requires $r_h\gtrsim1.696$.

A qualitatively different behavior emerges for weaker
logarithmic nonlinearities. As a consequence of the
nonmonotonic shadow response discussed above, a single
observational boundary may intersect the same
fixed-$b$ sequence more than once.
In particular, for $b=100$, the Keck lower bound is
crossed at $r_h\simeq1.031$ and $1.513$, giving rise to
two disconnected intervals of compatible horizon radii.
A similar structure occurs for $b=2$.
Thus, observational compatibility cannot generally be
expressed in terms of a single lower bound on the
horizon radius.

The VLTI and M87$^*$ comparisons yield similar horizon intervals because
their adopted lower bounds on shadow size are nearly identical. The
resulting intervals, however, refer to independent comparisons with the two
astrophysical sources and do not constitute a joint observational constraint
on the theory.

Interpreting these intervals for astrophysical black holes requires the
length scale of the theory. Restoring physical units,
Eq.~\eqref{eq:eym_scale} becomes
\begin{equation}
    \lEYM=\frac{\sqrt{4\pi}}{g_{\mathrm{YM}}}
    \ell_{\mathrm{P}},
    \qquad
    \ell_{\mathrm{P}}=\sqrt{\frac{\hbar G}{c^3}}.
    \label{eq:physical_eym_scale}
\end{equation}
For a Yang--Mills coupling of order unity, this scale is comparable to the
Planck length, so that astrophysical black holes would lie at large horizon
radii, where the optical deviations found above are strongly suppressed.
Appreciable shadow deviations at supermassive scales would therefore require
an appropriately small effective Yang--Mills coupling.

If the same theory describes Sgr~A$^*$ and M87$^*$, the two objects share
the same values of $b$ and $\lEYM$. Their dimensionless masses and horizon
radii cannot therefore be assigned independently. A joint astrophysical
interpretation would require consistent mass matching, model-specific image
calibrations, and sufficiently long-lived colored configurations. The
present comparison should consequently be regarded as an assessment of the
geometric signatures of non-Abelian hair and logarithmic nonlinearities. In
particular, compatibility with the adopted intervals for the shadow size
does not establish either the astrophysical viability or the dynamical
stability of the corresponding colored black holes.

\section{Timelike geodesics and orbital properties}
\label{sec:isco}

Having characterized the optical signatures of the colored black holes, we
now investigate the orbital dynamics of massive test particles. In contrast
to photon capture, which is governed by the maximum of the photon potential,
the existence of stable circular timelike orbits depends on the balance
between gravitational attraction and the angular momentum barrier. The
resulting orbital properties provide complementary information about the
geometry and allow us to examine whether the optical deviations identified
above are accompanied by comparable modifications of the motion of massive
particles.

\subsection{Circular timelike geodesics and radial stability}
\label{subsec:timelike_geodesics}

We consider neutral massive test particles minimally
coupled to the background spacetime, neglecting any
direct interaction with the Yang--Mills field.
As in the null case, spherical symmetry allows the motion
to be restricted to the equatorial plane.
The conserved specific energy and angular momentum are
given by
\begin{equation}
    E=f(r)\dot{t},\qquad
    L=r^2\dot{\varphi},
    \label{eq:timelike_conserved_quantities}
\end{equation}
where overdots now denote derivatives with respect to
the dimensionless proper time
$\tau=\tau_{\mathrm{phys}}/\lEYM$.
The normalization condition
$g_{\mu\nu}\dot{x}^{\mu}\dot{x}^{\nu}=-1$ yields
\begin{equation}
    S^2(r)\dot{r}^{\,2}+V_{\mathrm{tim}}(r;L)=E^2,
    \label{eq:timelike_radial_motion}
\end{equation}
with the timelike effective potential defined as
\begin{equation}
    V_{\mathrm{tim}}(r;L)
    =f(r)\left(1+\frac{L^2}{r^2}\right).
    \label{eq:timelike_effective_potential}
\end{equation}
Unlike the photon potential introduced in
Eq.~\eqref{eq:photon_potential}, this effective potential
contains a contribution associated with the rest mass
of the particle.

Circular timelike orbits satisfy
$V_{\mathrm{tim}}=E^2$ and
$\partial_r V_{\mathrm{tim}}=0$, where the radial
derivative is taken at fixed angular momentum~\cite{Chandrasekhar1983}.
These conditions yield
\begin{align}
    E^2(r)&=\frac{2f^2(r)}{2f(r)-rf'(r)},
    \label{eq:circular_energy}\\
    L^2(r)&=\frac{r^3f'(r)}{2f(r)-rf'(r)}.
    \label{eq:circular_angular_momentum}
\end{align}
The corresponding orbital angular frequency, measured
with respect to the asymptotically normalized coordinate
time, is
\begin{equation}
    \Omega^2(r)
    \equiv\left(\frac{d\varphi}{dt}\right)^2
    =\frac{f'(r)}{2r}.
    \label{eq:Omegacirc}
\end{equation}
These relations depend exclusively on the temporal
metric function $f(r)$ and its first derivative.
For nonstatic circular timelike orbits in the exterior
region, the existence conditions are
\begin{equation}
    f'(r)>0,\qquad
    2f(r)-rf'(r)>0.
    \label{eq:timelike_existence_conditions}
\end{equation}

The second inequality establishes a direct connection
between circular timelike orbits and the photon potential,
since
\begin{equation}
    2f(r)-rf'(r)=-r^3V_{\mathrm{ph}}'(r).
    \label{eq:timelike_null_connection}
\end{equation}
For the single-barrier photon potentials identified
in Sec.~\ref{subsec:null_geodesics}, circular timelike
orbits are therefore restricted to radii outside the
photon sphere, provided that the first condition in
Eq.~\eqref{eq:timelike_existence_conditions} is also
satisfied.

To test whether a circular timelike orbit at $r=r_0$ is radially stable, we
consider a small radial displacement, $r(\tau)=r_0+\delta r(\tau)$, while
keeping the conserved angular momentum fixed. Linearizing the radial
equation about the circular configuration gives
\begin{equation}
    \frac{d^2\delta r}{d\tau^2}
    +\kappa_\tau^2(r_0)\delta r=0,
    \label{eq:radial_perturbation}
\end{equation}
where
\begin{equation}
    \kappa_\tau^2(r_0)
    =\left.
    \frac{1}{2S^2(r)}
    \frac{\partial^2 V_{\mathrm{tim}}(r;L)}
    {\partial r^2}
    \right|_{r=r_0}
    \label{eq:proper_epicyclic_frequency}
\end{equation}
defines the squared radial epicyclic frequency measured with respect to
proper time.

Using the relations for circular orbits, the corresponding
frequency measured with respect to coordinate time
can be expressed entirely in terms of the metric
functions as
\begin{equation}
    \kappa_r^2(r)
    =\frac{N(r)}{2}
    \left[
        f''(r)+\frac{3f'(r)}{r}
        -\frac{2f'^2(r)}{f(r)}
    \right].
    \label{eq:radial_epicyclic_frequency}
\end{equation}
Circular orbits are radially stable when $\kappa_r^2>0$
and unstable when $\kappa_r^2<0$.
Marginal radial stability therefore occurs at
\begin{equation}
    rf(r)f''(r)+3f(r)f'(r)-2rf'^2(r)=0.
    \label{eq:isco}
\end{equation}
Within the region admitting circular timelike orbits,
this condition is equivalent to
$dL^2/dr=0$.

We define the innermost stable circular orbit (ISCO) as the inner boundary
of the branch of stable circular orbits connected continuously to spatial
infinity. This distinction is relevant because the marginal stability
condition alone does not exclude the existence of additional stable or
unstable orbital regions. We therefore determine the exterior roots of
Eq.~\eqref{eq:isco} and examine the sign of $\kappa_r^2$ along each branch of
circular orbits.

Although the location of marginal stability is determined
by the temporal metric function and its derivatives,
the radial epicyclic frequency also depends explicitly
on $N(r)$. Thus, as in the case of the unstable circular
null orbit, the radial dynamics contains geometrical
information that is not fully captured by the orbital
frequency or the radius of a characteristic orbit alone.

For Schwarzschild, the orbital and radial epicyclic
frequencies reduce to
\begin{equation}
    \Omega_{\mathrm{Schw}}^2(r)=\frac{M}{r^3},
    \qquad
    \kappa_{r,\mathrm{Schw}}^2(r)
    =\frac{M}{r^3}\left(1-\frac{6M}{r}\right).
    \label{eq:schwarzschild_epicyclic_frequencies}
\end{equation}
The vanishing of the radial epicyclic frequency at
$r=6M$ determines the Schwarzschild ISCO.
The corresponding reference values are
\begin{equation}
    \frac{r_{\mathrm{ISCO}}}{M}=6,\qquad
    E_{\mathrm{ISCO}}=\sqrt{\frac{8}{9}},
    \qquad
    \frac{L_{\mathrm{ISCO}}}{M}=2\sqrt{3},
    \label{eq:schwarzschild_isco_reference}
\end{equation}
with
\begin{equation}
    M\Omega_{\mathrm{ISCO}}=\frac{1}{6\sqrt{6}}.
    \label{eq:schwarzschild_isco_frequency}
\end{equation}
These quantities provide complementary reference scales
for assessing the influence of non-Abelian hair and
logarithmic nonlinearities on the innermost stable
circular motion.

A further connection with the null dynamics emerges
in the limit in which the radius of a circular timelike
orbit approaches the photon sphere from above.
Using Eq.~\eqref{eq:photonsphere} in
Eq.~\eqref{eq:radial_epicyclic_frequency}, we obtain
\begin{equation}
    \lim_{r\to r_{\mathrm{ph}}^+}\kappa_r^2(r)
    =-\lambda^2,
    \qquad
    \lim_{r\to r_{\mathrm{ph}}^+}\Omega(r)
    =\Omega_c,
    \label{eq:epicyclic_null_limit}
\end{equation}
where $\lambda$ and $\Omega_c$ are the characteristic
scales of the unstable circular null orbit introduced
in Sec.~\ref{subsec:null_geodesics}.
Consequently, the ratio $\kappa_r^2/\Omega^2$ approaches
$-\lambda^2/\Omega_c^2$ in this limit, establishing a
direct relation between the radial instability of timelike orbits near the
photon sphere and the characteristic
timescales of the null dynamics.

\subsection{ISCO properties and parameter dependence}
\label{subsec:isco_properties}

We first examine the orbital properties of the configurations at fixed
horizon radius investigated in Secs.~\ref{subsec:null_geodesics} and
\ref{subsec:photon_trajectories}.
For the hyperbolically admissible sequence with $r_h=1$, the numerical
profiles exhibit a single transition from radially unstable to stable
circular timelike motion.

\begin{figure*}[t]
    \centering
    \includegraphics[width=\textwidth]{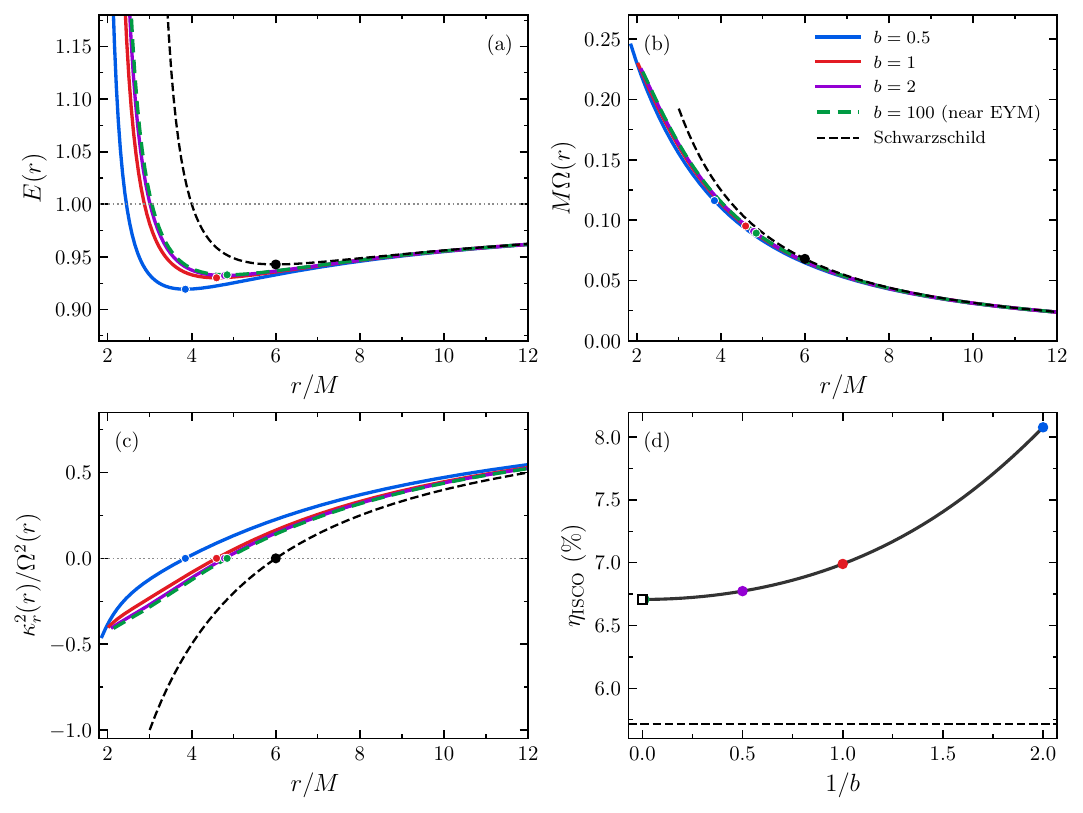}
    \caption{Circular timelike geodesics and orbital
    properties of the fundamental one-node colored
    black holes at $r_h=1$.
    The panels display (a) the specific energy $E(r)$,
    (b) the mass-normalized orbital frequency
    $M\Omega(r)$, and (c) the squared radial epicyclic
    frequency normalized by the squared orbital
    frequency, $\kappa_r^2(r)/\Omega^2(r)$.
    The circles identify the corresponding ISCOs.
    Panel (d) shows the specific binding energy
    $\eta_{\mathrm{ISCO}}=1-E_{\mathrm{ISCO}}$,
    expressed as a percentage, as a function of $1/b$.
    The colored markers identify the configurations
    displayed in panels (a)--(c), while the open square
    denotes the conventional colored EYM limit.
    The black dashed lines represent the Schwarzschild
    reference.}
    \label{fig_isco_properties}
\end{figure*}

Figure~\ref{fig_isco_properties}(a) displays the
specific energy of circular orbits, with its minima
identifying the corresponding ISCOs.
Even in the conventional colored EYM limit,
the ISCO radius in units of the ADM mass is considerably smaller than in
Schwarzschild.
The logarithmic deformation reinforces this
difference, reducing $r_{\mathrm{ISCO}}/M$ from
approximately $4.842$ in the EYM limit to $3.848$
for $b=0.5$.
The corresponding reductions relative to Schwarzschild
are approximately $19.3\%$ and $35.9\%$, respectively.
These deviations are more pronounced than those
found for the shadow radius, indicating a distinct
sensitivity of the two characteristic scales to
non-Abelian hair and its nonlinear deformation.

Figure~\ref{fig_isco_properties}(b) compares orbital frequencies at the same
$r/M$ and at the ISCO of each solution. To understand this behavior, we
combine Eq.~\eqref{eq:Omegacirc} with the metric deviation introduced in
Eq.~\eqref{eq:metric_deviation}, obtaining
\begin{equation}
    \Omega^2(r)=\frac{M}{r^3}
    +\frac{\Delta f'(r)}{2r}.
    \label{eq:orbital_frequency_decomposition}
\end{equation}
Thus, the departure from the Schwarzschild orbital frequency is determined
by the radial derivative of the metric deviation rather than by its
magnitude. The decreasing profiles of $\Delta f(r)$ in the common exterior
region account for the lower orbital frequencies of the colored geometries
at fixed $r/M$. Nevertheless, the inward displacement of the ISCO leads to
an enhancement of $M\Omega_{\mathrm{ISCO}}$, which increases from
approximately $0.08936$ in the conventional EYM limit to $0.11627$ for
$b=0.5$, compared with the Schwarzschild value $0.06804$.

To compare radial stability along the sequence of circular orbits,
Fig.~\ref{fig_isco_properties}(c) shows $\kappa_r^2/\Omega^2$, which
measures the radial response relative to the orbital frequency scale. For
Schwarzschild, this quantity reduces to
\begin{equation}
    \frac{\kappa_{r,\mathrm{Schw}}^2(r)}
    {\Omega_{\mathrm{Schw}}^2(r)}
    =1-\frac{6M}{r}.
    \label{eq:schwarzschild_epicyclic_ratio}
\end{equation}
The zeros of the numerical profiles identify the ISCOs and separate the
unstable inner branches from the stable outer branches. The presence of
non-Abelian hair extends the region of stable circular motion towards
smaller radii, an effect that becomes more pronounced as the logarithmic
nonlinearity increases.

Another consequence of the changes in circular orbit dynamics is the variation
of the specific binding energy at the ISCO,
\begin{equation}
    \eta_{\mathrm{ISCO}}\equiv1-E_{\mathrm{ISCO}},
    \label{eq:isco_binding_energy}
\end{equation}
which, under the assumptions of a standard thin accretion disk with
negligible torque at its inner edge, provides the nominal radiative
efficiency
\cite{PageThorne1974}.
As shown in Fig.~\ref{fig_isco_properties}(d), $\eta_{\mathrm{ISCO}}$
increases monotonically along the sampled sequence at fixed horizon radius,
from approximately $6.71\%$ in the conventional colored EYM limit to
$8.08\%$ for $b=0.5$, exceeding the Schwarzschild reference value of
$5.72\%$.

Two geometries can agree in ISCO radius while differing in orbital frequency
or binding energy at that orbit. These distinctions will be relevant to the
comparison with Kerr black holes developed below.

\begin{figure*}[t]
    \centering
    \includegraphics[width=\textwidth]{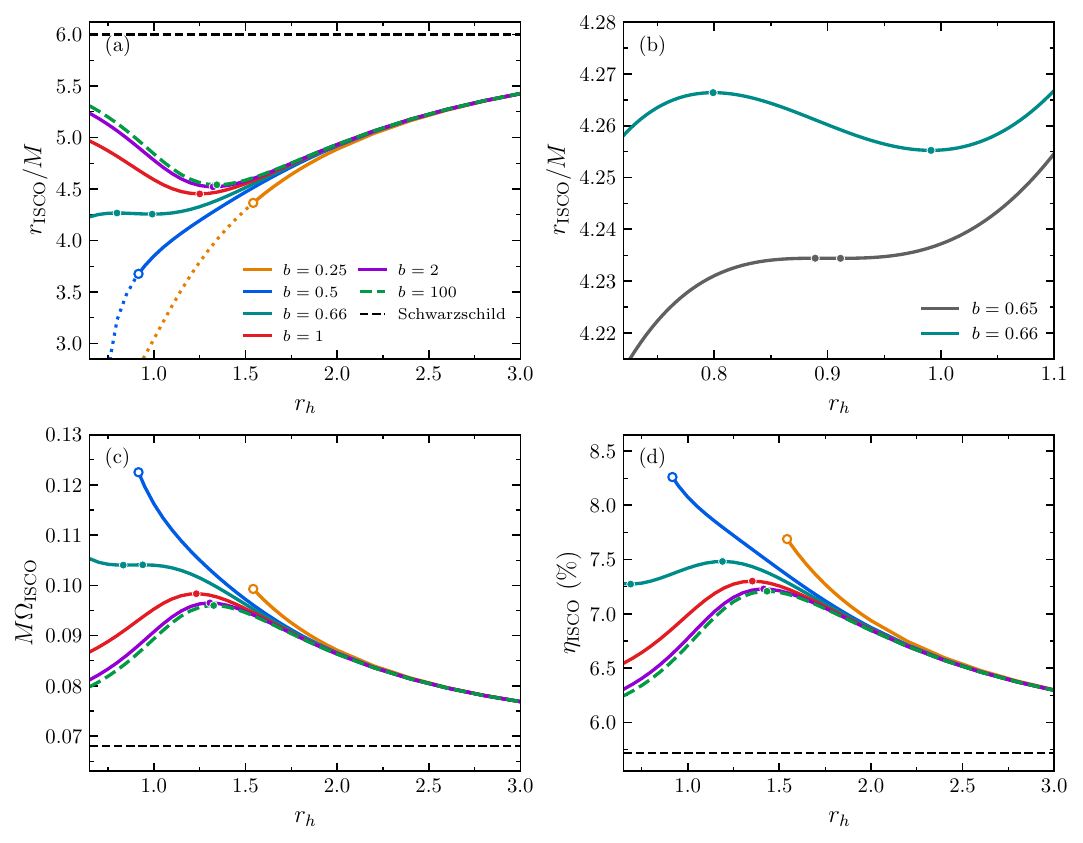}
    \caption{Dependence of the ISCO properties on the
    dimensionless horizon radius $r_h$ for the fundamental
    one-node colored black holes.
    Panel (a) displays the ratio $r_{\mathrm{ISCO}}/M$ for different values of $b$,
    with dotted segments representing nonhyperbolic
    static continuations.
    Panel (b) illustrates the emergence of local maxima
    and minima of the ISCO radius for $b=0.65$ and $0.66$.
    Panels (c) and (d) display the mass-normalized
    orbital frequency $M\Omega_{\mathrm{ISCO}}$ and the
    specific binding energy $\eta_{\mathrm{ISCO}}$,
    respectively, restricted to the hyperbolically
    admissible segments.
    Open circles mark the hyperbolicity boundaries,
    while filled circles identify the stationary points.
    The black dashed lines represent the Schwarzschild
    reference.}
    \label{fig_isco_horizon}
\end{figure*}

We now extend the orbital analysis to families of solutions
with varying horizon radius at fixed $b$.
Figure~\ref{fig_isco_horizon}(a) shows the ISCO radius in units of the ADM
mass, with the nonhyperbolic
segments retained solely as formal continuations of the
static branch.
As in the optical case, the dependence on $r_h$ is not
generally monotonic, although the emergence of orbital
nonmonotonicity occurs for stronger logarithmic
deformations.

For $b=0.25$ and $0.5$, the ISCO radius increases monotonically along the
sampled hyperbolic segments. As $b$ increases, a local maximum and a local
minimum emerge within the hyperbolic domain. This behavior is illustrated in
Fig.~\ref{fig_isco_horizon}(b) for $b=0.65$ and $0.66$. As the logarithmic
deformation weakens, the stationary points move farther apart. At $b=0.66$,
the maximum is at $r_h\simeq0.799$ and the minimum at $0.991$. The
appearance of this pair at smaller values of $b$ than those required for the
analogous shadow behavior indicates that orbital and optical
nonmonotonicities emerge at distinct nonlinear scales.

The other orbital observables also vary nonmonotonically.
Figures~\ref{fig_isco_horizon}(c) and (d) display $M\Omega_{\mathrm{ISCO}}$
and $\eta_{\mathrm{ISCO}}$, respectively, along the hyperbolically
admissible segments of the same families.

Although these quantities are evaluated at the ISCO,
their stationary points do not generally coincide
with those of the ISCO radius in units of the ADM mass.
For instance, at $b=1$, the orbital frequency reaches
a maximum at $r_h\simeq1.232$, whereas the ISCO radius
attains its minimum at $r_h\simeq1.251$.
The binding energy reaches its maximum at a larger
horizon radius, $r_h\simeq1.353$.
These distinct locations reflect the fact that changes
in the ISCO radius alone do not account for the
variation of the metric functions along the family
of solutions.
In particular, the stationarity of $r_{\mathrm{ISCO}}/M$
does not imply the stationarity of the orbital frequency
or the specific energy evaluated at that orbit.

For larger horizon radii, the orbital quantities progressively approach
their Schwarzschild counterparts, while their sensitivity to the logarithmic
deformation decreases. At $b=1$, for example, the ISCO radius increases from
$r_{\mathrm{ISCO}}/M\simeq5.427$ at $r_h=3$ to $5.908$ at $r_h=8$, reducing
its fractional deviation from Schwarzschild from approximately $9.56\%$ to
$1.53\%$. The corresponding orbital frequency and binding energy also
approach their Schwarzschild reference values. Together with the optical
results of Sec.~\ref{subsec:shadow_properties}, these findings indicate that
the geometrical signatures of non-Abelian hair become progressively weaker
at large horizon radii, although the ISCO radius retains a greater
fractional deviation than the shadow radius in the configurations considered
here.

\subsection{Joint optical and orbital comparison with Kerr}
\label{subsec:kerr_comparison}

A smaller ISCO in a static colored black hole may coincide with the ISCO of
a rotating Kerr black hole. Since the prograde ISCO of a Kerr black hole
moves inward as its spin increases, the orbital effects of non-Abelian hair
may partially mimic those induced by rotation.

To examine this possibility, we consider Kerr black
holes of the same ADM mass and introduce the
dimensionless spin parameter $a_*=a/M$.
For prograde equatorial circular motion, the
Boyer--Lindquist ISCO radius in units of the ADM mass,
$\rho_{\mathrm{ISCO}}=r_{\mathrm{ISCO}}^{\mathrm{Kerr}}/M$,
satisfies~\cite{BardeenPressTeukolsky1972}
\begin{equation}
    \rho_{\mathrm{ISCO}}^2
    -6\rho_{\mathrm{ISCO}}
    +8a_*\sqrt{\rho_{\mathrm{ISCO}}}
    -3a_*^2=0.
    \label{eq:kerr_isco_condition}
\end{equation}
Matching this radius to that of a colored black hole
defines an equivalent Kerr spin. For instance, the
colored configuration with $b=0.5$ and $r_h=0.95$,
for which $r_{\mathrm{ISCO}}/M\simeq3.752$,
corresponds to a prograde Kerr spin
$a_*\simeq0.618$.

This correspondence, however, compares the areal radius of a spherically
symmetric geometry with the Boyer--Lindquist coordinate of Kerr. We use the
equatorial circumferential radius for a comparison based on the proper
length of the orbit.
\begin{equation}
    R_{\mathrm{circ}}\equiv
    \frac{1}{2\pi}\int_0^{2\pi}
    \sqrt{g_{\varphi\varphi}}\,d\varphi.
    \label{eq:circumferential_radius}
\end{equation}
For the colored geometries, $R_{\mathrm{circ}}=r$, whereas for the
equatorial Kerr ISCO one obtains
\begin{equation}
    \frac{R_{\mathrm{circ,ISCO}}^{\mathrm{Kerr}}}{M}
    =
    \sqrt{
        \rho_{\mathrm{ISCO}}^2+a_*^2
        +\frac{2a_*^2}{\rho_{\mathrm{ISCO}}}
    }.
    \label{eq:kerr_circumferential_isco}
\end{equation}
We therefore repeat the orbital matching using $R_{\mathrm{circ,ISCO}}/M$.

As a complementary criterion, we also match the orbital frequencies at the
respective ISCOs. For prograde equatorial Kerr orbits, the corresponding
mass-normalized frequency is
\begin{equation}
    M\Omega_{\mathrm{ISCO}}^{\mathrm{Kerr}}
    =\frac{1}{\rho_{\mathrm{ISCO}}^{3/2}+a_*}.
    \label{eq:kerr_isco_frequency}
\end{equation}
Unlike the matching of coordinate radii, this comparison relies on an
orbital timescale defined with respect to the asymptotically normalized time
coordinate. We compare the spins from the three prescriptions to see whether
different orbital observables select the same Kerr geometry.

Having established the orbital correspondence, we now
examine whether the same Kerr configurations can also
reproduce the optical properties of the colored black
holes. Since the Kerr shadow is generally not circular,
we characterize its size through the area-equivalent
shadow radius,
\begin{equation}
    R_{\mathrm{sh}}^{\mathrm{Kerr}}
    \equiv
    \sqrt{\frac{\mathcal{A}_{\mathrm{sh}}^{\mathrm{Kerr}}}
    {\pi}},
    \label{eq:kerr_area_equivalent_shadow}
\end{equation}
where $\mathcal{A}_{\mathrm{sh}}^{\mathrm{Kerr}}$ is
the area enclosed by the critical curve in the
asymptotic impact plane. This definition reduces to
the usual shadow radius in spherical symmetry and
provides a common measure of shadow size without
requiring identical shadow shapes.

For each Kerr spin, the shadow contour is constructed from the unstable
spherical photon orbits using the standard formalism based on celestial
coordinates~\cite{PerlickTsupko2022}. We consider spins in the range $0\leq
a_*\leq0.998$ and observer inclinations $0\leq i\leq\pi/2$, where $i$ is
measured relative to the rotation axis. The enclosed area is evaluated by
numerical quadrature, as detailed in Appendix~\ref{app:geodesics}.

For each colored configuration, the equivalent Kerr
spin is determined independently according to the
three orbital matching criteria introduced above.
The residual optical difference is quantified by
\begin{equation}
    \Delta_{\mathrm{K}}^{(q)}
    \equiv
    \min_i\left[
        \frac{
            R_{\mathrm{sh}}^{\mathrm{Kerr}}
            (a_*^{(q)},i)
        }{M}
    \right]
    -\frac{R_{\mathrm{sh}}}{M},
    \label{eq:kerr_shadow_gap}
\end{equation}
where $q\in\{\mathrm{BL},\mathrm{circ},\Omega\}$
denotes matching by the Boyer--Lindquist radius,
circumferential radius, or orbital frequency,
respectively.
A positive value of $\Delta_{\mathrm{K}}^{(q)}$
indicates that the colored shadow is smaller than
the minimum Kerr shadow size associated with the
matched orbital observable.

\begin{figure*}[t]
    \centering
    \includegraphics[width=\textwidth]{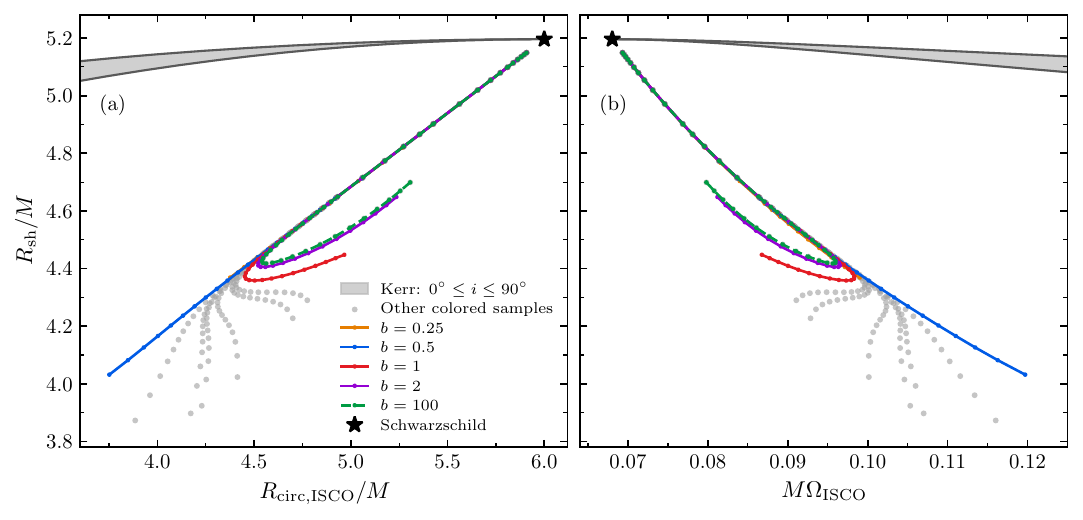}
    \caption{Joint optical and orbital comparison between
    the fundamental one-node colored black holes and
    Kerr black holes at equal ADM mass.
    Panel (a) displays the shadow radius as a function
    of the mass-normalized equatorial circumferential
    ISCO radius $R_{\mathrm{circ,ISCO}}/M$.
    Panel (b) shows the corresponding comparison
    using the mass-normalized orbital frequency
    $M\Omega_{\mathrm{ISCO}}$.
    The shaded regions represent the area-equivalent
    Kerr shadow sizes for observer inclinations
    $0\leq i\leq\pi/2$.
    The colored curves connect hyperbolically admissible
    configurations of representative fixed-$b$ families,
    while the gray points denote the remaining
    admissible samples.
    The black star identifies the Schwarzschild
    reference.}
    \label{fig_kerr_comparison}
\end{figure*}

Figure~\ref{fig_kerr_comparison} presents the joint
optical and orbital comparison for the hyperbolically
admissible colored configurations investigated in
the preceding subsections.
The shaded regions represent the Kerr shadow sizes
obtained by varying the observer inclination at
fixed values of the corresponding orbital observable.

As shown in Fig.~\ref{fig_kerr_comparison}(a),
matching the equatorial circumferential ISCO radius
does not eliminate the optical differences between
the two geometries.
For the configurations sampled within
$0.65\leq r_h\leq2$, the residual shadow difference
lies in the interval
$0.484\lesssim\Delta_{\mathrm{K}}^{(\mathrm{circ})}
\lesssim1.214$.
The corresponding comparison based on the
Boyer--Lindquist radius yields a similar interval,
showing that the optical separation is not an artifact of the choice of radial
coordinate.

Matching the ISCO frequency leaves a similar difference in shadow size, as
shown in Fig.~\ref{fig_kerr_comparison}(b). Within the aforementioned
horizon interval, the residual difference satisfies
$0.486\lesssim\Delta_{\mathrm{K}}^{(\Omega)}
\lesssim1.230$.
Thus, the optical separation persists when the orbital correspondence is
established through a characteristic dynamical timescale rather than through
the position of the ISCO.

The two orbital matches give different Kerr spins. For instance, the colored
configuration with $b=0.5$ and $r_h=0.95$ corresponds to $a_*\simeq0.638$
when matching the circumferential ISCO radius, but to $a_*\simeq0.577$ when
matching the ISCO frequency. Consequently, the orbital effects of
non-Abelian hair cannot generally be represented by a unique effective Kerr
spin.

At larger horizon radii, the colored shadows progressively enter the full
range of Kerr shadow sizes. The differences still remain positive when the
orbital observables are matched in the sampled configurations. For example,
at $b=1$ and $r_h=3$, the colored shadow lies within the full range of Kerr
shadow sizes, whereas matching the circumferential ISCO radius still yields
$\Delta_{\mathrm{K}}^{(\mathrm{circ})}
\simeq0.285$.
This difference decreases to approximately $0.047$ at $r_h=8$, consistently
with the approach to the Schwarzschild optical and orbital scales.

A static colored geometry can share an ISCO observable with a rotating Kerr
black hole and still have a different shadow size. An astrophysical
application of this comparison, however, would require an independent mass
estimate and a reliable identification of the observed orbital scale with
the ISCO. The separation established here should therefore be understood as
a geometrical distinction between the sampled backgrounds rather than a
prediction of their observational distinguishability.

\section{Quasinormal modes of test fields}
\label{sec:qnm}

Having examined the optical and orbital properties of
the colored black holes, we now investigate their
spectral response to external field perturbations.
Quasinormal modes provide characteristic oscillation
and damping timescales associated with wave propagation
in the black hole exterior
\cite{Nollert1999,KokkotasSchmidt1999,
BertiCardosoStarinets2009,KonoplyaZhidenko2011}.
Their investigation complements the preceding
geodesic analysis by probing the effective potential
barriers governing wave dynamics.

\subsection{Perturbation equations and effective potentials}
\label{subsec:test_field_perturbations}

We consider massless scalar and electromagnetic test
fields minimally coupled to the background geometry,
neglecting their backreaction on the spacetime and
any direct interaction with the non-Abelian gauge field.
The corresponding field equations are
\begin{align}
    \nabla_\mu\nabla^\mu\Phi&=0,
    \label{eq:klein_gordon}\\
    \nabla_\mu\mathscr{F}^{\mu\nu}&=0,
    \label{eq:maxwell_test_field}
\end{align}
where $\Phi$ denotes the scalar field and
$\mathscr{F}_{\mu\nu}=\partial_\mu\mathscr{A}_\nu
-\partial_\nu\mathscr{A}_\mu$ is the field strength
associated with the independent electromagnetic
potential $\mathscr{A}_\mu$.

Exploiting the spherical symmetry of the background,
the scalar field can be decomposed as
\begin{equation}
    \Phi(t,r,\theta,\varphi)
    =\frac{\Psi_0(t,r)}{r}
    Y_{\ell m_\varphi}(\theta,\varphi),
    \label{eq:scalar_field_decomposition}
\end{equation}
where $Y_{\ell m_\varphi}$ denotes the scalar spherical
harmonics, with $\ell$ being the angular multipole index
and $m_\varphi$ the azimuthal index.
An analogous decomposition of the electromagnetic
field in vector spherical harmonics yields the
corresponding radial master variables.

Introducing the dimensionless tortoise coordinate $r_*$,
defined by
\begin{equation}
    \frac{dr_*}{dr}
    =\frac{1}{\sqrt{f(r)N(r)}}
    =\frac{1}{N(r)S(r)},
    \label{eq:tortoise_coordinate}
\end{equation}
the perturbation equations can be cast into the
Schr\"odinger-like form
\begin{equation}
    \left[
        -\frac{\partial^2}{\partial t^2}
        +\frac{\partial^2}{\partial r_*^2}
        -V_s(r)
    \right]\Psi_s(t,r)=0,
    \label{eq:time_domain_wave_equation}
\end{equation}
where $s=0$ and $s=1$ label the scalar and
electromagnetic sectors, respectively. The corresponding effective potentials are
\begin{align}
    V_0(r)
    &=f(r)\frac{\ell(\ell+1)}{r^2}
    +\frac{N(r)S(r)}{r}
    \frac{d}{dr}\left[N(r)S(r)\right],
    \label{eq:scalar_effective_potential}\\
    V_1(r)
    &=f(r)\frac{\ell(\ell+1)}{r^2}.
    \label{eq:electromagnetic_effective_potential}
\end{align}
The scalar sector admits multipoles with $\ell\geq0$,
whereas the radiative electromagnetic sector
requires $\ell\geq1$.
In the latter case, both parity sectors are governed
by the same effective potential.

Using the photon potential defined in
Eq.~\eqref{eq:photon_potential}, the effective potentials
can be written in the unified form
\begin{equation}
    V_s(r)=\ell(\ell+1)V_{\mathrm{ph}}(r)
    +(1-s^2)\frac{N(r)S(r)}{r}
    \frac{d}{dr}\left[N(r)S(r)\right].
    \label{eq:unified_wave_potential}
\end{equation}
This representation establishes a direct connection
between the wave dynamics and the null geodesic
structure investigated in Sec.~\ref{sec:shadow}. In particular, the electromagnetic potential is
exactly proportional to the photon potential for
all radiative multipoles. Its maximum therefore
coincides with the unstable circular null orbit.
The scalar potential, on the other hand, contains
an additional contribution involving both metric
functions and their radial derivatives, which
generally shifts its maximum away from the photon
sphere at finite $\ell$.
As $\ell$ increases, the common angular contribution
becomes dominant, and both potentials approach
the same leading geometrical structure,
\begin{equation}
    \lim_{\ell\to\infty}
    \frac{V_s(r)}{\ell(\ell+1)}
    =V_{\mathrm{ph}}(r).
    \label{eq:wave_potential_eikonal_limit}
\end{equation}
This common asymptotic behavior provides the basis
for the correspondence between the quasinormal
spectrum and the characteristic scales of the
unstable circular null orbit.

Assuming a harmonic time dependence,
\begin{equation}
    \Psi_s(t,r)=e^{-i\omega t}\psi_s(r),
    \label{eq:qnm_harmonic_decomposition}
\end{equation}
Eq.~\eqref{eq:time_domain_wave_equation} reduces to
\begin{equation}
    \frac{d^2\psi_s}{dr_*^2}
    +\left[\omega^2-V_s(r)\right]\psi_s=0.
    \label{eq:qnm_radial_equation}
\end{equation}
The regularity of the nonextremal horizon and the
asymptotic flatness of the spacetime imply that
$V_s(r)\to0$ as $r_*\to\pm\infty$.
Quasinormal modes are defined by imposing purely
ingoing waves at the event horizon and purely outgoing
waves at spatial infinity,
\begin{equation}
    \psi_s(r)\sim
    \begin{cases}
        e^{-i\omega r_*}, & r_*\to-\infty,\\[3pt]
        e^{+i\omega r_*}, & r_*\to+\infty.
    \end{cases}
    \label{eq:qnm_boundary_conditions}
\end{equation}
These radiative boundary conditions select a discrete
set of complex frequencies,
\begin{equation}
    \omega_{\ell n}^{(s)}
    =\omega_R-i\omega_I,
    \label{eq:complex_qnm_frequency}
\end{equation}
where $\omega_R$ determines the oscillation frequency,
while $\omega_I>0$ corresponds to exponentially
damped modes.
The overtone index $n=0,1,\ldots$ labels the
quasinormal spectrum, with $n=0$ denoting the
fundamental mode.

In the following, we focus on the fundamental
scalar and electromagnetic modes with $\ell\geq1$,
and report their frequencies as $M\omega$.
As emphasized in Sec.~\ref{subsec:hyperbolicity},
the hyperbolicity of the background gauge equations
and the damping of minimally coupled test fields
constitute distinct properties.
The spectra investigated here therefore characterize
the response of external fields on the colored
geometry, rather than the dynamical stability of
the coupled gravitational and Yang--Mills system.

\subsection{Quasinormal spectra and time-domain evolution}
\label{subsec:qnm_spectra}

We compute the quasinormal frequencies with the third-order WKB
approximation~\cite{SchutzWill1985,IyerWill1987} and independently evolve the
scalar and electromagnetic master equations in time. The WKB method relies on
a local expansion
of the effective potential around its maximum, relating the complex
frequencies to the height and higher derivatives of the potential barrier.
Denoting by $V_{s,p}$ the maximum of $V_s$ and by $V_{s,p}^{(k)}$ its $k$th
derivative with respect to $r_*$ evaluated at that maximum, the third-order
approximation takes the form
\begin{equation}
\begin{split}
    \omega^2={}&V_{s,p}
    +\sqrt{-2V_{s,p}^{(2)}}\,\Lambda_2\\
    &-i\left(n+\frac12\right)
    \sqrt{-2V_{s,p}^{(2)}}(1+\Lambda_3),
    \label{eq:wkb_third_order}
\end{split}
\end{equation}
where $\Lambda_2$ and $\Lambda_3$ are the real correction terms involving
potential derivatives up to fourth and sixth order, respectively, in the
convention of Ref.~\cite{IyerWill1987}. These derivatives are evaluated
using local Chebyshev polynomial representations of the potential in the
coordinate $r_*/M$.

To assess the accuracy of the WKB estimates, we also solve
Eq.~\eqref{eq:time_domain_wave_equation} using a second-order centered
finite-difference scheme on a uniform grid in time and tortoise coordinates,
as detailed in Appendix~\ref{app:qnm}. The initial perturbation is
prescribed as
\begin{equation}
    \Psi_s(0,r_*)=
    \exp\left[-\frac{(r_*-r_{*,0})^2}{2\sigma^2}\right],
    \qquad
    \partial_t\Psi_s(0,r_*)=0,
    \label{eq:qnm_initial_pulse}
\end{equation}
where $\sigma$ denotes the width of the initial pulse. The fundamental
quasinormal frequency is extracted by fitting the intermediate part of the
signal to a damped sinusoid,
\begin{equation}
    \Psi_s(t,r_{*,o})\simeq
    A_s e^{-\omega_I t}
    \cos(\omega_R t+\phi_s),
    \label{eq:ringdown_fit}
\end{equation}
at a fixed observation point $r_{*,o}$. The fitting interval is chosen to
minimize contamination from the initial transient and the tail at late
times. The sensitivity of the extracted frequencies to the numerical
discretization and fitting interval, together with the consistency checks of
the WKB implementation, is discussed in Appendix~\ref{app:qnm}.

Figure~\ref{fig_qnm_properties}(a) displays the effective potentials for
$\ell=2$ and the representative configurations at fixed horizon radius
investigated in the preceding sections. For both perturbation sectors, the
numerical profiles exhibit a single exterior maximum. The potential barriers
are higher than their Schwarzschild counterparts even in the conventional
colored EYM limit, and the logarithmic deformation further enhances their
peak values.

\begin{figure*}[t]
    \centering
    \includegraphics[width=\textwidth]{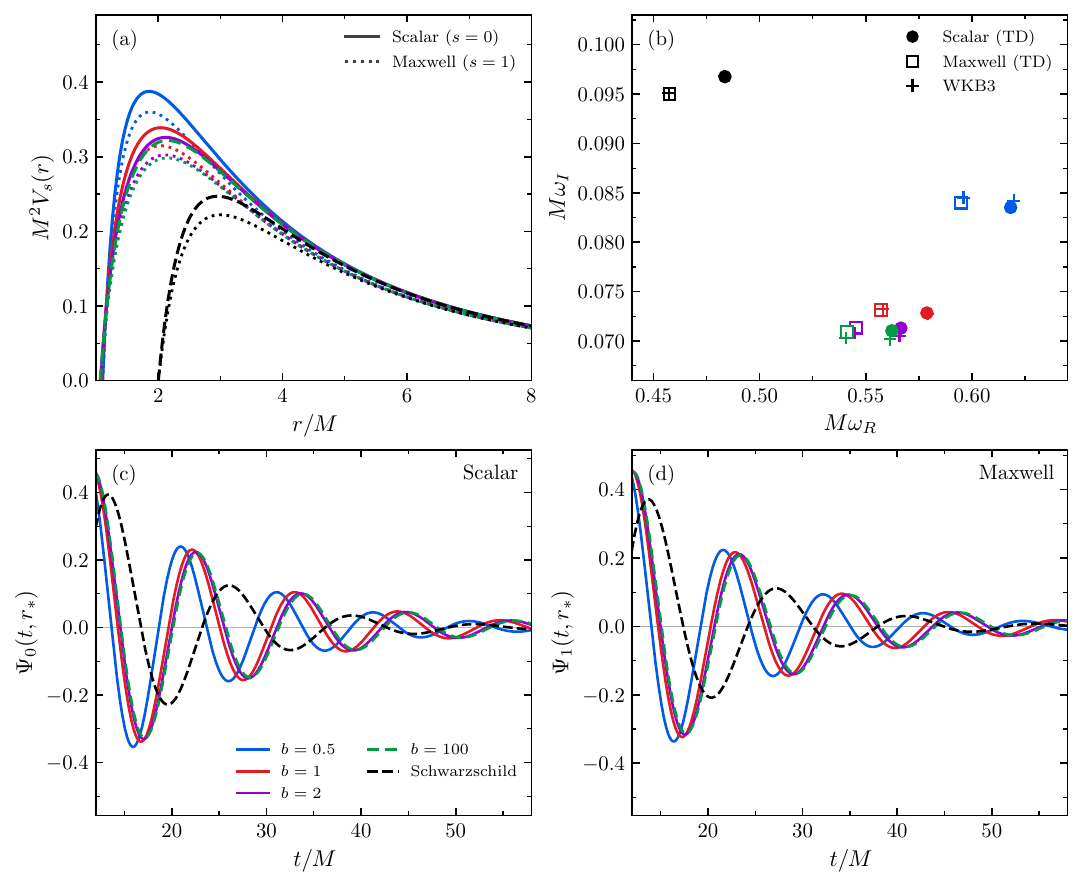}
    \caption{Effective potentials and quasinormal response
    of scalar and electromagnetic test fields for
    $\ell=2$ and the fundamental one-node colored
    black holes at $r_h=1$.
    Panel (a) displays the mass-normalized effective
    potentials $M^2V_s(r)$, with dotted curves
    representing the electromagnetic sector.
    Panel (b) shows the fundamental quasinormal
    frequencies in the $(M\omega_R,M\omega_I)$ plane.
    Filled circles and open squares denote the
    scalar and electromagnetic frequencies extracted
    from time-domain evolution, respectively, while
    crosses indicate the third-order WKB estimates.
    Panels (c) and (d) display the scalar and
    electromagnetic signals as functions of time, respectively.
    The initial Gaussian pulse has width
    $\sigma/M=2.5$, and the observation point is
    located at $r_{*,o}/M=5$, with the origin of
    the tortoise coordinate chosen at the photon sphere.
    The black curves represent the Schwarzschild
    reference.}
    \label{fig_qnm_properties}
\end{figure*}

The scalar potential reaches a higher maximum than the electromagnetic
potential for the same multipole and background. The electromagnetic maximum
lies at the photon sphere. The scalar peak can lie on either side. For
instance, the scalar peak is located outside the photon sphere for $b=100$,
but inside it for $b=0.5$. This behavior reflects the contribution of the
additional geometric term in Eq.~\eqref{eq:unified_wave_potential}, which
affects both the height and radial structure of the scalar potential
barrier.

For both fields, Fig.~\ref{fig_qnm_properties}(b) shows higher oscillation
frequencies and lower damping rates in the colored configurations than in
Schwarzschild. The distinction between the effects of non-Abelian hair and
those of the logarithmic deformation is particularly evident in the scalar
sector. The oscillation frequency extracted from the evolution increases from
$M\omega_R\simeq0.48364$ in
Schwarzschild to $0.56228$ in the conventional colored EYM limit, and
subsequently to $0.61822$ for $b=0.5$.

From Schwarzschild to the conventional colored EYM solution, the damping
rate decreases substantially. It rises again as the logarithmic deformation
strengthens. The corresponding values are $M\omega_I\simeq0.09676$,
$0.07104$, and $0.08352$, respectively. Thus, although the logarithmic
deformation enhances the oscillation frequency, it partially counteracts the
reduction in damping associated with non-Abelian hair.

These spectral differences are also manifest in the
time-domain profiles displayed in
Fig.~\ref{fig_qnm_properties}(c) and (d).
The colored geometries exhibit more rapid oscillations
and a slower decay of the ringdown envelope than
Schwarzschild, consistently with the frequencies
extracted from the numerical signals.

Table~\ref{tab:qnm} provides the fundamental frequencies
for $\ell=1$, $2$, and $3$ in both perturbation sectors,
allowing for a more systematic comparison between
the WKB and time-domain results.
The agreement between the two methods improves with
increasing multipole index, with the damping rates
exhibiting larger relative discrepancies than the
oscillation frequencies.

\begin{table*}[t]
    \caption{Mass-normalized fundamental quasinormal
    frequencies $M\omega$ ($n=0$) of massless scalar
    and electromagnetic test fields for $\ell=1$, $2$,
    and $3$.
    The frequencies are obtained using the third-order
    WKB approximation (WKB3) and time-domain evolution
    (TD).
    All colored configurations have dimensionless
    horizon radius $r_h=1$, with $b=\infty$ denoting
    the conventional colored EYM limit.
    The Schwarzschild frequencies are included as
    reference values.
    The displayed digits do not represent estimates
    of the absolute spectral accuracy.}
    \label{tab:qnm}
    \centering
    \begin{ruledtabular}
    \begin{tabular}{ccrrrr}
        & & \multicolumn{2}{c}{Scalar field ($s=0$)}
          & \multicolumn{2}{c}{Electromagnetic field ($s=1$)}
        \\
        \cline{3-4}\cline{5-6}
        Background & $\ell$ & WKB3 & TD & WKB3 & TD \\
        \hline
        Schwarzschild
        & 1 & $0.29111-0.09800i$ & $0.29295-0.09772i$
            & $0.24587-0.09311i$ & $0.24816-0.09246i$ \\
        & 2 & $0.48321-0.09680i$ & $0.48364-0.09676i$
            & $0.45713-0.09507i$ & $0.45759-0.09500i$ \\
        & 3 & $0.67521-0.09651i$ & $0.67536-0.09650i$
            & $0.65673-0.09563i$ & $0.65690-0.09561i$ \\
        \hline
        $b=\infty$
        & 1 & $0.33846-0.06580i$ & $0.34277-0.07131i$
            & $0.30493-0.06854i$ & $0.30660-0.07117i$ \\
        & 2 & $0.56131-0.07018i$ & $0.56228-0.07104i$
            & $0.54054-0.07031i$ & $0.54119-0.07093i$ \\
        & 3 & $0.78346-0.07081i$ & $0.78385-0.07106i$
            & $0.76856-0.07076i$ & $0.76887-0.07097i$ \\
        \hline
        $b=100$
        & 1 & $0.33846-0.06580i$ & $0.34277-0.07131i$
            & $0.30493-0.06854i$ & $0.30660-0.07117i$ \\
        & 2 & $0.56131-0.07018i$ & $0.56228-0.07104i$
            & $0.54054-0.07031i$ & $0.54119-0.07093i$ \\
        & 3 & $0.78347-0.07081i$ & $0.78385-0.07106i$
            & $0.76856-0.07076i$ & $0.76887-0.07097i$ \\
        \hline
        $b=2$
        & 1 & $0.34246-0.06659i$ & $0.34556-0.07183i$
            & $0.30863-0.07001i$ & $0.30909-0.07188i$ \\
        & 2 & $0.56587-0.07051i$ & $0.56651-0.07130i$
            & $0.54500-0.07080i$ & $0.54533-0.07132i$ \\
        & 3 & $0.78924-0.07098i$ & $0.78950-0.07121i$
            & $0.77430-0.07101i$ & $0.77448-0.07120i$ \\
        \hline
        $b=1$
        & 1 & $0.35479-0.07212i$ & $0.35338-0.07388i$
            & $0.31897-0.07555i$ & $0.31599-0.07435i$ \\
        & 2 & $0.57931-0.07274i$ & $0.57879-0.07284i$
            & $0.55792-0.07326i$ & $0.55724-0.07313i$ \\
        & 3 & $0.80638-0.07247i$ & $0.80617-0.07249i$
            & $0.79121-0.07267i$ & $0.79096-0.07265i$ \\
        \hline
        $b=0.5$
        & 1 & $0.38316-0.08946i$ & $0.37665-0.08460i$
            & $0.34029-0.08802i$ & $0.33578-0.08519i$ \\
        & 2 & $0.61961-0.08422i$ & $0.61822-0.08352i$
            & $0.59600-0.08451i$ & $0.59485-0.08400i$ \\
        & 3 & $0.86212-0.08333i$ & $0.86161-0.08314i$
            & $0.84564-0.08360i$ & $0.84519-0.08344i$ \\
    \end{tabular}
    \end{ruledtabular}
\end{table*}

Using the frequencies extracted from the evolution as the reference,
the largest relative discrepancies for $\ell=2$
are approximately $0.23\%$ in the oscillation
frequency and $1.21\%$ in the damping rate.
For $\ell=3$, these discrepancies decrease to
$0.06\%$ and $0.35\%$, respectively.
At $\ell=1$, however, the differences in damping
reach approximately $7.7\%$ in the scalar sector
and $3.7\%$ in the electromagnetic sector.

These differences should be distinguished from
the numerical uncertainties associated with the
background reconstruction, potential derivatives,
and extraction of frequencies from the numerical signals.
In particular, numerical convergence of the WKB
implementation does not guarantee the accuracy of
the truncated approximation.
Direct evolution in time helps assess small spectral deviations at low multipoles.

\subsection{Eikonal correspondence and damping crossover}
\label{subsec:eikonal_correspondence}

Both effective potentials approach the same leading form in
Eq.~\eqref{eq:wave_potential_eikonal_limit}, which relates the quasinormal
spectrum to the null geodesics in Sec.~\ref{subsec:null_geodesics}. In the
eikonal regime, the leading-order WKB approximation is governed by the
height and curvature of the photon potential at its maximum. For large
$\ell$ and fixed overtone number $n$, the leading quasinormal frequencies
are determined by the angular frequency and Lyapunov exponent of the
unstable circular null orbit
\cite{CardosoEtAl2009}.

Retaining the leading terms in the asymptotic expansion
in inverse powers of $\ell+1/2$
\cite{Dolan:2009nk}, we obtain
\begin{equation}
    \omega_{\ell n}^{\mathrm{eik}}
    \simeq
    \left(\ell+\frac12\right)\Omega_c
    -i\left(n+\frac12\right)\lambda.
    \label{eq:eikonal_qnm_frequency}
\end{equation}
The oscillation frequency is thus controlled by
the angular timescale of the circular null orbit,
whereas the damping rate is governed by its radial
instability.

The correspondence between null geodesics and quasinormal modes may break
down for gravitational or nonminimally coupled perturbations
\cite{KonoplyaStuchlik2017}.
For the minimally coupled test fields considered here, however, the
asymptotic structure of the effective potentials, together with their
single-barrier form and radiative boundary conditions, justifies the
application of the correspondence to the eikonal modes associated with the
potential peak.

\begin{figure*}[t]
    \centering
    \includegraphics[width=\textwidth]{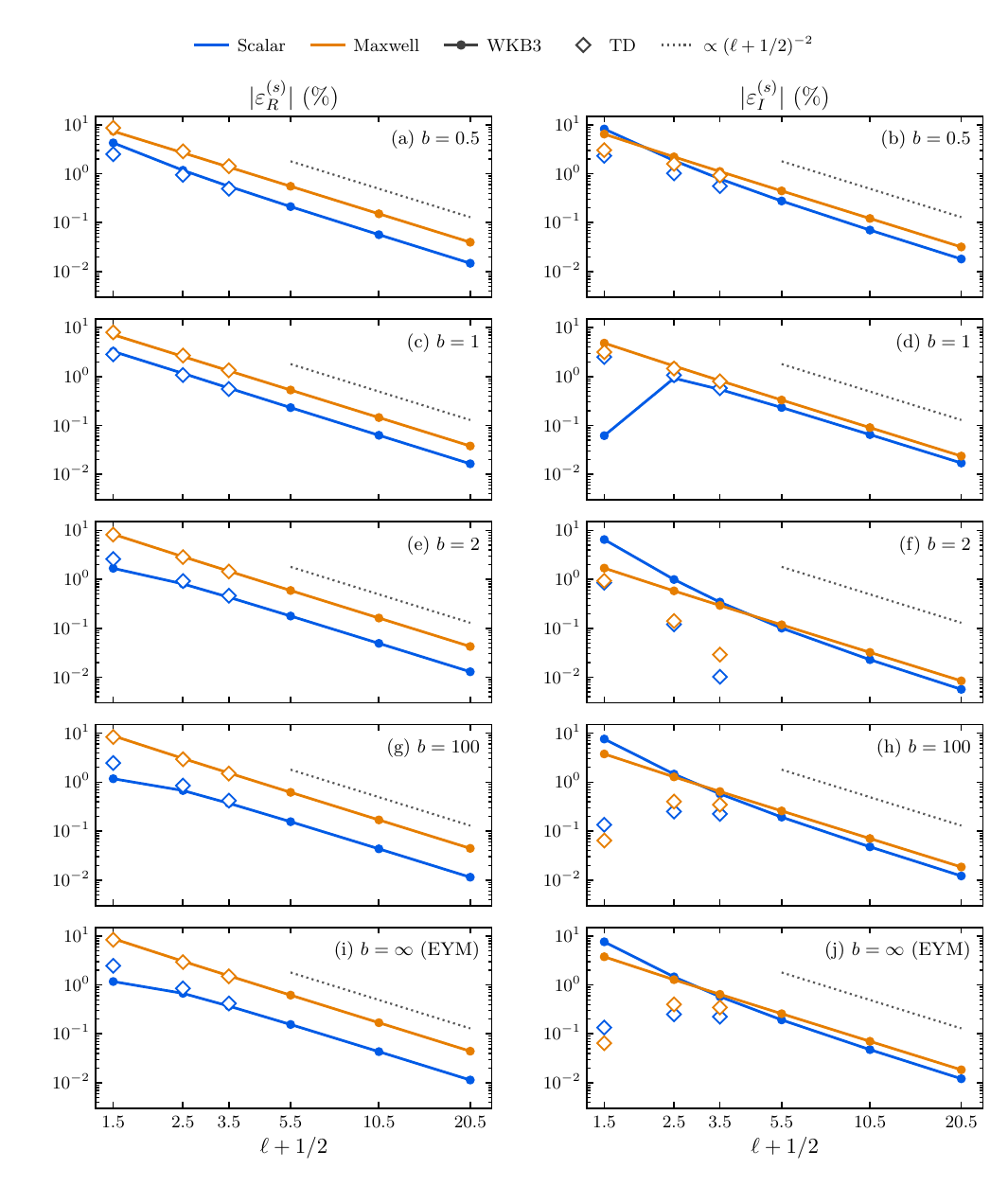}
    \caption{Absolute relative deviations of the
    fundamental scalar and electromagnetic
    quasinormal frequencies from their eikonal
    estimates for the one-node colored black
    holes with $r_h=1$.
    From top to bottom, the rows correspond to
    $b=0.5$, $1$, $2$, $100$, and $\infty$.
    The left and right columns display the
    deviations in oscillation frequency and damping rate, respectively.
    Blue and orange curves represent the scalar
    and electromagnetic sectors.
    Filled circles denote the third-order WKB
    results, while open diamonds represent
    frequencies extracted from time-domain
    evolution.
    The gray dotted lines indicate the reference
    scaling $(\ell+1/2)^{-2}$ with arbitrary
    normalization.
    Identical logarithmic axis ranges are used
    in all panels.}
    \label{fig_eikonal_convergence}
\end{figure*}

To assess the applicability of
Eq.~\eqref{eq:eikonal_qnm_frequency} at finite multipoles,
we introduce the relative deviations
\begin{align}
    \varepsilon_R^{(s)}
    &=\frac{\omega_R^{(s)}}
    {(\ell+1/2)\Omega_c}-1,
    \label{eq:eikonal_real_deviation}\\
    \varepsilon_I^{(s)}
    &=\frac{\omega_I^{(s)}}
    {(n+1/2)\lambda}-1.
    \label{eq:eikonal_imaginary_deviation}
\end{align}
Figure~\ref{fig_eikonal_convergence} displays the
absolute relative deviations from the eikonal
frequencies for the representative colored
configurations with $r_h=1$.
Each row corresponds to a fixed value of $b$,
allowing for a direct comparison between the
scalar and electromagnetic sectors, while the
left and right columns display the deviations
in the oscillation frequencies and damping
rates, respectively.

As the multipole index increases, the deviations in oscillation frequency
decrease in both sectors. They are systematically smaller for the scalar
field in the configurations considered, even though the electromagnetic
potential peaks exactly at the photon sphere. The location of the potential
maximum alone is therefore insufficient to determine the accuracy of the
geodesic correspondence at finite multipoles.

At low multipoles in particular, the deviations in damping rate depend more
strongly on the logarithmic nonlinearity than do the deviations in
oscillation frequency. In contrast to the oscillation frequencies, no
systematic ordering between the scalar and electromagnetic deviations is
observed. For example, the scalar WKB results for $b=1$ in
Fig.~\ref{fig_eikonal_convergence}(d) show that agreement with the eikonal
estimate need not improve monotonically with $\ell$.

For sufficiently large multipoles, the deviations
in both perturbation sectors exhibit a behavior
consistent with the reference scaling
$(\ell+1/2)^{-2}$.
The logarithmic deformation thus modifies the
magnitude of the corrections at finite multipoles
without apparently changing their leading
asymptotic scaling.

Using the relation $R_{\mathrm{sh}}=1/\Omega_c$, established in
Sec.~\ref{subsec:shadow_properties}, the eikonal oscillation frequency can
be expressed as
\begin{equation}
    M\omega_R^{\mathrm{eik}}
    \simeq
    \frac{\ell+1/2}{R_{\mathrm{sh}}/M}.
    \label{eq:shadow_qnm_correspondence}
\end{equation}
A smaller shadow in units of $M$ thus corresponds to a higher oscillation
frequency at leading eikonal order. At leading eikonal order, stationary
points of the normalized shadow correspond to stationary points of the
normalized oscillation frequency, with their extremum character reversed.

A complementary connection with near-critical photon
trajectories emerges through the quality factor
\cite{BertiCardosoStarinets2009},
\begin{equation}
    \mathcal{Q}_{\ell n}^{(s)}
    \equiv
    \frac{\omega_R^{(s)}}{2\omega_I^{(s)}},
    \label{eq:qnm_quality_factor}
\end{equation}
which characterizes the persistence of quasinormal
oscillations relative to their damping timescale.
In the eikonal regime, this quantity reduces to
\begin{equation}
    \mathcal{Q}_{\ell n}^{\mathrm{eik}}
    \simeq
    \frac{\ell+1/2}{2n+1}
    \frac{\Omega_c}{\lambda}.
    \label{eq:eikonal_quality_factor}
\end{equation}
The ratio $\Omega_c/\lambda$ also governs the
logarithmic divergence of the orbit number in
Eq.~\eqref{eq:orbit-number-critical}.
Hence, the angular accumulation of near-critical
photon trajectories and the relative persistence
of quasinormal oscillations admit a common
geometrical interpretation in the eikonal regime.

This connection is already reflected in the fundamental scalar modes with
$\ell=2$. The quality factors extracted from the numerical signals range
from approximately $3.70$ to $3.97$ for the representative colored
configurations, exceeding the Schwarzschild value of $2.50$. Their
nonmonotonic dependence on $b$ follows the trend of the logarithmic winding
coefficient discussed in Sec.~\ref{subsec:photon_trajectories}.

While the configurations at fixed horizon radius examined above exhibit
lower damping rates than Schwarzschild, this property does not persist
throughout the parameter space of the colored solutions. To investigate the
transition between weaker and stronger damping in the eikonal regime, we
introduce the fractional deviation of the mass-normalized Lyapunov exponent
from its Schwarzschild value,
\begin{equation}
    \delta_\lambda(b,r_h)
    \equiv 3\sqrt{3}\,M\lambda(b,r_h)-1.
    \label{eq:lyapunov_relative_deviation}
\end{equation}
Positive and negative values of $\delta_\lambda$ correspond to enhanced and
reduced eikonal damping, respectively, relative to Schwarzschild at equal
ADM mass.

\begin{figure*}[t]
    \centering
    \includegraphics[width=\textwidth]{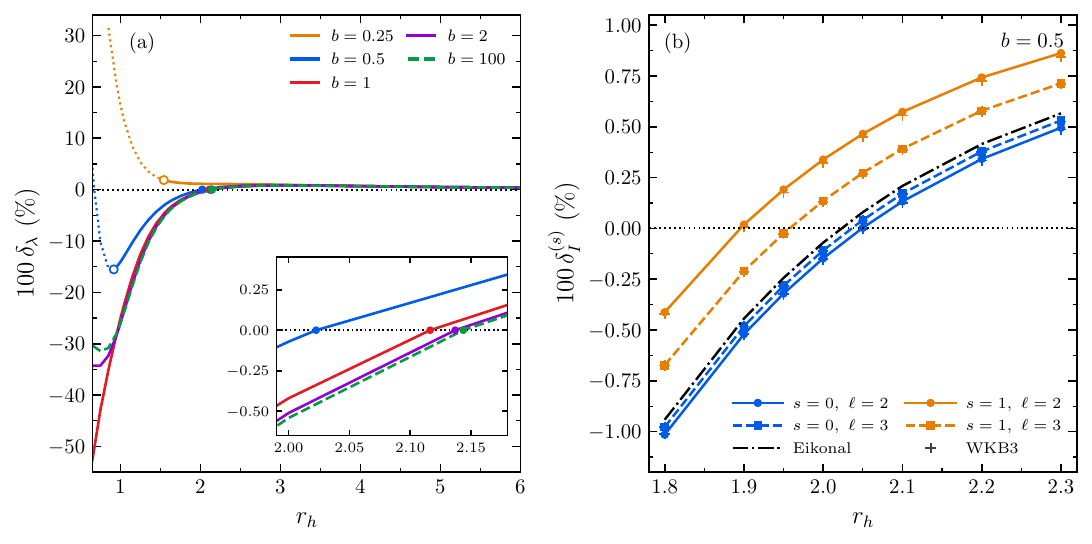}
    \caption{Geometrical and spectral damping crossovers
    of the fundamental one-node colored black holes.
    Panel (a) displays the percentage deviation of
    the mass-normalized Lyapunov exponent from
    its Schwarzschild value for different values
    of $b$.
    The inset resolves the geometrical crossovers
    within the hyperbolic domain.
    Colored dotted segments represent nonhyperbolic
    static continuations, while open and filled circles
    identify the hyperbolicity boundaries and
    admissible geometrical crossings, respectively.
    Panel (b) displays the percentage deviations
    of the fundamental scalar and electromagnetic
    damping rates from their Schwarzschild
    counterparts for $b=0.5$ and $\ell=2,3$.
    Circles and squares represent the time-domain
    frequencies, while crosses denote the third-order
    WKB estimates.
    The black dash-dotted curve represents the
    eikonal prediction.
    Horizontal dotted lines indicate the
    Schwarzschild reference.}
    \label{fig_damping_crossover}
\end{figure*}

Figure~\ref{fig_damping_crossover}(a) displays
$\delta_\lambda$ along families of solutions with
varying horizon radius.
For $b=0.5$, the transition from weaker to stronger
damping occurs within the hyperbolic domain at
$r_h\simeq2.023$, whereas in the conventional colored
EYM limit it occurs at $r_h\simeq2.144$.
Thus, the damping crossover is not an exclusive
consequence of the logarithmic deformation, since
it persists in its absence.
The nonlinearity instead modifies the location
of the crossover and the magnitude of the
corresponding deviations.

For $b=0.25$, $\delta_\lambda$ stays positive throughout the sampled
hyperbolic segment. For sufficiently large horizon radii, the deviations
become progressively smaller, consistently with the recovery of the
Schwarzschild optical scales discussed in
Sec.~\ref{subsec:shadow_properties}.

At finite multipoles, the quasinormal spectrum can cross the Schwarzschild
damping rate at a different horizon radius from the geometrical crossover.
To characterize the latter, we define
\begin{equation}
    \delta_I^{(s)}(b,r_h;\ell,n)
    \equiv
    \frac{M\omega_{I,\ell n}^{(s)}(b,r_h)}
    {\left(M\omega_{I,\ell n}^{(s)}\right)_{\mathrm{Schw}}}
    -1,
    \label{eq:qnm_damping_deviation}
\end{equation}
which, according to Eq.~\eqref{eq:eikonal_qnm_frequency}, satisfies
\begin{equation}
    \lim_{\ell\to\infty}
    \delta_I^{(s)}(b,r_h;\ell,n)
    =\delta_\lambda(b,r_h)
    \label{eq:damping_eikonal_limit}
\end{equation}
for fixed overtone number $n$.

Direct evolution in time confirms that damping can be stronger than in
Schwarzschild at finite multipoles.
For instance, the hyperbolically admissible
configuration with $b=0.25$ and $r_h=1.6$ exhibits
an increase in the fundamental damping rate of
approximately $1.61\%$ in the scalar sector and
$2.40\%$ in the electromagnetic sector for $\ell=2$.
A similar enhancement is found for $b=1$ and
$r_h=2.5$, although the deviations are smaller.
These results establish that the damping enhancement
is not restricted to the eikonal approximation.

Near the geometrical crossover, Fig.~\ref{fig_damping_crossover}(b) compares
$\delta_I^{(s)}$ for the fundamental scalar and electromagnetic modes with
$\ell=2$ and $3$ along the family with $b=0.5$.

The electromagnetic modes exhibit enhanced damping
at smaller horizon radii than their scalar
counterparts.
In particular, at $r_h=2$, the scalar damping
rates remain below the corresponding Schwarzschild
values, whereas the electromagnetic rates exceed
them for both multipoles.
The same background can therefore exhibit opposite
damping behavior depending on the perturbation
sector considered.

This distinction cannot be captured by the leading
eikonal approximation, in which both sectors share
the same damping rate determined by the Lyapunov
exponent.
It reflects corrections to the quasinormal spectrum at finite multipoles.
Although the differences between the crossing
locations become smaller as $\ell$ increases from
$2$ to $3$, their precise determination requires
particular care when the spectral deviations are
comparable to the numerical sensitivity of the
frequency extraction.

In the eikonal limit, the shadow radius sets the leading oscillation
frequency and the radial instability of the photon orbit sets the damping
rate. At finite multipoles, however, the dependence of the effective
potentials on the perturbation sector introduces spectral distinctions
beyond the leading geometrical correspondence.

\section{Orbital and optical extrema and thermodynamic response}
\label{sec:thermo}

Orbital and optical observables become nonmonotonic in the horizon radius at
different values of $b$. Since temperature turning points have also been
identified in these colored geometries~\cite{Muniz2026}, we now investigate
whether the orbital, optical, and thermodynamic extrema exhibit a common
parameter-dependent structure.

\subsection{Thermal response and temperature turning points}
\label{subsec:thermodynamic_properties}

For the static geometries considered here, the Hawking
temperature is determined by the surface gravity of
the event horizon~\cite{Muniz2026}. With the asymptotic normalization
$S(\infty)=1$, the corresponding dimensionless
temperature is
\begin{equation}
    \mathcal{T}
    \equiv \lEYM T_H
    =\frac{S(r_h)N'(r_h)}{4\pi}.
    \label{eq:hawking_temperature}
\end{equation}
Using the horizon relations established in
Sec.~\ref{sec:bg}, this expression becomes
\begin{equation}
    \mathcal{T}
    =\frac{S_h}{4\pi r_h}(1-2m'_h),
    \label{eq:temperature_decomposition}
\end{equation}
where $S_h=S(r_h)$ and $m'_h=m'(r_h)$.

Since the gravitational sector is described by the
Einstein--Hilbert action, the nonlinear gauge
Lagrangian does not modify the area law for the
black hole entropy. Thus,
\begin{equation}
    S_{\mathrm{BH}}
    =\frac{\pi\lEYM^2r_h^2}{G}.
    \label{eq:bh_entropy}
\end{equation}
Introducing the reduced entropy
\begin{equation}
    \mathcal{S}
    \equiv\frac{G}{\lEYM^2}S_{\mathrm{BH}}
    =\pi r_h^2,
    \label{eq:reduced_entropy}
\end{equation}
the first law along a family of colored solutions
at fixed couplings and node number takes the
dimensionless form
\begin{equation}
    dM=\mathcal{T}\,d\mathcal{S}.
    \label{eq:dimensionless_first_law}
\end{equation}
Consequently,
\begin{equation}
    \left(\frac{\partial M}{\partial r_h}\right)_b
    =2\pi r_h\mathcal{T}.
    \label{eq:thermodynamic_mass_derivative}
\end{equation}
For the nonextremal configurations considered here,
$\mathcal{T}>0$, implying that the ADM mass
increases monotonically with the horizon radius
along each fixed-$b$ family.

At fixed $b$, we characterize the local thermal response by the reduced heat
capacity
\begin{equation}
    C_b
    \equiv
    \left(\frac{\partial M}
    {\partial\mathcal{T}}\right)_b,
    \label{eq:heat_capacity_definition}
\end{equation}
where the physical heat capacity is related to its reduced counterpart by
\begin{equation}
    C_b^{\mathrm{phys}}
    =\frac{\lEYM^2}{G}C_b.
    \label{eq:physical_heat_capacity}
\end{equation}
Using Eq.~\eqref{eq:thermodynamic_mass_derivative}, we obtain
\begin{equation}
    C_b
    =\frac{2\pi r_h\mathcal{T}}
    {\left(\partial\mathcal{T}/\partial r_h\right)_b}.
    \label{eq:heat_capacity_temperature_derivative}
\end{equation}
Introducing the logarithmic temperature derivative
\begin{equation}
    \mathcal{D}_{\mathcal{T}}
    \equiv
    \left(\frac{\partial\ln\mathcal{T}}
    {\partial r_h}\right)_b,
    \label{eq:thermal_response_definition}
\end{equation}
the reduced heat capacity can then be written as
\begin{equation}
    C_b
    =\left(\frac{\partial M}{\partial\mathcal{T}}\right)_b
    =\frac{2\pi r_h}{\mathcal{D}_{\mathcal{T}}}.
    \label{eq:heat_capacity}
\end{equation}
Consequently, the zeros of $\mathcal{D}_{\mathcal{T}}$ identify the
temperature turning points, while its sign determines that of the heat
capacity. This representation provides a regular diagnostic of the thermal
response without explicitly resolving the divergences in heat capacity.

Taking the logarithmic derivative of
Eq.~\eqref{eq:temperature_decomposition} along a fixed-$b$ family, we obtain
\begin{equation}
    \mathcal{D}_{\mathcal{T}}
    =-\frac{1}{r_h}
    +\frac{d\ln S_h}{dr_h}
    -\frac{2}{1-2m'_h}\frac{dm'_h}{dr_h}.
    \label{eq:temperature_response}
\end{equation}
The first term comes from the inverse horizon radius. The second comes from
the variation in redshift at the horizon, and the third from the change in
the non-Abelian matter contribution to the radial metric gradient. Here, the
derivatives with respect to $r_h$ describe variations between neighboring
solutions at fixed $b$, rather than radial variations within an individual
spacetime. Note that the Schwarzschild geometry retains only the first term,
yielding $\mathcal{D}_{\mathcal{T}}=-1/r_h<0$. The emergence of a interval
with positive heat capacity in the colored geometries therefore requires the
remaining contributions to overcome this negative geometrical term.

\begin{figure*}[t]
    \centering
    \includegraphics[width=\textwidth]{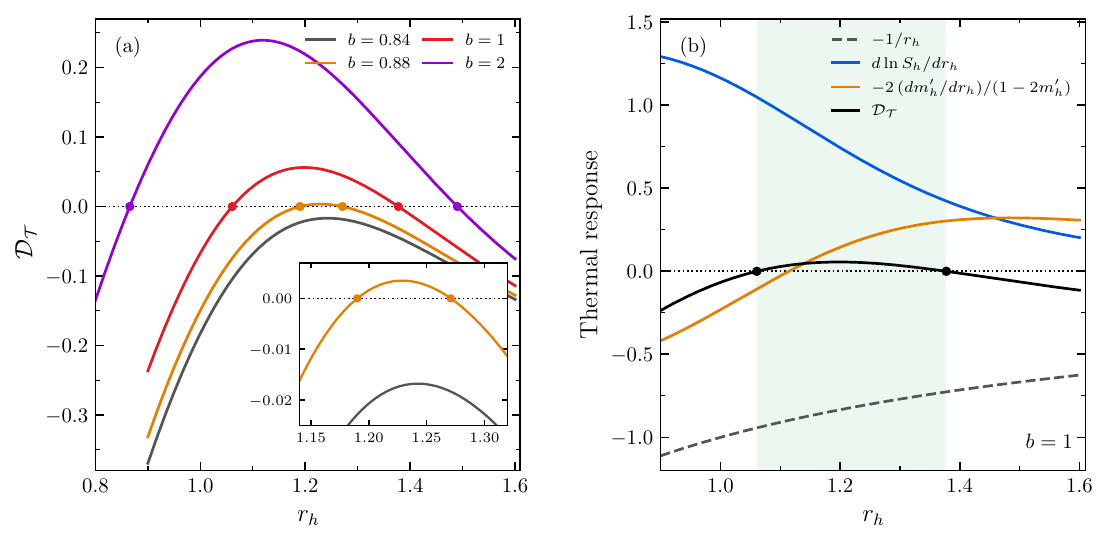}
    \caption{Thermal response of the fundamental
    one-node colored black holes.
    Panel (a) displays the logarithmic temperature
    derivative $\mathcal{D}_{\mathcal{T}}$ for
    different values of $b$, with the inset resolving
    the emergence of two temperature turning points
    at $b=0.88$.
    Panel (b) displays the individual contributions
    to Eq.~\eqref{eq:temperature_response} for $b=1$,
    together with their sum (black solid curve).
    Filled circles identify the temperature turning
    points, and the shaded region denotes the
    interval with positive heat capacity.
    Horizontal dotted lines indicate
    $\mathcal{D}_{\mathcal{T}}=0$.}
    \label{fig_thermal_response}
\end{figure*}

Figure~\ref{fig_thermal_response}(a) displays the thermal response along
representative fixed-$b$ families. While $\mathcal{D}_{\mathcal{T}}$ remains
negative over the sampled configurations with $b=0.84$, a narrow positive
interval emerges at $b=0.88$. The inset resolves the corresponding turning
points at $r_h\simeq1.190$ and $1.271$. As $b$ increases, the two zeros
become more widely separated, extending the branch with positive heat
capacity.

Figure~\ref{fig_thermal_response}(b) shows the terms of the temperature
derivative for $b=1$. The redshift contribution remains positive throughout
the displayed interval, whereas the matter contribution changes sign as the
horizon radius increases. At the temperature minimum, the redshift
contribution compensates both the term from the inverse horizon radius and the
negative matter contribution. At the temperature maximum, by contrast, the
redshift and matter contributions are both positive and jointly balance the
term from the inverse horizon radius.

Different terms of Eq.~\eqref{eq:temperature_response} balance at the two
thermal turning points. This decomposition complements the characterization
of the thermodynamic branches in Ref.~\cite{Muniz2026} by relating their
emergence to the response of the underlying geometry. The interval with
positive heat capacity characterizes a local thermal response and does not,
by itself, establish global thermodynamic or dynamical stability.

\subsection{Emergence of nonmonotonic behavior}
\label{subsec:critical_couplings}

The orbital, optical, and thermal observables become nonmonotonic in the
horizon radius at different values of the nonlinear parameter. To
characterize the emergence of these features within a common mathematical
framework, we consider the observables
\begin{equation}
    \mathcal{O}_1=\frac{r_{\mathrm{ISCO}}}{M},
    \qquad
    \mathcal{O}_2=\frac{R_{\mathrm{sh}}}{M},
    \qquad
    \mathcal{O}_3=\mathcal{T},
    \label{eq:correlated_observables}
\end{equation}
regarded as functions of $b$ and $r_h$ along the fundamental one-node
branch.

The local emergence of a pair of stationary points
in $\mathcal{O}_i$ is associated with a degenerate
stationary configuration $(b_i,r_i)$ satisfying
\begin{equation}
    \left.
    \frac{\partial\mathcal{O}_i}{\partial r_h}
    \right|_{(b_i,r_i)}
    =
    \left.
    \frac{\partial^2\mathcal{O}_i}{\partial r_h^2}
    \right|_{(b_i,r_i)}
    =0.
    \label{eq:critical_observable_conditions}
\end{equation}
Introducing $\delta b_i=b-b_i$ and $u_i=r_h-r_i$,
the local expansion of the first derivative reads
\begin{equation}
\begin{split}
    \frac{\partial\mathcal{O}_i}{\partial r_h}
    ={}&A_i\delta b_i+\frac{1}{2}B_i u_i^2\\
    &+\mathcal{O}(\delta b_i^2,\delta b_i u_i,u_i^3),
    \label{eq:critical_observable_expansion}
\end{split}
\end{equation}
where
\begin{equation}
    A_i=
    \left.
    \frac{\partial^2\mathcal{O}_i}
    {\partial b\,\partial r_h}
    \right|_{(b_i,r_i)},
    \qquad
    B_i=
    \left.
    \frac{\partial^3\mathcal{O}_i}{\partial r_h^3}
    \right|_{(b_i,r_i)}.
    \label{eq:critical_expansion_coefficients}
\end{equation}
For nonzero coefficients satisfying $A_iB_i<0$,
two stationary points emerge locally as $b$ increases
beyond $b_i$.

To leading order, the locations of the two stationary
points are given by
\begin{equation}
    r_{h,\pm}^{(i)}
    =
    r_i\pm
    \sqrt{-\frac{2A_i}{B_i}}
    (b-b_i)^{1/2}
    +\mathcal{O}(b-b_i).
    \label{eq:stationary_point_locations}
\end{equation}
Their separation therefore satisfies
\begin{equation}
    \Delta r_h^{(i)}
    \equiv r_{h,+}^{(i)}-r_{h,-}^{(i)}
    \simeq
    2\sqrt{-\frac{2A_i}{B_i}}
    (b-b_i)^{1/2}.
    \label{eq:extrema_separation_scaling}
\end{equation}

A complementary scaling relation is obtained by
integrating Eq.~\eqref{eq:critical_observable_expansion}
between the two stationary points.
Defining
\begin{equation}
    \Delta\mathcal{O}_i
    \equiv
    \left|
    \mathcal{O}_i(b,r_{h,+}^{(i)})
    -\mathcal{O}_i(b,r_{h,-}^{(i)})
    \right|,
    \label{eq:extrema_amplitude_definition}
\end{equation}
we find
\begin{equation}
    \Delta\mathcal{O}_i
    \simeq
    \frac{4}{3}|A_i|
    \sqrt{-\frac{2A_i}{B_i}}
    (b-b_i)^{3/2}.
    \label{eq:extrema_amplitude_scaling}
\end{equation}
Thus, although the separation between the stationary
points scales with the square root of the distance
from the critical coupling, the difference between
their observable values vanishes considerably faster.
This explains the shallow nonmonotonic structures
identified in the preceding subsections and motivates
a refined numerical treatment in the vicinity of
the critical couplings.

For each observable, we fit a local polynomial in $(b,r_h)$ and solve
Eq.~\eqref{eq:critical_observable_conditions} numerically. The numerical
procedure and its sensitivity to changes in the background resolution and fit
window are discussed in Appendix~\ref{app:critical}. The resulting
critical couplings, horizon radii, and expansion coefficients are summarized
in Table~\ref{tab:critical_couplings}.

\begin{table}[t]
    \centering
    \caption{Critical couplings $b_i$, dimensionless
    horizon radii $r_i$, and local expansion
    coefficients defined in
    Eq.~\eqref{eq:critical_expansion_coefficients}
    for the emergence of orbital, optical, and
    thermal nonmonotonicities.}
    \label{tab:critical_couplings}
    \begin{ruledtabular}
    \begin{tabular}{ccccc}
        $\mathcal{O}_i$ & $b_i$ & $r_i$ & $A_i$ & $B_i$\\
        \hline
        $r_{\mathrm{ISCO}}/M$
        & $0.649865$ & $0.90034$
        & $-8.8789$ & $19.2466$\\
        $R_{\mathrm{sh}}/M$
        & $0.836686$ & $0.89053$
        & $-1.9516$ & $7.8992$\\
        $\mathcal{T}$
        & $0.872903$ & $1.23121$
        & $0.01681$ & $-0.14452$\\
    \end{tabular}
    \end{ruledtabular}
\end{table}

In order of increasing critical coupling, we find
\begin{equation}
    b_1\simeq0.6499
    <b_2\simeq0.8367
    <b_3\simeq0.8729.
    \label{eq:critical_coupling_ordering}
\end{equation}
All three critical configurations lie within the hyperbolic domain. The
orbital and optical extrema therefore emerge before the appearance of the
branch with positive heat capacity as $b$ increases.

The order of the maximum and minimum follows from the signs of the expansion
coefficients. For the ISCO and shadow radii, $A_i<0$ and $B_i>0$, yielding a
local maximum followed by a local minimum as the horizon radius increases.
The opposite signs obtained for the temperature reverse this ordering,
producing a minimum followed by a maximum and thereby opening an interval of
positive heat capacity.

\begin{figure*}[t]
    \centering
    \includegraphics[width=\textwidth]{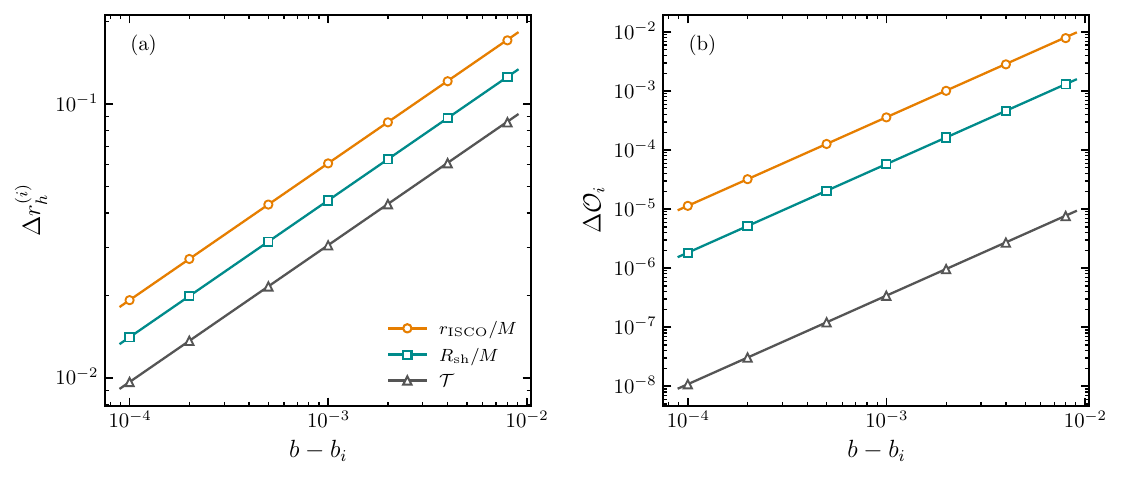}
    \caption{Scaling behavior of the pairs of stationary points near the critical couplings associated with
    orbital, optical, and thermal nonmonotonicities.
    Panel (a) displays the separation
    $\Delta r_h^{(i)}$ between the stationary points,
    while panel (b) shows the difference
    $\Delta\mathcal{O}_i$ between their observable
    values.
    Open markers represent the numerical results,
    whereas solid curves denote the leading-order
    predictions of
    Eqs.~\eqref{eq:extrema_separation_scaling}
    and \eqref{eq:extrema_amplitude_scaling},
    respectively.
    Both axes are logarithmic.}
    \label{fig_critical_scaling}
\end{figure*}

Figure~\ref{fig_critical_scaling} compares the
numerically determined separation and amplitude of
the extrema with the predictions of
Eqs.~\eqref{eq:extrema_separation_scaling}
and \eqref{eq:extrema_amplitude_scaling}.
The horizontal variable $b-b_i$ measures the
distance from the corresponding critical coupling,
allowing the three observables to be compared at
equivalent distances from their respective onsets.

The numerical results are consistent with the
predicted scaling relations,
$\Delta r_h^{(i)}\propto(b-b_i)^{1/2}$ and
$\Delta\mathcal{O}_i\propto(b-b_i)^{3/2}$.
Despite the distinct physical meanings of the
observables, their stationary points emerge
according to the same local mathematical structure.

This common scaling behavior does not imply a causal relation between the
orbital, optical, and thermodynamic phenomena. In particular, the critical
couplings identify changes in the pattern of stationary points of
observables evaluated along the colored branch, rather than bifurcations of
the underlying black hole solutions.

\subsection{Correlation between characteristic radii and thermodynamic branches}
\label{subsec:thermodynamic_correlations}

As $b$ increases, orbital and optical extrema appear before the thermal
extrema, as indicated by Eq.~\eqref{eq:critical_coupling_ordering}. However,
the existence of a branch with positive heat capacity does not necessarily
imply that the minima of the characteristic radii belong to this branch.

To examine this relationship, we denote by $r_h^{(\mathrm{ISCO})}(b)$ and
$r_h^{(\mathrm{sh})}(b)$ the horizon radii at which the mass-normalized ISCO
and shadow radii attain their local minima, respectively. Similarly,
$r_h^{(\mathcal{T}_{\min})}(b)$ and $r_h^{(\mathcal{T}_{\max})}(b)$ denote
the horizon radii associated with the temperature minimum and maximum. The
orbital or optical minimum belongs to the interval with positive heat
capacity when
\begin{equation}
    r_h^{(\mathcal{T}_{\min})}
    <r_h^{(i)}
    <r_h^{(\mathcal{T}_{\max})},
    \qquad
    i\in\{\mathrm{ISCO},\mathrm{sh}\}.
    \label{eq:thermal_orbital_overlap}
\end{equation}

To locate the intersections of the curves of stationary points with the
thermal boundaries, we impose both conditions
\begin{equation}
    \frac{\partial\mathcal{O}_i}{\partial r_h}
    =0,
    \qquad
    \frac{\partial\mathcal{T}}{\partial r_h}
    =0,
    \label{eq:orbital_thermal_intersection}
\end{equation}
where the second derivatives are used to identify the nature of the
corresponding stationary points. Unlike the critical conditions in
Eq.~\eqref{eq:critical_observable_conditions}, these equations describe
coincidences between extrema of distinct observables rather than the
emergence of pairs of stationary points.

\begin{figure*}[t]
    \centering
    \includegraphics[width=\textwidth]{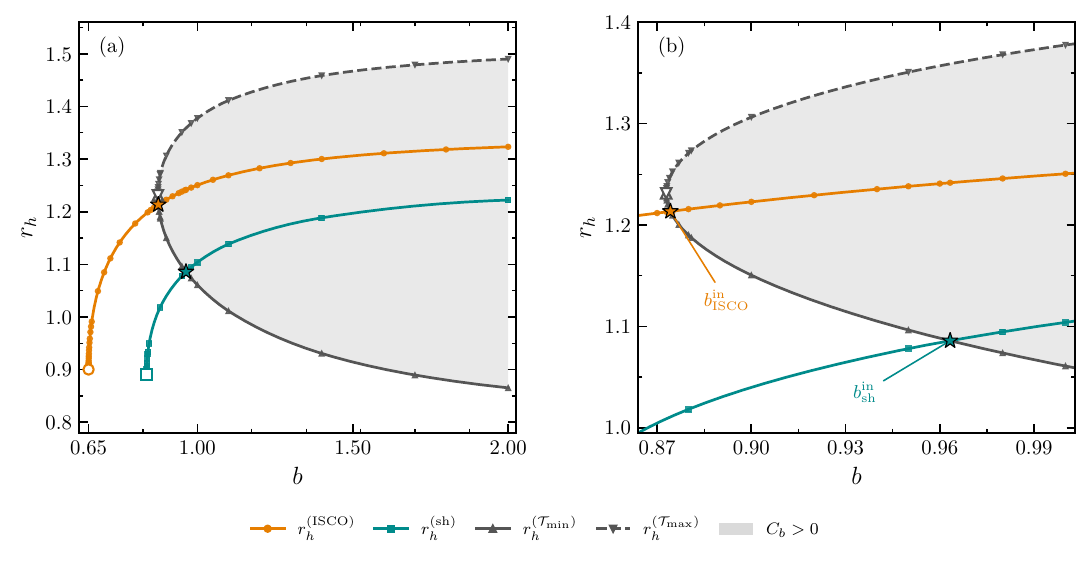}
    \caption{Correlation between the orbital, optical,
    and thermal extrema of the fundamental one-node
    colored black holes in the $(b,r_h)$ parameter
    plane.
    Panel (a) displays the horizon radii associated
    with the minima of $r_{\mathrm{ISCO}}/M$ and
    $R_{\mathrm{sh}}/M$, together with those of the
    temperature minimum and maximum.
    The shaded region denotes the interval of
    positive heat capacity.
    Panel (b) enlarges the region containing the
    intersections between the orbital and optical
    minima and the lower thermal boundary.
    Open markers identify the degenerate stationary
    points, while stars denote the intersections
    at $b_{\mathrm{ISCO}}^{\mathrm{in}}$ and
    $b_{\mathrm{sh}}^{\mathrm{in}}$.
    The remaining markers represent numerical
    stationary points, with interpolating curves
    provided as guides to the eye.}
    \label{fig_thermodynamic_correlations}
\end{figure*}

Figure~\ref{fig_thermodynamic_correlations}(a) displays the trajectories of
the orbital, optical, and thermal extrema in the $(b,r_h)$ parameter plane.
The shaded region represents the interval of positive heat capacity bounded
by the two temperature turning points. Immediately above the thermal
critical coupling $b_3$, neither the ISCO minimum nor the shadow minimum
lies within this interval. As the logarithmic deformation weakens, the
region with positive heat capacity expands, first encompassing the orbital
minimum and subsequently the optical one. The corresponding intersections
are resolved in Fig.~\ref{fig_thermodynamic_correlations}(b).

Solving Eq.~\eqref{eq:orbital_thermal_intersection}, we obtain
\begin{align}
    b_{\mathrm{ISCO}}^{\mathrm{in}}
    &\simeq 0.874243,
    \label{eq:isco_thermal_entry}\\
    b_{\mathrm{sh}}^{\mathrm{in}}
    &\simeq 0.963282,
    \label{eq:shadow_thermal_entry}
\end{align}
with the corresponding dimensionless horizon radii $r_h\simeq1.213430$ and
$1.085822$, respectively. Both intersections occur at the lower thermal
boundary and lie within the hyperbolic domain. Together with the critical
couplings obtained in the preceding subsection, these results establish the
hierarchy
\begin{equation}
    b_1<b_2<b_3
    <b_{\mathrm{ISCO}}^{\mathrm{in}}
    <b_{\mathrm{sh}}^{\mathrm{in}}.
    \label{eq:extended_critical_ordering}
\end{equation}
The orbital minimum thus enters the interval with positive heat capacity
shortly after its formation, whereas the optical minimum requires a
substantially weaker logarithmic deformation.

Both the orbital and optical extrema exist below $b_3$, before any interval
with positive heat capacity forms.

At leading eikonal order, a minimum of the mass-normalized shadow radius is
a maximum of the mass-normalized oscillation frequency by
Eq.~\eqref{eq:shadow_qnm_correspondence}. Consequently, the intersection at
$b_{\mathrm{sh}}^{\mathrm{in}}$ also identifies the coincidence between this
spectral maximum and the temperature minimum.

The locations of these extrema track different responses to the same
background geometry. The comparison establishes their coincidence at
specific couplings and leaves open both causality and dynamical stability.

\section{Conclusions}
\label{sec:concl}

We studied the fundamental one-node branch of asymptotically flat colored
black holes in logarithmic nonlinear Einstein--Yang--Mills theory.
Comparisons with Schwarzschild and conventional colored EYM solutions
distinguished the effects of non-Abelian hair from those of the logarithmic
gauge field action. We focused on backgrounds with a hyperbolic exterior.

At fixed horizon radius, strengthening the logarithmic nonlinearity reduces
the total exterior mass fraction, redistributes the gauge field energy, and
changes the radial dependence of gravitational redshift. Together, the
redistribution and redshift changes account for the larger deviations from
Schwarzschild in the strong-field region. In the representative
configurations at fixed horizon radius, the shadow and ISCO radii are
smaller in units of the ADM mass, the frequencies at the corresponding
orbits are higher, and photons sweep out more azimuth near the critical
impact parameter.

Matching the equatorial circumferential ISCO radius or the ISCO frequency to
Kerr still leaves a difference in shadow size throughout the sampled
configurations. Matching both observables thus gives a more restrictive test
of the geometrical correspondence.

For minimally coupled scalar and electromagnetic test fields, the smaller
shadow size gives a higher oscillation frequency in the eikonal limit.
Damping can be weaker or stronger than in Schwarzschild, with a crossover
that persists in conventional colored EYM theory. At finite multipoles, the
positions of the crossovers depend on the field and can differ from the
crossover inferred from the Lyapunov exponent. On the same background,
scalar damping can be weaker than in Schwarzschild while electromagnetic
damping is stronger.

Pairs of stationary points in the orbital, optical, and thermal observables
appear at $b_1\simeq0.6499$, $b_2\simeq0.8367$, and $b_3\simeq0.8729$,
respectively. In each case, the separation between the two points scales as
$(b-b_i)^{1/2}$ and the difference in the observable between them scales as
$(b-b_i)^{3/2}$. The different powers account for the shallow extrema near
the critical couplings. Both laws describe stationary points of observables
along a continuous branch of black hole solutions.

Orbital and optical extrema already exist below the onset of positive heat
capacity. The minima of the ISCO and shadow radii in units of the ADM mass enter the
interval with positive heat capacity at
$b_{\mathrm{ISCO}}^{\mathrm{in}}\simeq0.8742$ and
$b_{\mathrm{sh}}^{\mathrm{in}}\simeq0.9633$, respectively. At the second
intersection, the maximum of the mass-normalized eikonal oscillation
frequency coincides with the minimum of the Hawking temperature.

Departures from Schwarzschild diminish as the horizon radius grows relative
to the EYM length scale. The astrophysical relevance of these deviations
depends on the physical scale of the non-Abelian sector and the lifetime of
the colored configurations. The EHT comparison is a geometrical consistency
test using the inferred shadow sizes.

Dynamical stability requires a separate analysis of the coupled
gravitational and Yang--Mills perturbations. Exterior hyperbolicity,
positive heat capacity, and damping of minimally coupled test fields each
address a different property of the backgrounds. Calculating the coupled
spectrum would show how the logarithmic nonlinearity affects the
instabilities known in conventional colored EYM black holes.

\begin{acknowledgments}
MCA would like to thank Funda\c{c}\~{a}o Cearense de Apoio ao Desenvolvimento Cient\'{i}fico e Tecnol\'{o}gico (FUNCAP) under process No. DC3-0235-00076.01.00/24, and Conselho Nacional de Desenvolvimento Cient\'{i}fico  e Tecnol\'{o}gico - Brasil (CNPq) under process No. 304145/2025-4 for financial support. EO thanks the Funda\c{c}\~ao Cearense de Apoio ao Desenvolvimento Cient\'{i}fico e Tecnol\'ogico (FUNCAP), under the grant BP6-0241-00335.01.00/25. JF would like to thank CNPq (Grant 304485/2023-3) for financial support. CRM would like to thank the Conselho Nacional de Desenvolvimento Cient\'{i}fico e Tecnol\'{o}gico (CNPq) for partial financial support, through grant 301122/2025-3. He also thanks the Universidade Estadual do Cear\'a (UECE) for support. 
\end{acknowledgments}

\appendix

\section{Numerical methods and consistency checks}
\label{app:numerical_methods}

This appendix summarizes the numerical procedures
employed to reconstruct the colored black hole
backgrounds and evaluate their optical, orbital,
spectral, and thermal observables.
The numerical sensitivity of the results is assessed
through variations of the integration parameters,
independent consistency relations, and local
refinements in parameter space.

\subsection{Background reconstruction and hyperbolicity}
\label{app:background}

We solve Eqs.~\eqref{eq:mp}--\eqref{eq:wp} as a nonlinear boundary value
problem by adaptive collocation. For sequences with varying horizon radius, we
introduce the auxiliary coordinate $x=r/r_h$ and the numerical variables
\begin{equation}
    \mathbf{Y}(x)=
    \left(
        \frac{m(r)}{r_h},
        \ln S(r),
        w(r),
        r_hw'(r)
    \right)^{\mathrm{T}}.
    \label{eq:numerical_state_vector}
\end{equation}
This representation fixes the horizon at $x=1$ for all configurations and
facilitates continuation along families with varying $r_h$.

We integrate from $r=r_h+\varepsilon$ to the finite outer boundary $R$. At
the inner boundary, truncating the regular horizon expansions in
Eq.~\eqref{eq:numerical_initial_conditions} at leading nontrivial order
yields the numerical boundary conditions
\begin{align}
    m(r_h+\varepsilon)
    &=\frac{r_h}{2}+m'_h\varepsilon,
    \nonumber\\
    w(r_h+\varepsilon)
    &=w_h+w'_h\varepsilon,
    \nonumber\\
    w'(r_h+\varepsilon)&=w'_h.
    \label{eq:bvp_inner_conditions}
\end{align}
At the outer boundary, we impose
\begin{equation}
    \ln S(R)=0,
    \qquad
    w'(R)+\frac{w(R)+1}{R}=0.
    \label{eq:bvp_outer_conditions}
\end{equation}
The horizon gauge amplitude $w_h$ is determined as an additional unknown of
the boundary value problem.

Neighboring solutions are used as initial profiles
for continuation in $b$ and $r_h$.
The fundamental colored branch is identified by
requiring a single exterior node of $w(r)$,
a nonextremal event horizon, and $N(r)>0$ throughout
the sampled exterior domain.
The conventional EYM reference is obtained by
setting $b^{-2}=0$ directly in the reduced field
equations.

To assess the sensitivity of the reconstructed backgrounds, we vary the
outer boundary $R$, the offset $\varepsilon$ from the horizon, and the
collocation tolerance. Table~\ref{tab:background_convergence} illustrates
the convergence of the horizon gauge amplitude, the ADM mass, and the
position of the exterior gauge field node for the representative
configurations with $r_h=1$.

\begin{table}[t]
    \centering
    \caption{Absolute variations of representative
    background quantities for $r_h=1$ under
    refinement from $(R,\varepsilon)
    =(300,10^{-5})$ to $(600,5\times10^{-6})$,
    with a collocation tolerance of $2\times10^{-8}$.
    The quantity $r_{\mathrm{node}}$ denotes the
    radial position of the exterior gauge field node.}
    \label{tab:background_convergence}
    \begin{ruledtabular}
    \begin{tabular}{cccc}
        $b$ &
        $|\Delta w_h|$ &
        $|\Delta M|$ &
        $|\Delta r_{\mathrm{node}}|$\\
        \hline
        $0.5$ & $4.14\times10^{-8}$
              & $5.36\times10^{-7}$
              & $8.53\times10^{-8}$\\
        $1$   & $7.61\times10^{-9}$
              & $2.96\times10^{-7}$
              & $2.41\times10^{-8}$\\
        $2$   & $4.19\times10^{-9}$
              & $2.48\times10^{-7}$
              & $1.51\times10^{-8}$\\
        $100$ & $3.34\times10^{-9}$
              & $2.33\times10^{-7}$
              & $1.27\times10^{-8}$\\
    \end{tabular}
    \end{ruledtabular}
\end{table}

Across these configurations, the relative variations
remain below $7.0\times10^{-8}$ for $w_h$,
$6.0\times10^{-7}$ for $M$, and
$3.4\times10^{-8}$ for the node position.
Additional refinements up to $R=1000$ are employed
in the calculations requiring higher numerical
resolution.
These comparisons quantify the sensitivity of the
background reconstruction, rather than providing
rigorous error bounds for the derived observables.

We test hyperbolicity at the event horizon using the analytical limits and
across the numerical exterior domain. For the principal parameter scans, the
characteristic functions are sampled on radial meshes containing between
$12000$ and $18000$ points, with increased resolution near the horizon.

Configurations for which either characteristic
function becomes nonpositive are excluded from
the hyperbolically admissible sample, although
their static continuations may be retained for
illustrative purposes.
The boundaries of the hyperbolic domain are
refined numerically by locating the zeros of
the minimum characteristic coefficient along
fixed-$b$ sequences.

This procedure provides a numerical assessment
of exterior hyperbolicity within the sampled
parameter space and should not be interpreted
as a proof of dynamical stability.

\subsection{Optical and orbital calculations}
\label{app:geodesics}

We obtain the metric derivatives for null and timelike geodesics directly
from the background field equations. Introducing $s(r)=\ln S(r)$, the first
and second derivatives of the temporal metric function are computed as
\begin{align}
    f'&=e^{2s}(N'+2Ns'),
    \nonumber\\
    f''&=e^{2s}
    \left[N''+4N's'+2Ns''+4N(s')^2\right],
    \label{eq:numerical_metric_derivatives}
\end{align}
where the derivatives of $N$ and $s$ are obtained from the reduced
Einstein--Yang--Mills equations. This procedure avoids successive numerical
differentiation of the interpolated metric profiles.

The exterior roots of the condition for a photon sphere
\eqref{eq:photonsphere} and the condition for marginal stability \eqref{eq:isco} are identified through
sign changes on logarithmically spaced radial meshes and subsequently
refined using Brent's method. The nature of the corresponding circular
orbits is verified through the curvature of the photon potential and the
sign of the squared radial epicyclic frequency, respectively.

As complementary consistency checks, the Lyapunov
exponent is evaluated using five-point finite
differences of the photon potential, while the
ISCO radius is independently recovered from
finite-difference approximations to the metric
derivatives and the condition $dL^2/dr=0$.

For the angular integrals in Eqs.~\eqref{eq:orbit-number-capture} and
\eqref{eq:orbit-number-scattering}, we use the inverse radial coordinate
$z=1/r$, which maps spatial infinity to $z=0$. Defining
\begin{equation}
    \widetilde{S}(z)=S(1/z),
    \qquad
    \widetilde{V}(z)=z^2f(1/z),
    \label{eq:inverse_radial_variables}
\end{equation}
the integration is performed over a finite domain. Beyond the numerical
outer boundary $R$, the metric is continued using its leading asymptotically
flat form, $N=1-2M/r$ and $S=1$.

For scattered trajectories, the square-root
singularity at the turning point $z_t=1/r_t$
is regularized by the substitution
$z=z_t(1-y^2)$, yielding
\begin{equation}
    n_{\mathrm{sca}}
    =\frac{2z_t}{\pi}
    \int_0^1
    \frac{
        y\,\widetilde{S}\left(z_t(1-y^2)\right)
    }{
        \sqrt{\xi^{-2}
        -\widetilde{V}\left(z_t(1-y^2)\right)}
    }\,dy.
    \label{eq:regularized_scattering_integral}
\end{equation}
To reduce numerical cancellation near the turning
point, the potential difference is evaluated through
a second-order Taylor expansion whenever
$z_t-z<10^{-6}$.

Both capture and scattering integrals are evaluated
using adaptive quadrature, with absolute and relative
tolerances of $2\times10^{-9}$.
Selected calculations are repeated with tolerances
of $2\times10^{-10}$.
The representative photon trajectories are
reconstructed by cumulative integration of the
corresponding angular integrands.

The sensitivity of the optical and orbital observables to background
refinement and alternative evaluation procedures is summarized in
Table~\ref{tab:geodesic_validation}. For the sequences at fixed horizon
radius, the characteristic radii and frequencies exhibit relative variations
below $6.0\times10^{-7}$ under the background refinement considered. For
sequences with varying horizon radius, the corresponding variations in the
shadow and
ISCO radii remain below $2.1\times10^{-6}$ at the selected validation
points.

\begin{table}[t]
    \centering
    \caption{Maximum numerical variations and
    discrepancies from consistency checks for the optical
    and orbital observables.
    The comparison of backgrounds at fixed horizon radius uses
    $R=300$ and $600$, whereas the comparison along sequences with varying
    horizon radius uses $R=600$ and $1000$, together
    with the corresponding near-horizon and
    tolerance refinements.
    All entries are relative differences,
    except for those explicitly denoted as absolute.}
    \label{tab:geodesic_validation}
    \begin{ruledtabular}
    \begin{tabular}{lc}
        Numerical test & Maximum difference\\
        \hline
        \multicolumn{2}{l}{\textit{Fixed-horizon backgrounds}}\\
        $r_{\mathrm{ph}}/M$ & $5.88\times10^{-7}$\\
        $R_{\mathrm{sh}}/M$ & $5.99\times10^{-7}$\\
        $M\lambda$ & $5.86\times10^{-7}$\\
        $r_{\mathrm{ISCO}}/M$ & $5.82\times10^{-7}$\\
        $M\Omega_{\mathrm{ISCO}}$ & $5.76\times10^{-7}$\\[2pt]
        \multicolumn{2}{l}{\textit{Backgrounds with varying horizon radius}}\\
        $R_{\mathrm{sh}}/M$ & $2.06\times10^{-6}$\\
        $r_{\mathrm{ISCO}}/M$ & $1.65\times10^{-6}$\\[2pt]
        \multicolumn{2}{l}{\textit{Consistency checks}}\\
        Lyapunov exponent (FD) & $1.68\times10^{-5}$\\
        ISCO (metric FD) & $6.40\times10^{-5}$\\
        ISCO ($dL^2/dr=0$) & $6.25\times10^{-8}$\\
        Logarithmic coefficient & $6.83\times10^{-5}$\\
        Winding quadrature (absolute)
        & $5.35\times10^{-9}$
    \end{tabular}
    \end{ruledtabular}
\end{table}

The finite-difference (FD) checks provide complementary assessments of the
metric and potential derivatives. In particular, the ISCO radii obtained
from the condition for marginal stability agree with those determined from
$dL^2/dr=0$ to within a relative difference of approximately
$6.3\times10^{-8}$ for the configurations at fixed horizon radius.

The logarithmic winding coefficients extracted
from the numerical angular integrals over
$10^{-6}\leq|\xi/\xi_c-1|\leq10^{-4}$
agree with the analytical prediction in
Eq.~\eqref{eq:orbit-number-critical}
to within a relative difference of
$6.9\times10^{-5}$.
This comparison includes both numerical sensitivity
and finite-distance corrections to the leading
logarithmic behavior.

For the comparison with Kerr black holes, the
equivalent spins are determined by root finding
over the interval $0\leq a_*\leq0.998$,
using the three orbital matching prescriptions
introduced in Sec.~\ref{subsec:kerr_comparison}.

To find the area enclosed by the Kerr critical curve, we integrate its upper
half in the asymptotic impact plane and use reflection symmetry.
Parametrizing the contour by the dimensionless radius $\rho$ of the
spherical photon orbits, the endpoint behavior is regularized through the
transformation
\begin{equation}
    \rho=
    \frac{\rho_++\rho_-}{2}
    -\frac{\rho_+-\rho_-}{2}\cos u,
    \qquad 0\leq u\leq\pi,
    \label{eq:kerr_quadrature_transformation}
\end{equation}
where $\rho_\pm$ delimit the visible portion of the family of spherical photon
orbits for the specified observer inclination.

The resulting integral is evaluated using 96-point Gauss--Legendre
quadrature, with the polar configuration treated through its analytical
limit. We obtain the intervals of shadow sizes by sampling observer
inclinations at steps of $1^\circ$. Repeating the calculations with 128
quadrature points and an inclination spacing of $0.5^\circ$ preserves the
positive residual shadow differences for all 491 hyperbolically admissible
colored configurations and all three orbital matching prescriptions. The
optical separation persists under these refinements.

\subsection{Calculation of quasinormal modes}
\label{app:qnm}

We compute the quasinormal modes in the coordinates $x_*=r_*/M$ and
$\widehat{t}=t/M$, with the origin of the tortoise coordinate chosen at the
photon sphere, $x_*(r_{\mathrm{ph}})=0$. To reconstruct the radial
coordinate as a function of $x_*$, we introduce $z=\ln(r-r_h)$ and integrate
\begin{equation}
    \frac{dz}{dx_*}
    =\frac{MN(r)S(r)}{r-r_h}.
    \label{eq:numerical_tortoise_coordinate}
\end{equation}
This representation is convenient near a nonextremal horizon, where the
right-hand side approaches the finite limit $MN'_hS_h$.

The coordinate transformation is reconstructed over
$-110\leq x_*\leq130$, using absolute and relative
integration tolerances of $2\times10^{-12}$ and
$2\times10^{-11}$, respectively.
Below the inner boundary of the numerical background,
the leading near-horizon behavior of the metric
functions is used.
The mass-normalized effective potentials,
$\widehat{V}_s=M^2V_s$, are subsequently evaluated
using the reconstructed metric profiles and the
background field equations.

For the third-order WKB calculations, the maximum
of the scalar effective potential is determined
by bounded numerical optimization, whereas the
electromagnetic maximum is located directly at
the photon sphere.
The potential derivatives required in
Eq.~\eqref{eq:wkb_third_order} are obtained from
a local Chebyshev representation,
\begin{equation}
    \widehat{V}_s(x_*)
    \simeq
    \sum_{k=0}^{d}c_k
    T_k\left(\frac{x_*-x_p}{h}\right),
    \label{eq:chebyshev_potential}
\end{equation}
where $x_p$ denotes the potential maximum and
$T_k$ are Chebyshev polynomials.

The reference representation employs a polynomial
of degree $d=12$ over the interval
$|x_*-x_p|\leq h$, with $h=1.3$ and
101 Chebyshev--Lobatto sampling points.
The derivatives up to sixth order are evaluated
analytically from the fitted polynomial.
The sensitivity of the resulting frequencies is
assessed by repeating the calculations with
$(h,d)=(1,12)$, $(1.6,12)$, and $(1.3,10)$.
These variations probe the numerical evaluation
of the WKB expression, rather than the accuracy
of the truncated WKB approximation itself.

On a uniform grid in $(\widehat{t},x_*)$, we discretize the equation of
motion with second-order centered finite differences. Denoting the temporal
and spatial grid indices by $j$ and $k$, respectively, the evolution scheme
reads
\begin{equation}
\begin{split}
    \Psi_k^{j+1}={}&2\Psi_k^j-\Psi_k^{j-1}\\
    &+\nu^2\left(
        \Psi_{k+1}^j-2\Psi_k^j+\Psi_{k-1}^j
    \right)\\
    &-(\Delta\widehat{t})^2
    \widehat{V}_{s,k}\Psi_k^j,
    \label{eq:numerical_wave_evolution}
\end{split}
\end{equation}
where $\nu=\Delta\widehat{t}/\Delta x_*$ is the Courant number.

The numerical domain is
$-100\leq x_*\leq120$, with the evolution
extended to $\widehat{t}=85$.
Homogeneous Dirichlet conditions are imposed
at the spatial boundaries, which are sufficiently
distant from the observation point $x_{*,o}=5$
to prevent boundary reflections from reaching
it within the causal propagation time considered.
The calculations are performed with
$\Delta x_*=0.05$ and $0.025$, keeping
$\nu=0.5$ fixed.

We start with a Gaussian pulse centered at $x_*=0$, with width
$\sigma/M=2.5$ and vanishing initial time derivative. The fundamental
frequency is extracted by fitting the signal to Eq.~\eqref{eq:ringdown_fit}.
For a given trial complex frequency, the sine and cosine amplitudes are
determined by linear least squares, leaving only the oscillation frequency
and damping rate as nonlinear fitting parameters.

On the finer grid, we extract the reference frequencies over
$50\leq\widehat{t}\leq75$. The sensitivity to the fitting interval is
assessed using the alternative windows $40\leq\widehat{t}\leq65$ and
$60\leq\widehat{t}\leq85$.

Table~\ref{tab:qnm_numerical_validation} summarizes the maximum absolute variations of the complex frequencies under background refinement, changes in the local potential representation, and variations of the time-domain grid and fitting interval. For the time-domain calculations, the sensitivity to the fitting interval exceeds that associated with grid refinement for the multipoles considered. The numerical variations of the WKB frequencies are substantially smaller than the largest discrepancies between the WKB and time-domain
results reported in Sec.~\ref{subsec:qnm_spectra},
particularly for $\ell=1$.
This distinction indicates that the latter discrepancies cannot be attributed solely to the numerical evaluation of the potential derivatives. The variations reported here quantify the sensitivity to the numerical choices tested and do not constitute rigorous bounds on the absolute spectral errors.

\begin{table*}[t]
    \centering
    \caption{Maximum absolute variations of the
    mass-normalized complex frequencies $M\omega$
    under numerical refinements for the representative
    configurations at $r_h=1$.
    The WKB background comparisons include the
    corresponding refinements of the near-horizon
    offset and collocation tolerance.
    The tests of the potential representation and the evolution in time
    include the Schwarzschild reference.}
    \label{tab:qnm_numerical_validation}
    \begin{ruledtabular}
    \begin{tabular}{llccc}
        Method & Numerical test
        & $\ell=1$ & $\ell=2$ & $\ell=3$\\
        \hline
        WKB3 & Background ($R=300\to600$)
        & $3.28\times10^{-5}$
        & $1.32\times10^{-5}$
        & $6.53\times10^{-6}$\\

        WKB3 & Background ($R=600\to1000$)
        & $2.22\times10^{-5}$
        & $1.18\times10^{-5}$
        & $5.32\times10^{-6}$\\

        WKB3 & Chebyshev representation
        & $7.76\times10^{-5}$
        & $2.58\times10^{-5}$
        & $1.29\times10^{-5}$\\

        TD & Grid refinement
        & $1.80\times10^{-6}$
        & $5.79\times10^{-6}$
        & $1.41\times10^{-5}$\\

        TD & Fitting interval
        & $1.99\times10^{-4}$
        & $3.80\times10^{-5}$
        & $3.63\times10^{-5}$\\
    \end{tabular}
    \end{ruledtabular}
\end{table*}

\begin{table*}[t]
    \centering
    \caption{Numerical sensitivity of the critical
    configurations and pairs of stationary points
    associated with orbital, optical, and thermal
    nonmonotonicities.
    The first two numerical columns report absolute
    variations of the critical couplings and horizon
    radii under changes in background resolution and in the fit window.
    The last two columns report maximum relative
    variations of the separations between stationary points
    and observable amplitudes, evaluated at
    $b-b_i=10^{-4}$, $10^{-3}$, and
    $8\times10^{-3}$.}
    \label{tab:critical_numerical_validation}
    \begin{ruledtabular}
    \begin{tabular}{ccccc}
        Observable
        & $|\delta_{\mathrm{ref}}b_i|$
        & $|\delta_{\mathrm{ref}}r_i|$
        & $\displaystyle
        \left|\frac{\delta_{\mathrm{ref}}\Delta r_h^{(i)}}
        {\Delta r_h^{(i)}}\right|_{\max}$
        & $\displaystyle
        \left|\frac{\delta_{\mathrm{ref}}\Delta\mathcal{O}_i}
        {\Delta\mathcal{O}_i}\right|_{\max}$\\
        \hline
        $r_{\mathrm{ISCO}}/M$
        & $4.50\times10^{-8}$
        & $3.52\times10^{-6}$
        & $1.84\times10^{-4}$
        & $5.51\times10^{-4}$\\
        $R_{\mathrm{sh}}/M$
        & $1.46\times10^{-7}$
        & $1.02\times10^{-5}$
        & $8.22\times10^{-4}$
        & $2.47\times10^{-3}$\\
        $\mathcal{T}$
        & $1.07\times10^{-8}$
        & $2.42\times10^{-6}$
        & $1.38\times10^{-4}$
        & $2.76\times10^{-4}$\\
    \end{tabular}
    \end{ruledtabular}
\end{table*}

Particular care is required when assessing the small damping deviations discussed in
Sec.~\ref{subsec:eikonal_correspondence}. For the configuration with $b=0.5$
and $r_h=2$, the absolute differences between the damping rates extracted from
the evolution and the corresponding Schwarzschild values range from
approximately $1.05\times10^{-4}$ to $3.21\times10^{-4}$ for the fundamental
modes with $\ell=2,3$.

For each mode, these differences exceed the sum of the variations in the
damping rate induced by grid refinement and changes in the fitting interval
for both geometries. An additional background refinement from $R=600$ to
$1500$, accompanied by reductions of the near-horizon offset and collocation
tolerance, changes the damping rates obtained from the evolution by less than
$3.6\times10^{-8}$. These refinements preserve the opposite signs of
the scalar and electromagnetic damping deviations for this configuration.
Nevertheless, the precise locations of the spectral crossovers remain
sensitive to the frequency extraction when the deviations become
sufficiently small.

\subsection{Stationary points and critical couplings}
\label{app:critical}

For the optical, orbital, and thermal responses, we differentiate with
respect to the horizon radius along families at fixed $b$. For a quantity
$Q(r_h;b)$, we employ the fourth-order centered finite-difference
approximation
\begin{equation}
\begin{split}
    D_h Q(r_h)={}&\frac{1}{12\Delta h}
    \big[
        Q(r_h-2\Delta h)
        -8Q(r_h-\Delta h)\\
    &+8Q(r_h+\Delta h)
        -Q(r_h+2\Delta h)
    \big],
    \label{eq:horizon_finite_difference}
\end{split}
\end{equation}
where each displaced configuration is obtained by solving the background
field equations. The reference step is $\Delta h=0.002$, reduced to $0.001$
in the refined calculations.

For the shadow response in
Eq.~\eqref{eq:shadow_response_decomposition}, the derivatives of the local metric functions are evaluated at the same areal radius, corresponding to the photon sphere of the reference configuration.

In the thermal calculations, the horizon redshift factor is reconstructed
from the numerical inner boundary using
\begin{equation}
    \ln S_h
    =
    \ln S(r_h+\varepsilon)
    -\frac{2P_hw_h'^2}{r_h}\varepsilon
    +\mathcal{O}(\varepsilon^2).
    \label{eq:numerical_horizon_redshift}
\end{equation}
We then compute the Hawking temperature from
Eq.~\eqref{eq:temperature_decomposition}.

A complementary consistency check is provided by the fixed-coupling first law, Eq.~\eqref{eq:thermodynamic_mass_derivative}. We define the relative residual
\begin{equation}
    \epsilon_{\mathrm{FL}}
    \equiv
    \left|
        \frac{D_hM}{2\pi r_h\mathcal{T}}-1
    \right|.
    \label{eq:first_law_residual}
\end{equation}
For the 77 configurations used to analyze the thermal response, this residual
remains below $2.4\times10^{-6}$.

Repeating the calculation at 20 selected configurations with a larger outer boundary, a smaller horizon offset, a tighter collocation tolerance, and a reduced differentiation step yields residuals below $3.0\times10^{-7}$. The corresponding relative variations in
$\mathcal{T}$ and absolute variations in $\mathcal{D}_{\mathcal{T}}$ remain below $9.2\times10^{-9}$ and $8.7\times10^{-8}$, respectively.

As an internal check, we compare the sum in
Eq.~\eqref{eq:temperature_response} with the direct numerical derivative of
$\ln\mathcal{T}$. The absolute discrepancies are below $1.2\times10^{-10}$
in the reference calculations.

To locate the degenerate stationary points defined by
Eq.~\eqref{eq:critical_observable_conditions}, we approximate each
observable locally by a polynomial. Introducing the rescaled coordinates
\begin{equation}
    u=\frac{b-b_0}{h_b},
    \qquad
    v=\frac{r_h-r_0}{h_r},
    \label{eq:critical_numerical_coordinates}
\end{equation}
we approximate each observable by
\begin{equation}
    \mathcal{P}_i(u,v)
    =
    \sum_{\substack{j,k\geq0\\j+k\leq5}}
    c_{jk}^{(i)}u^jv^k,
    \label{eq:critical_polynomial_fit}
\end{equation}
where $(b_0,r_0)$ is an initial estimate of the critical configuration. The
coefficients are determined by least squares using a uniform $5\times7$ mesh
in the local parameter domain.

We locate each critical configuration by solving $\partial_v\mathcal{P}_i=0$
and $\partial_v^2\mathcal{P}_i=0$ simultaneously. The mixed and third-order
derivatives defining $A_i$ and $B_i$ in
Eq.~\eqref{eq:critical_expansion_coefficients} are evaluated analytically
from the fitted polynomials.

The reference calculations employ
$(R,\varepsilon)=(600,2\times10^{-5})$,
a collocation tolerance of $10^{-7}$, and $(h_b,h_r)=(0.005,0.055)$.
The refined calculations use
$(R,\varepsilon)=(1000,10^{-5})$,
a tolerance of $2\times10^{-8}$, and
$(h_b,h_r)=(0.003,0.035)$. The resulting variations therefore account
for both background reconstruction and
local polynomial representation.

The scaling relations in
Eqs.~\eqref{eq:extrema_separation_scaling} and \eqref{eq:extrema_amplitude_scaling}
are tested over seven values of $b-b_i$ in the interval $[10^{-4},8\times10^{-3}]$. At each coupling, the stationary points are
located using a local sixth-degree polynomial representation of the observable, constructed from 11 configurations around their predicted
positions. The observable values at the resulting stationary points are subsequently evaluated by reconstructing the corresponding backgrounds.

Selected calculations are repeated at the refined numerical resolution,
keeping the reference critical couplings fixed.
Table~\ref{tab:critical_numerical_validation} summarizes the resulting
variations in the critical configurations, separations between stationary
points, and observable amplitudes. The relative variations remain below
$0.083\%$ for the separations and $0.25\%$ for the amplitudes at the
selected validation points. In particular, the thermal amplitude of order
$10^{-8}$ at $b-b_3=10^{-4}$ persists under the numerical refinement. These
checks support the resolution of the shallow pairs of stationary points
identified in Sec.~\ref{subsec:critical_couplings}.

The intersections between the orbital and optical minima and the lower thermal boundary are determined by solving
Eq.~\eqref{eq:orbital_thermal_intersection} using the finite-difference derivatives in Eq.~\eqref{eq:horizon_finite_difference}. The positive second derivatives of the corresponding observables are verified at both intersections.

With the finer backgrounds and smaller differentiation step described above,
the absolute
variations of the intersection couplings and horizon radii remain below $3.5\times10^{-7}$ and $2.6\times10^{-7}$, respectively.
The intersections are thus determined directly from the numerical solutions, independently of the graphical interpolation.

In Fig.~\ref{fig_thermodynamic_correlations}, we draw the curves of stationary
points in the parameter plane using piecewise cubic Hermite interpolation in
$\zeta_i=\sqrt{b-b_i}$. This parametrization accommodates the leading
square-root behavior established in
Eq.~\eqref{eq:stationary_point_locations}. The interpolating curves serve as
guides to the eye between the numerically determined stationary points.

The variations reported in this appendix measure sensitivity to the
refinements we tested. They do not give rigorous bounds on numerical error.

\bibliographystyle{apsrev4-2}
\bibliography{ref}

@article{Dolan:2009nk,
    author = "Dolan, Sam R. and Ottewill, Adrian C.",
    editor = "Uranga, A. M.",
    title = "{On an Expansion Method for Black Hole Quasinormal Modes and Regge Poles}",
    eprint = "0908.0329",
    archivePrefix = "arXiv",
    primaryClass = "gr-qc",
    doi = "10.1088/0264-9381/26/22/225003",
    journal = "Class. Quant. Grav.",
    volume = "26",
    pages = "225003",
    year = "2009"
}

@article{Stefanov:2010xz,
    author = "Stefanov, Ivan Zh. and Yazadjiev, Stoytcho S. and Gyulchev, Galin G.",
    title = "{Connection between Black-Hole Quasinormal Modes and Lensing in the Strong Deflection Limit}",
    eprint = "1003.1609",
    archivePrefix = "arXiv",
    primaryClass = "gr-qc",
    doi = "10.1103/PhysRevLett.104.251103",
    journal = "Phys. Rev. Lett.",
    volume = "104",
    pages = "251103",
    year = "2010"
}

@article{Chrusciel:2012jk,
    author = "Chrusciel, Piotr T. and Lopes Costa, Joao and Heusler, Markus",
    title = "{Stationary Black Holes: Uniqueness and Beyond}",
    eprint = "1205.6112",
    archivePrefix = "arXiv",
    primaryClass = "gr-qc",
    doi = "10.12942/lrr-2012-7",
    journal = "Living Rev. Rel.",
    volume = "15",
    pages = "7",
    year = "2012"
}

@article{BM1988,
  author  = {Bartnik, R. and McKinnon, J.},
  journal = {Phys. Rev. Lett.},
  volume  = {61},
  pages   = {141},
  year    = {1988}
}

@article{VG1989,
  author  = {Volkov, M. S. and Gal'tsov, D. V.},
  journal = {JETP Lett.},
  volume  = {50},
  pages   = {346},
  year    = {1989}
}

@article{Bizon1990,
  author  = {Bizo\'n, P.},
  journal = {Phys. Rev. Lett.},
  volume  = {64},
  pages   = {2844},
  year    = {1990}
}

@article{VolkovGaltsov1999,
  author  = {Volkov, M. S. and Gal'tsov, D. V.},
  journal = {Phys. Rep.},
  volume  = {319},
  pages   = {1},
  year    = {1999}
}

@article{Straumann1990,
  author  = {Straumann, N. and Zhou, Z.-H.},
  journal = {Phys. Lett. B},
  volume  = {237},
  pages   = {353},
  year    = {1990}
}

@article{Zhou1991,
  author  = {Zhou, Z.-H. and Straumann, N.},
  journal = {Nucl. Phys. B},
  volume  = {360},
  pages   = {180},
  year    = {1991}
}

@article{VolkovInst1995,
  author  = {Volkov, M. S. and Brodbeck, O. and Lavrelashvili, G. and Straumann, N.},
  journal = {Phys. Lett. B},
  volume  = {349},
  pages   = {438},
  year    = {1995}
}

@incollection{WuYang1969,
  author    = {Wu, T. T. and Yang, C. N.},
  booktitle = {Properties of Matter under Unusual Conditions},
  editor    = {Mark, H. and Fernbach, S.},
  publisher = {Interscience},
  address   = {New York},
  pages     = {349},
  year      = {1969}
}

@article{Mazhari2008,
  author  = {Mazharimousavi, S. H. and Halilsoy, M.},
  journal = {Phys. Lett. B},
  volume  = {659},
  pages   = {471},
  year    = {2008}
}

@article{Mazhari2009,
  author  = {Mazharimousavi, S. H. and Halilsoy, M.},
  journal = {Phys. Lett. B},
  volume  = {681},
  pages   = {190},
  year    = {2009}
}

@article{Mazhari2011,
  author  = {Mazharimousavi, S. H. and Halilsoy, M.},
  journal = {Phys. Rev. D},
  volume  = {84},
  pages   = {064032},
  year    = {2011}
}

@article{Jusufi2021,
  author  = {Jusufi, K. and Azreg-A\"inou, M. and Jamil, M. and Wei, S.-W. and Wu, Q. and Wang, A.},
  journal = {Phys. Rev. D},
  volume  = {103},
  pages   = {024013},
  year    = {2021}
}

@article{GogoiPong2024,
  author  = {Gogoi, D. J. and Ponglertsakul, S.},
  journal = {Eur. Phys. J. C},
  volume  = {84},
  pages   = {652},
  year    = {2024}
}

@article{Lutfuoglu2025,
  author  = {L\"utf\"uo\u{g}lu, B. C.},
  journal = {Eur. Phys. J. C},
  volume  = {85},
  pages   = {630},
  year    = {2025}
}

@article{Dubinsky2025,
  author  = {Dubinsky, A.},
  journal = {Eur. Phys. J. C},
  volume  = {85},
  pages   = {924},
  year    = {2025}
}

@article{GuoMiao2020,
  author  = {Guo, Y. and Miao, Y.-G.},
  journal = {Phys. Rev. D},
  volume  = {102},
  pages   = {064049},
  year    = {2020}
}

@article{GuoMiaoEikonal2020,
  author  = {Guo, Y. and Miao, Y.-G.},
  journal = {Phys. Rev. D},
  volume  = {102},
  pages   = {084057},
  year    = {2020}
}

@article{GogoiBora2023,
  author  = {Gogoi, D. J. and Bora, J. and Koussour, M. and Sekhmani, Y.},
  journal = {Ann. Phys.},
  volume  = {458},
  pages   = {169447},
  year    = {2023}
}

@article{RinconGomez2024,
  author  = {Rinc\'on, A. and G\'omez, G.},
  journal = {Phys. Dark Univ.},
  volume  = {46},
  pages   = {101576},
  year    = {2024}
}

@article{Luo2026,
  author  = {Luo, Z. and Tang, M. and Xu, Z.},
  journal = {Chin. Phys. C},
  volume  = {50},
  pages   = {015101},
  year    = {2026},
  doi = {10.1088/1674-1137/ae039c}
}

@article{Chen2026,
  author  = {Chen, T.-Y. and Li, Y.-Z. and Kuang, X.-M.},
  journal = {Ann. Phys.},
  volume  = {488},
  pages   = {170408},
  year    = {2026},
  doi = {10.1016/j.aop.2026.170408}
}

@article{Muniz2026,
  author  = {Muniz, C. R.},
  journal = {Eur. Phys. J. C},
  volume  = {86},
  pages   = {1229},
  year    = {2026},
  doi = {10.1140/epjc/s10052-026-16495-1}
}

@article{PerlickTsupko2022,
  author  = {Perlick, V. and Tsupko, O. Y.},
  journal = {Phys. Rep.},
  volume  = {947},
  pages   = {1},
  year    = {2022}
}

@article{BardeenPressTeukolsky1972,
  author  = {Bardeen, J. M. and Press, W. H. and Teukolsky, S. A.},
  journal = {Astrophys. J.},
  volume  = {178},
  pages   = {347},
  year    = {1972}
}

@article{EHTSgrA2022,
  author  = {{Event Horizon Telescope Collaboration}},
  journal = {Astrophys. J. Lett.},
  volume  = {930},
  pages   = {L17},
  year    = {2022}
}

@article{Nollert1999,
  author  = {Nollert, H.-P.},
  journal = {Class. Quantum Grav.},
  volume  = {16},
  pages   = {R159},
  year    = {1999}
}

@article{KokkotasSchmidt1999,
  author  = {Kokkotas, K. D. and Schmidt, B. G.},
  journal = {Living Rev. Relativ.},
  volume  = {2},
  pages   = {2},
  year    = {1999}
}

@article{BertiCardosoStarinets2009,
  author  = {Berti, E. and Cardoso, V. and Starinets, A. O.},
  journal = {Class. Quantum Grav.},
  volume  = {26},
  pages   = {163001},
  year    = {2009}
}

@article{KonoplyaZhidenko2011,
  author  = {Konoplya, R. A. and Zhidenko, A.},
  journal = {Rev. Mod. Phys.},
  volume  = {83},
  pages   = {793},
  year    = {2011}
}

@article{SchutzWill1985,
  author  = {Schutz, B. F. and Will, C. M.},
  journal = {Astrophys. J. Lett.},
  volume  = {291},
  pages   = {L33},
  year    = {1985}
}

@article{IyerWill1987,
  author  = {Iyer, S. and Will, C. M.},
  journal = {Phys. Rev. D},
  volume  = {35},
  pages   = {3621},
  year    = {1987}
}

@article{CardosoEtAl2009,
  author  = {Cardoso, V. and Miranda, A. S. and Berti, E. and Witek, H. and Zanchin, V. T.},
  journal = {Phys. Rev. D},
  volume  = {79},
  pages   = {064016},
  year    = {2009}
}

@article{Synge1966,
  author = {J. L. Synge},
  title = {The Escape of Photons from Gravitationally Intense Stars},
  journal = {Mon. Not. R. Astron. Soc.},
  volume = {131},
  pages = {463--466},
  year = {1966},
  doi = {10.1093/mnras/131.3.463}
}

@article{Claudel2001,
  author = {C.-M. Claudel and K. S. Virbhadra and G. F. R. Ellis},
  title = {The Geometry of Photon Surfaces},
  journal = {J. Math. Phys.},
  volume = {42},
  pages = {818--838},
  year = {2001},
  doi = {10.1063/1.1308507}
}

@article{Bozza2002,
  author = {V. Bozza},
  title = {Gravitational Lensing in the Strong Field Limit},
  journal = {Phys. Rev. D},
  volume = {66},
  pages = {103001},
  year = {2002},
  doi = {10.1103/PhysRevD.66.103001}
}

@book{Chandrasekhar1983,
  author = {S. Chandrasekhar},
  title = {The Mathematical Theory of Black Holes},
  publisher = {Clarendon Press},
  address = {Oxford},
  year = {1983}
}

@article{PageThorne1974,
  author = {D. N. Page and K. S. Thorne},
  title = {Disk-Accretion onto a Black Hole. Time-Averaged Structure of Accretion Disk},
  journal = {Astrophys. J.},
  volume = {191},
  pages = {499--506},
  year = {1974}
}

@article{KonoplyaStuchlik2017,
  author = {R. A. Konoplya and Z. Stuchl{\'i}k},
  title = {Are Eikonal Quasinormal Modes Linked to the Unstable Circular Null Geodesics?},
  journal = {Phys. Lett. B},
  volume = {771},
  pages = {597--602},
  year = {2017},
  doi = {10.1016/j.physletb.2017.06.015}
}

@article{SmollerWassermanYau1993,
  author  = {Smoller, J. and Wasserman, A. and Yau, S.-T.},
  journal = {Commun. Math. Phys.},
  volume  = {154},
  pages   = {377},
  year    = {1993}
}

@article{BornInfeld1934,
  author  = {Born, M. and Infeld, L.},
  journal = {Proc. R. Soc. Lond. A},
  volume  = {144},
  pages   = {425},
  year    = {1934}
}

@article{EHTM87VI2019,
  author = {{Event Horizon Telescope Collaboration}},
  journal = {Astrophys. J. Lett.},
  volume = {875},
  pages = {L6},
  year = {2019}
}

@article{GrallaHolzWald2019,
  author = {Gralla, S. E. and Holz, D. E. and Wald, R. M.},
  journal = {Phys. Rev. D},
  volume = {100},
  pages = {024018},
  year = {2019}
}

@article{Tsukamoto2017,
  author = {Tsukamoto, N.},
  journal = {Phys. Rev. D},
  volume = {95},
  pages = {064035},
  year = {2017}
}

@article{Kocherlakota2021,
 author = {Kocherlakota, Prashant and Rezzolla, Luciano and others},
 collaboration = {Event Horizon Telescope},
 title = {Constraints on black-hole charges with the 2017 EHT observations of {M87*}},
 journal = {Phys. Rev. D},
 volume = {103},
 pages = {104047},
 year = {2021},
 doi = {10.1103/PhysRevD.103.104047},
 eprint = {2105.09343},
 archivePrefix = {arXiv}
}

@article{DyadichevGaltsov2000,
  author        = {Dyadichev, V. V. and Gal'tsov, D. V.},
  title         = {Solitons and black holes in non-{Abelian} {Einstein}--{Born}--{Infeld} theory},
  journal       = {Phys. Lett. B},
  volume        = {486},
  pages         = {431--442},
  year          = {2000},
  doi           = {10.1016/S0370-2693(00)00713-9},
  eprint        = {hep-th/0005099},
  archiveprefix = {arXiv}
  }

\end{document}